\documentclass[aps,prd,reprint,superscriptaddress,nofootinbib,amsmath,amssymb,floatfix]{revtex4-2}
\usepackage[T1]{fontenc}
\usepackage[utf8]{inputenc}
\usepackage{lmodern}
\usepackage{mathtools}
\usepackage{microtype}
\usepackage{etoolbox}
\usepackage{enumitem}
\usepackage{tikz}
\usetikzlibrary{arrows.meta,decorations.markings,calc,shapes.misc}
\usepackage[colorlinks=true,linkcolor=blue,citecolor=blue,urlcolor=blue]{hyperref}

\newcommand{\zh}{\hat z}
\newcommand{\uh}{\hat u}
\newcommand{\G}{\Gamma}
\newcommand{\Z}{\mathcal{Z}}
\newcommand{\cW}{\mathcal{W}}
\newcommand{\para}[1]{\par\smallskip\noindent\textit{#1.}\enspace\ignorespaces}

\definecolor{cOrb}{RGB}{0,90,160}
\definecolor{cFix}{RGB}{200,80,0}
\definecolor{cInk}{gray}{0.42}
\colorlet{lowQ}{cOrb!12}
\tikzset{
 orbitpt/.style={circle,fill=cOrb,draw=white,line width=0.5pt,inner sep=0pt,minimum size=6.4pt},
 orbitopen/.style={circle,fill=white,draw=cOrb,line width=0.9pt,inner sep=0pt,minimum size=5pt},
 fixedpt/.style={rectangle,fill=cFix,draw=white,line width=0.5pt,inner sep=0pt,minimum size=5.8pt},
 fixedopen/.style={rectangle,fill=white,draw=cFix,line width=0.9pt,inner sep=0pt,minimum size=4.6pt},
 zeroQ/.style={circle,fill=white,draw=black,line width=0.8pt,inner sep=0pt,minimum size=4.4pt},
 poleQ/.style={cross out,draw=black,line width=1pt,inner sep=0pt,minimum size=4pt},
 modone/.style={cOrb!85,line width=0.9pt,line join=round,line cap=round},
 argzero/.style={black!60,line width=0.6pt,dash pattern=on 2.6pt off 1.6pt,line join=round},
 cell/.style={black,line width=0.7pt},
 star/.style={cOrb,line width=1.3pt},
 tri/.style={cFix,line width=1.3pt},
 spin/.style={circle,fill=white,draw=black,line width=0.8pt,inner sep=0pt,minimum size=6pt},
 cspin/.style={circle,fill=black,inner sep=0pt,minimum size=6.4pt},
 lab/.style={font=\footnotesize},
 halo/.style={font=\footnotesize,text=cOrb!80!black,fill=white,fill opacity=0.8,text opacity=1,inner sep=1pt,rounded corners=1pt},
 tag/.style={font=\footnotesize,fill=white,inner sep=1.4pt},
 gauge/.style={circle,draw=cOrb,fill=cOrb!10,line width=1pt,minimum size=7mm,inner sep=0pt},
 flav/.style={rectangle,draw=black,fill=black!4,line width=0.7pt,minimum size=5.6mm,inner sep=0pt},
}
\tikzset{
 plain gauge/.style={gauge,draw=black,fill=black!4},
 pr/.style={circle,draw=cOrb,fill=cOrb!10,line width=0.9pt,minimum size=5.6mm,inner sep=0pt,font=\footnotesize},
 sf/.style={circle,draw=cFix,fill=cFix!10,line width=0.9pt,minimum size=5.6mm,inner sep=0pt,font=\footnotesize},
 ring/.style={circle,draw=black!70,line width=0.6pt,densely dotted,inner sep=0pt,minimum size=5.6mm},
 rbox/.style={rectangle,rounded corners=2pt,line width=0.8pt,align=left,font=\footnotesize,inner sep=3.6pt},
}
\newcommand{\levelslegend}{%
 \begin{scope}[x=1cm,y=1cm,every node/.append style={font=\footnotesize,anchor=west}]
 \node[orbitpt,anchor=center] at (0,0) {}; \node at (0.1,0) {non-trivial orbit};
 \node[fixedpt,anchor=center] at (2.75,0) {}; \node at (2.85,0) {Weyl-fixed};
 \node[zeroQ,anchor=center] at (4.75,0) {}; \node at (4.85,0) {zero of $Q$};
 \node[poleQ,anchor=center] at (6.75,0) {}; \node at (6.85,0) {pole of $Q$};
 \fill[lowQ] (8.65,-0.12) rectangle (9.1,0.12); \draw[modone] (8.65,0.12)--(9.1,0.12); \node at (9.12,0) {$|Q|\le1$};
 \draw[argzero] (10.55,0)--(11.05,0); \node at (11.07,0) {$\arg Q=0$};
 \end{scope}}
\newcommand{\levelsGeneric}{%
\fill[lowQ,even odd rule] (-0.1099,-0.2150) -- (0.3180,-0.2150) -- (0.3097,-0.2102) -- (0.3023,-0.2063) -- (0.2939,-0.2022) -- (0.2850,-0.1981) -- (0.2767,-0.1946) -- (0.2684,-0.1915) -- (0.2600,-0.1886) -- (0.2515,-0.1860) -- (0.2369,-0.1823) -- (0.2211,-0.1793) -- (0.2061,-0.1772) -- (0.1757,-0.1740) -- (0.1632,-0.1724) -- (0.1500,-0.1703) -- (0.1378,-0.1677) -- (0.1307,-0.1659) -- (0.1233,-0.1638) -- (0.1090,-0.1589) -- (0.0957,-0.1537) -- (0.0677,-0.1418) -- (0.0552,-0.1372) -- (0.0483,-0.1353) -- (0.0414,-0.1338) -- (0.0343,-0.1328) -- (0.0279,-0.1325) -- (0.0195,-0.1330) -- (0.0108,-0.1344) -- (0.0009,-0.1371) -- (-0.0093,-0.1406) -- (-0.0229,-0.1463) -- (-0.0388,-0.1537) -- (-0.0549,-0.1620) -- (-0.0674,-0.1691) -- (-0.0762,-0.1746) -- (-0.0839,-0.1801) -- (-0.0899,-0.1852) -- (-0.0952,-0.1905) -- (-0.0999,-0.1960) -- (-0.1041,-0.2023) -- (-0.1074,-0.2087) -- (-0.1099,-0.2150) -- cycle
(0.6603,-0.1239) -- (0.6739,-0.1242) -- (0.6879,-0.1236) -- (0.7021,-0.1222) -- (0.7165,-0.1199) -- (0.7993,0.1766) -- (0.7833,0.1786) -- (0.7692,0.1810) -- (0.7562,0.1839) -- (0.7425,0.1878) -- (0.7291,0.1924) -- (0.7159,0.1977) -- (0.7025,0.2039) -- (0.6889,0.2110) -- (0.6755,0.2190) -- (0.6636,0.2269) -- (0.6531,0.2348) -- (0.6440,0.2427) -- (0.6398,0.2467) -- (0.6353,0.2514) -- (0.6318,0.2554) -- (0.6279,0.2601) -- (0.6218,0.2688) -- (0.6189,0.2736) -- (0.6163,0.2784) -- (0.6126,0.2863) -- (0.6096,0.2942) -- (0.6071,0.3029) -- (0.6053,0.3116) -- (0.6041,0.3203) -- (0.6033,0.3298) -- (0.6032,0.3393) -- (0.6036,0.3496) -- (0.6044,0.3583) -- (0.6057,0.3678) -- (0.6074,0.3781) -- (0.6095,0.3884) -- (0.6142,0.4082) -- (0.6242,0.4454) -- (0.6280,0.4605) -- (0.6314,0.4755) -- (0.6340,0.4898) -- (0.6351,0.4977) -- (0.6360,0.5056) -- (0.6365,0.5128) -- (0.6368,0.5199) -- (0.6368,0.5270) -- (0.6364,0.5341) -- (0.6359,0.5405) -- (0.6350,0.5468) -- (0.6336,0.5539) -- (0.6318,0.5611) -- (0.6295,0.5682) -- (0.6267,0.5753) -- (0.6237,0.5816) -- (0.6202,0.5880) -- (0.6161,0.5943) -- (0.6115,0.6007) -- (0.6062,0.6070) -- (0.6010,0.6125) -- (0.5952,0.6181) -- (0.5888,0.6236) -- (0.5818,0.6292) -- (0.5741,0.6347) -- (0.5658,0.6402) -- (0.5580,0.6450) -- (0.1301,0.6450) -- (0.1289,0.6410) -- (0.1278,0.6363) -- (0.1266,0.6276) -- (0.1261,0.6181) -- (0.1265,0.6078) -- (0.1275,0.5983) -- (0.1290,0.5880) -- (0.1308,0.5777) -- (0.1364,0.5492) -- (0.1390,0.5333) -- (0.1399,0.5246) -- (0.1404,0.5167) -- (0.1406,0.5088) -- (0.1403,0.5009) -- (0.1397,0.4930) -- (0.1384,0.4842) -- (0.1366,0.4755) -- (0.1342,0.4668) -- (0.1314,0.4581) -- (0.1282,0.4494) -- (0.1138,0.4153) -- (0.1106,0.4074) -- (0.1081,0.4003) -- (0.1053,0.3916) -- (0.1032,0.3837) -- (0.1016,0.3758) -- (0.1004,0.3678) -- (0.0997,0.3591) -- (0.0994,0.3496) -- (0.0997,0.3401) -- (0.1006,0.3306) -- (0.1017,0.3219) -- (0.1031,0.3132) -- (0.1095,0.2807) -- (0.1115,0.2688) -- (0.1131,0.2570) -- (0.1138,0.2459) -- (0.1138,0.2395) -- (0.1136,0.2340) -- (0.1130,0.2285) -- (0.1122,0.2237) -- (0.1108,0.2182) -- (0.1093,0.2134) -- (0.1074,0.2087) -- (0.1055,0.2047) -- (0.1021,0.1992) -- (0.0987,0.1944) -- (0.0945,0.1897) -- (0.0896,0.1849) -- (0.0839,0.1802) -- (0.0774,0.1754) -- (0.0702,0.1708) -- (0.0620,0.1659) -- (0.0495,0.1591) -- (0.0356,0.1522) -- (0.0229,0.1463) -- (0.0114,0.1414) -- (0.0021,0.1380) -- (-0.0059,0.1356) -- (-0.0138,0.1339) -- (-0.0214,0.1328) -- (-0.0288,0.1326) -- (-0.0370,0.1331) -- (-0.0449,0.1345) -- (-0.0526,0.1365) -- (-0.0594,0.1387) -- (-0.0677,0.1418) -- (-0.0957,0.1537) -- (-0.1090,0.1589) -- (-0.1225,0.1635) -- (-0.1361,0.1673) -- (-0.1482,0.1700) -- (-0.1614,0.1722) -- (-0.1757,0.1740) -- (-0.2007,0.1766) -- (-0.2835,-0.1199) -- (-0.2747,-0.1181) -- (-0.2667,-0.1161) -- (-0.2587,-0.1137) -- (-0.2505,-0.1108) -- (-0.2433,-0.1079) -- (-0.2369,-0.1049) -- (-0.2304,-0.1015) -- (-0.2238,-0.0975) -- (-0.2181,-0.0937) -- (-0.2135,-0.0902) -- (-0.2039,-0.0823) -- (-0.1939,-0.0729) -- (-0.1752,-0.0542) -- (-0.1661,-0.0455) -- (-0.1553,-0.0360) -- (-0.1454,-0.0281) -- (-0.1386,-0.0232) -- (-0.1318,-0.0187) -- (-0.1251,-0.0145) -- (-0.1185,-0.0107) -- (-0.1120,-0.0072) -- (-0.1045,-0.0034) -- (-0.0971,0.0000) -- (-0.0898,0.0031) -- (-0.0837,0.0054) -- (-0.0765,0.0078) -- (-0.0705,0.0096) -- (-0.0636,0.0112) -- (-0.0578,0.0122) -- (-0.0521,0.0128) -- (-0.0465,0.0130) -- (-0.0411,0.0128) -- (-0.0366,0.0124) -- (-0.0313,0.0115) -- (-0.0261,0.0103) -- (-0.0210,0.0087) -- (-0.0111,0.0049) -- (0.0086,-0.0039) -- (0.0160,-0.0069) -- (0.0244,-0.0098) -- (0.0322,-0.0117) -- (0.0375,-0.0125) -- (0.0420,-0.0129) -- (0.0475,-0.0130) -- (0.0521,-0.0128) -- (0.0569,-0.0123) -- (0.0627,-0.0114) -- (0.0676,-0.0103) -- (0.0735,-0.0088) -- (0.0816,-0.0062) -- (0.0898,-0.0031) -- (0.0982,0.0004) -- (0.1067,0.0044) -- (0.1153,0.0089) -- (0.1229,0.0132) -- (0.1307,0.0180) -- (0.1386,0.0232) -- (0.1505,0.0321) -- (0.1563,0.0368) -- (0.1626,0.0424) -- (0.1736,0.0527) -- (0.1964,0.0754) -- (0.2075,0.0854) -- (0.2135,0.0902) -- (0.2204,0.0952) -- (0.2271,0.0996) -- (0.2348,0.1038) -- (0.2454,0.1088) -- (0.2557,0.1127) -- (0.2667,0.1161) -- (0.2786,0.1190) -- (0.2912,0.1213) -- (0.3036,0.1229) -- (0.3168,0.1239) -- (0.3298,0.1242) -- (0.3371,0.1240) -- (0.3444,0.1237) -- (0.3578,0.1222) -- (0.3648,0.1211) -- (0.3709,0.1199) -- (0.3778,0.1182) -- (0.3838,0.1165) -- (0.3897,0.1146) -- (0.3955,0.1124) -- (0.4013,0.1099) -- (0.4070,0.1072) -- (0.4118,0.1046) -- (0.4173,0.1014) -- (0.4220,0.0983) -- (0.4274,0.0944) -- (0.4327,0.0903) -- (0.4371,0.0864) -- (0.4415,0.0824) -- (0.4465,0.0773) -- (0.4556,0.0671) -- (0.4645,0.0558) -- (0.4724,0.0446) -- (0.4814,0.0308) -- (0.4903,0.0164) -- (0.5141,-0.0236) -- (0.5218,-0.0358) -- (0.5283,-0.0456) -- (0.5362,-0.0567) -- (0.5444,-0.0671) -- (0.5520,-0.0758) -- (0.5600,-0.0838) -- (0.5651,-0.0884) -- (0.5704,-0.0927) -- (0.5757,-0.0967) -- (0.5811,-0.1004) -- (0.5866,-0.1037) -- (0.5922,-0.1068) -- (0.5979,-0.1096) -- (0.6045,-0.1124) -- (0.6103,-0.1146) -- (0.6170,-0.1168) -- (0.6239,-0.1187) -- (0.6308,-0.1203) -- (0.6378,-0.1216) -- (0.6449,-0.1226) -- (0.6529,-0.1234) -- (0.6603,-0.1239) -- cycle;%
\draw[modone] (-0.1099,-0.2150) -- (-0.1074,-0.2087) -- (-0.1041,-0.2023) -- (-0.0999,-0.1960) -- (-0.0952,-0.1905) -- (-0.0899,-0.1852) -- (-0.0839,-0.1801) -- (-0.0762,-0.1746) -- (-0.0674,-0.1691) -- (-0.0549,-0.1620) -- (-0.0388,-0.1537) -- (-0.0229,-0.1463) -- (-0.0093,-0.1406) -- (0.0009,-0.1371) -- (0.0108,-0.1344) -- (0.0195,-0.1330) -- (0.0279,-0.1325) -- (0.0343,-0.1328) -- (0.0414,-0.1338) -- (0.0483,-0.1353) -- (0.0552,-0.1372) -- (0.0677,-0.1418) -- (0.0957,-0.1537) -- (0.1090,-0.1589) -- (0.1233,-0.1638) -- (0.1307,-0.1659) -- (0.1378,-0.1677) -- (0.1500,-0.1703) -- (0.1632,-0.1724) -- (0.1757,-0.1740) -- (0.2061,-0.1772) -- (0.2211,-0.1793) -- (0.2369,-0.1823) -- (0.2515,-0.1860) -- (0.2600,-0.1886) -- (0.2684,-0.1915) -- (0.2767,-0.1946) -- (0.2850,-0.1981) -- (0.2939,-0.2022) -- (0.3023,-0.2063) -- (0.3097,-0.2102) -- (0.3180,-0.2150);%
\draw[modone] (0.7165,-0.1199) -- (0.7069,-0.1216) -- (0.6973,-0.1228) -- (0.6879,-0.1236) -- (0.6785,-0.1241) -- (0.6693,-0.1242) -- (0.6602,-0.1239) -- (0.6511,-0.1233) -- (0.6422,-0.1222) -- (0.6334,-0.1208) -- (0.6256,-0.1191) -- (0.6179,-0.1170) -- (0.6103,-0.1146) -- (0.6028,-0.1117) -- (0.5954,-0.1084) -- (0.5882,-0.1046) -- (0.5819,-0.1009) -- (0.5757,-0.0967) -- (0.5704,-0.0927) -- (0.5651,-0.0884) -- (0.5600,-0.0838) -- (0.5549,-0.0788) -- (0.5492,-0.0727) -- (0.5444,-0.0671) -- (0.5389,-0.0603) -- (0.5296,-0.0475) -- (0.5198,-0.0328) -- (0.5103,-0.0174) -- (0.4852,0.0247) -- (0.4776,0.0368) -- (0.4704,0.0475) -- (0.4618,0.0594) -- (0.4536,0.0695) -- (0.4451,0.0788) -- (0.4371,0.0864) -- (0.4319,0.0909) -- (0.4258,0.0956) -- (0.4197,0.0999) -- (0.4142,0.1033) -- (0.4086,0.1064) -- (0.4021,0.1096) -- (0.3955,0.1124) -- (0.3889,0.1149) -- (0.3821,0.1170) -- (0.3753,0.1189) -- (0.3683,0.1204) -- (0.3604,0.1218) -- (0.3533,0.1228) -- (0.3453,0.1236) -- (0.3371,0.1240) -- (0.3289,0.1242) -- (0.3159,0.1239) -- (0.3027,0.1228) -- (0.2902,0.1211) -- (0.2776,0.1187) -- (0.2657,0.1158) -- (0.2546,0.1123) -- (0.2443,0.1083) -- (0.2348,0.1038) -- (0.2271,0.0996) -- (0.2204,0.0952) -- (0.2135,0.0902) -- (0.2075,0.0854) -- (0.1964,0.0754) -- (0.1736,0.0527) -- (0.1626,0.0424) -- (0.1563,0.0368) -- (0.1505,0.0321) -- (0.1386,0.0232) -- (0.1307,0.0180) -- (0.1229,0.0132) -- (0.1153,0.0089) -- (0.1067,0.0044) -- (0.0982,0.0004) -- (0.0898,-0.0031) -- (0.0816,-0.0062) -- (0.0735,-0.0088) -- (0.0676,-0.0103) -- (0.0627,-0.0114) -- (0.0569,-0.0123) -- (0.0521,-0.0128) -- (0.0475,-0.0130) -- (0.0420,-0.0129) -- (0.0375,-0.0125) -- (0.0322,-0.0117) -- (0.0244,-0.0098) -- (0.0160,-0.0069) -- (0.0086,-0.0039) -- (-0.0111,0.0049) -- (-0.0210,0.0087) -- (-0.0261,0.0103) -- (-0.0313,0.0115) -- (-0.0366,0.0124) -- (-0.0411,0.0128) -- (-0.0465,0.0130) -- (-0.0521,0.0128) -- (-0.0578,0.0122) -- (-0.0636,0.0112) -- (-0.0705,0.0096) -- (-0.0765,0.0078) -- (-0.0837,0.0054) -- (-0.0898,0.0031) -- (-0.0971,0.0000) -- (-0.1045,-0.0034) -- (-0.1120,-0.0072) -- (-0.1185,-0.0107) -- (-0.1251,-0.0145) -- (-0.1318,-0.0187) -- (-0.1386,-0.0232) -- (-0.1454,-0.0281) -- (-0.1553,-0.0360) -- (-0.1661,-0.0455) -- (-0.1752,-0.0542) -- (-0.1939,-0.0729) -- (-0.2039,-0.0823) -- (-0.2135,-0.0902) -- (-0.2181,-0.0937) -- (-0.2238,-0.0975) -- (-0.2304,-0.1015) -- (-0.2369,-0.1049) -- (-0.2433,-0.1079) -- (-0.2505,-0.1108) -- (-0.2587,-0.1137) -- (-0.2667,-0.1161) -- (-0.2747,-0.1181) -- (-0.2835,-0.1199);%
\draw[modone] (-0.2007,0.1766) -- (-0.1757,0.1740) -- (-0.1614,0.1722) -- (-0.1482,0.1700) -- (-0.1361,0.1673) -- (-0.1225,0.1635) -- (-0.1090,0.1589) -- (-0.0957,0.1537) -- (-0.0677,0.1418) -- (-0.0602,0.1390) -- (-0.0535,0.1367) -- (-0.0458,0.1346) -- (-0.0379,0.1332) -- (-0.0298,0.1326) -- (-0.0223,0.1328) -- (-0.0157,0.1335) -- (-0.0089,0.1349) -- (-0.0009,0.1371) -- (0.0073,0.1398) -- (0.0166,0.1435) -- (0.0271,0.1482) -- (0.0398,0.1542) -- (0.0516,0.1603) -- (0.0614,0.1656) -- (0.0691,0.1701) -- (0.0762,0.1746) -- (0.0827,0.1792) -- (0.0878,0.1833) -- (0.0929,0.1881) -- (0.0973,0.1928) -- (0.1011,0.1976) -- (0.1041,0.2023) -- (0.1067,0.2071) -- (0.1090,0.2126) -- (0.1108,0.2182) -- (0.1122,0.2237) -- (0.1132,0.2300) -- (0.1137,0.2364) -- (0.1139,0.2427) -- (0.1137,0.2483) -- (0.1133,0.2546) -- (0.1118,0.2673) -- (0.1096,0.2799) -- (0.1031,0.3132) -- (0.1015,0.3235) -- (0.1004,0.3322) -- (0.0996,0.3417) -- (0.0994,0.3512) -- (0.0998,0.3607) -- (0.1006,0.3694) -- (0.1019,0.3773) -- (0.1036,0.3853) -- (0.1058,0.3932) -- (0.1083,0.4011) -- (0.1138,0.4153) -- (0.1278,0.4486) -- (0.1311,0.4573) -- (0.1340,0.4660) -- (0.1364,0.4747) -- (0.1383,0.4835) -- (0.1395,0.4914) -- (0.1403,0.5001) -- (0.1406,0.5080) -- (0.1405,0.5159) -- (0.1399,0.5246) -- (0.1390,0.5333) -- (0.1364,0.5492) -- (0.1308,0.5777) -- (0.1290,0.5880) -- (0.1275,0.5983) -- (0.1265,0.6078) -- (0.1261,0.6181) -- (0.1266,0.6276) -- (0.1278,0.6363) -- (0.1289,0.6410) -- (0.1301,0.6450);%
\draw[modone] (0.5580,0.6450) -- (0.5658,0.6402) -- (0.5741,0.6347) -- (0.5818,0.6292) -- (0.5888,0.6236) -- (0.5952,0.6181) -- (0.6010,0.6125) -- (0.6062,0.6070) -- (0.6115,0.6007) -- (0.6161,0.5943) -- (0.6202,0.5880) -- (0.6237,0.5816) -- (0.6267,0.5753) -- (0.6295,0.5682) -- (0.6318,0.5611) -- (0.6336,0.5539) -- (0.6350,0.5468) -- (0.6359,0.5405) -- (0.6364,0.5341) -- (0.6368,0.5270) -- (0.6368,0.5199) -- (0.6365,0.5128) -- (0.6360,0.5056) -- (0.6351,0.4977) -- (0.6340,0.4898) -- (0.6314,0.4755) -- (0.6280,0.4605) -- (0.6242,0.4454) -- (0.6142,0.4082) -- (0.6095,0.3884) -- (0.6074,0.3781) -- (0.6057,0.3678) -- (0.6044,0.3583) -- (0.6036,0.3496) -- (0.6032,0.3393) -- (0.6033,0.3298) -- (0.6041,0.3203) -- (0.6053,0.3116) -- (0.6071,0.3029) -- (0.6096,0.2942) -- (0.6126,0.2863) -- (0.6163,0.2784) -- (0.6189,0.2736) -- (0.6218,0.2688) -- (0.6279,0.2601) -- (0.6318,0.2554) -- (0.6353,0.2514) -- (0.6398,0.2467) -- (0.6440,0.2427) -- (0.6531,0.2348) -- (0.6636,0.2269) -- (0.6755,0.2190) -- (0.6889,0.2110) -- (0.7025,0.2039) -- (0.7159,0.1977) -- (0.7291,0.1924) -- (0.7425,0.1878) -- (0.7562,0.1839) -- (0.7692,0.1810) -- (0.7833,0.1786) -- (0.7993,0.1766);%
\draw[argzero] (0.0394,-0.2150) -- (0.0433,-0.2055) -- (0.0468,-0.1952) -- (0.0500,-0.1841) -- (0.0577,-0.1548) -- (0.0601,-0.1469) -- (0.0625,-0.1398) -- (0.0658,-0.1319) -- (0.0695,-0.1247) -- (0.0735,-0.1184) -- (0.0778,-0.1128) -- (0.0823,-0.1081) -- (0.0867,-0.1041) -- (0.0919,-0.1002) -- (0.0979,-0.0962) -- (0.1048,-0.0923) -- (0.1126,-0.0883) -- (0.1458,-0.0731) -- (0.1533,-0.0694) -- (0.1598,-0.0659) -- (0.1664,-0.0620) -- (0.1732,-0.0573) -- (0.1792,-0.0524) -- (0.1817,-0.0501) -- (0.1836,-0.0479) -- (0.1843,-0.0474);%
\draw[argzero] (0.1055,0.0728) -- (0.1010,0.0725) -- (0.0955,0.0717) -- (0.0862,0.0698) -- (0.0758,0.0669) -- (0.0644,0.0630) -- (0.0534,0.0582) -- (0.0443,0.0535) -- (0.0356,0.0479) -- (0.0284,0.0424) -- (0.0241,0.0384) -- (0.0196,0.0337) -- (0.0152,0.0281) -- (0.0115,0.0226) -- (0.0083,0.0170) -- (0.0054,0.0115) -- (-0.0035,-0.0075) -- (-0.0070,-0.0147) -- (-0.0105,-0.0210) -- (-0.0147,-0.0273) -- (-0.0196,-0.0337) -- (-0.0249,-0.0392) -- (-0.0303,-0.0440) -- (-0.0367,-0.0487) -- (-0.0443,-0.0535) -- (-0.0518,-0.0574) -- (-0.0605,-0.0614) -- (-0.0709,-0.0653) -- (-0.0803,-0.0682) -- (-0.0892,-0.0704) -- (-0.0979,-0.0720) -- (-0.1055,-0.0728);%
\draw[argzero] (-0.1843,0.0474) -- (-0.1836,0.0479) -- (-0.1817,0.0501) -- (-0.1792,0.0524) -- (-0.1744,0.0564) -- (-0.1686,0.0605) -- (-0.1631,0.0640) -- (-0.1554,0.0683) -- (-0.1479,0.0720) -- (-0.1176,0.0859) -- (-0.1048,0.0923) -- (-0.0979,0.0962) -- (-0.0919,0.1002) -- (-0.0867,0.1041) -- (-0.0823,0.1081) -- (-0.0771,0.1136) -- (-0.0724,0.1200) -- (-0.0686,0.1263) -- (-0.0648,0.1342) -- (-0.0617,0.1421) -- (-0.0588,0.1509) -- (-0.0561,0.1604) -- (-0.0487,0.1889) -- (-0.0461,0.1976) -- (-0.0436,0.2047) -- (-0.0401,0.2134) -- (-0.0366,0.2205) -- (-0.0330,0.2269) -- (-0.0285,0.2332) -- (-0.0252,0.2372) -- (-0.0222,0.2403) -- (-0.0188,0.2435) -- (-0.0159,0.2459) -- (-0.0126,0.2483) -- (-0.0088,0.2506) -- (-0.0045,0.2530) -- (-0.0011,0.2546) -- (0.0028,0.2562) -- (0.0074,0.2578) -- (0.0120,0.2591) -- (0.0168,0.2601) -- (0.0272,0.2617) -- (0.0369,0.2624);%
\draw[argzero] (0.1858,0.3124) -- (0.1901,0.3227) -- (0.1926,0.3306) -- (0.1937,0.3354) -- (0.1945,0.3401) -- (0.1950,0.3449) -- (0.1951,0.3488) -- (0.1951,0.3528) -- (0.1947,0.3575) -- (0.1940,0.3623) -- (0.1932,0.3663) -- (0.1921,0.3702) -- (0.1906,0.3744) -- (0.1889,0.3783) -- (0.1869,0.3821) -- (0.1846,0.3860) -- (0.1820,0.3897) -- (0.1792,0.3931) -- (0.1764,0.3963) -- (0.1728,0.3998) -- (0.1691,0.4031) -- (0.1653,0.4061) -- (0.1607,0.4093) -- (0.1521,0.4147) -- (0.1425,0.4198) -- (0.1319,0.4248) -- (0.1024,0.4379) -- (0.0935,0.4423) -- (0.0863,0.4462) -- (0.0785,0.4512) -- (0.0709,0.4569) -- (0.0650,0.4623) -- (0.0594,0.4685) -- (0.0560,0.4731) -- (0.0535,0.4771) -- (0.0511,0.4817) -- (0.0493,0.4858) -- (0.0477,0.4906) -- (0.0464,0.4953) -- (0.0456,0.5001) -- (0.0450,0.5056) -- (0.0449,0.5104) -- (0.0451,0.5159) -- (0.0456,0.5207) -- (0.0467,0.5262) -- (0.0481,0.5318) -- (0.0496,0.5365) -- (0.0542,0.5476);%
\draw[argzero] (0.2031,0.5976) -- (0.2097,0.5980) -- (0.2163,0.5987) -- (0.2232,0.5999) -- (0.2290,0.6012) -- (0.2350,0.6030) -- (0.2402,0.6050) -- (0.2455,0.6075) -- (0.2502,0.6102) -- (0.2548,0.6133) -- (0.2588,0.6165) -- (0.2630,0.6205) -- (0.2666,0.6244) -- (0.2703,0.6292) -- (0.2735,0.6339) -- (0.2766,0.6395) -- (0.2794,0.6450);%
\draw[argzero] (0.4724,0.6007) -- (0.4701,0.5904) -- (0.4688,0.5832) -- (0.4677,0.5756) -- (0.4670,0.5682) -- (0.4668,0.5611) -- (0.4669,0.5547) -- (0.4674,0.5481) -- (0.4684,0.5413) -- (0.4698,0.5349) -- (0.4716,0.5286) -- (0.4740,0.5221) -- (0.4768,0.5159) -- (0.4798,0.5101) -- (0.4837,0.5040) -- (0.4877,0.4985) -- (0.4918,0.4935) -- (0.4967,0.4881) -- (0.5025,0.4826) -- (0.5085,0.4775) -- (0.5153,0.4723) -- (0.5223,0.4676) -- (0.5294,0.4633) -- (0.5374,0.4589) -- (0.5455,0.4549) -- (0.5528,0.4516) -- (0.5611,0.4483) -- (0.5703,0.4449) -- (0.5795,0.4417) -- (0.5991,0.4358) -- (0.6358,0.4257) -- (0.6512,0.4212) -- (0.6664,0.4163) -- (0.6806,0.4111) -- (0.6888,0.4077) -- (0.6962,0.4043) -- (0.7034,0.4007) -- (0.7106,0.3967) -- (0.7169,0.3929) -- (0.7231,0.3888) -- (0.7293,0.3843) -- (0.7345,0.3800) -- (0.7411,0.3740) -- (0.7468,0.3681) -- (0.7523,0.3615) -- (0.7569,0.3552) -- (0.7608,0.3488) -- (0.7643,0.3418) -- (0.7673,0.3346) -- (0.7696,0.3274) -- (0.7713,0.3203) -- (0.7725,0.3124) -- (0.7731,0.3045) -- (0.7732,0.2966) -- (0.7727,0.2886) -- (0.7717,0.2799) -- (0.7702,0.2712) -- (0.7676,0.2593);%
\draw[argzero] (0.6973,0.0883) -- (0.6917,0.0848) -- (0.6841,0.0806) -- (0.6767,0.0771) -- (0.6683,0.0735) -- (0.6519,0.0675) -- (0.6172,0.0558) -- (0.6015,0.0503) -- (0.5850,0.0440) -- (0.5701,0.0376) -- (0.5534,0.0297) -- (0.5366,0.0210) -- (0.5196,0.0115) -- (0.4851,-0.0087) -- (0.4706,-0.0170) -- (0.4544,-0.0257) -- (0.4385,-0.0337) -- (0.4207,-0.0416) -- (0.4028,-0.0487) -- (0.3851,-0.0550) -- (0.3481,-0.0675) -- (0.3317,-0.0735) -- (0.3233,-0.0771) -- (0.3159,-0.0806) -- (0.3083,-0.0848) -- (0.3027,-0.0883);%
\draw[cell] (-0.3100,-0.2150) -- (0.6900,-0.2150) -- (0.9300,0.6450) -- (-0.0700,0.6450) -- cycle;%
\node[zeroQ]  at (0.4726,0.6011) {};%
\node[poleQ]  at (0.7674,0.2589) {};%
\node[zeroQ]  at (0.2026,0.5975) {};%
\node[poleQ]  at (0.0374,0.2625) {};%
\node[zeroQ]  at (0.1057,0.0729) {};%
\node[poleQ]  at (-0.1057,-0.0729) {};%
\node[zeroQ]  at (-0.1843,0.0472) {};%
\node[poleQ]  at (0.1843,-0.0472) {};%
\node[zeroQ]  at (0.6981,0.0889) {};%
\node[poleQ]  at (0.3019,-0.0889) {};%
\node[zeroQ]  at (0.1854,0.3123) {};%
\node[poleQ]  at (0.0546,0.5477) {};%
\node[fixedpt]  at (0.0000,0.0000) {};%
\node[fixedpt]  at (0.5000,0.0000) {};%
\node[fixedpt]  at (0.1200,0.4300) {};%
\node[fixedpt]  at (0.6200,0.4300) {};%
\node[orbitpt] (Gorb0) at (-0.0625,0.1398) {};%
\node[orbitpt] (Gorb1) at (0.0625,-0.1398) {};%
}

\newcommand{\rootpath}{(0.4083,0.4300) -- (0.4081,0.4298) -- (0.3923,0.4135) -- (0.3767,0.3978) -- (0.3617,0.3822) -- (0.3476,0.3666) -- (0.3345,0.3509) -- (0.3227,0.3352) -- (0.3064,0.3096) -- (0.3064,0.3096) -- (0.2934,0.2839) -- (0.2875,0.2699) -- (0.2825,0.2567) -- (0.2785,0.2442) -- (0.2750,0.2325) -- (0.2721,0.2215) -- (0.2697,0.2113) -- (0.2676,0.2016) -- (0.2658,0.1925) -- (0.2642,0.1840) -- (0.2628,0.1759) -- (0.2616,0.1683) -- (0.2605,0.1611) -- (0.2595,0.1542) -- (0.2587,0.1477) -- (0.2579,0.1415) -- (0.2572,0.1356) -- (0.2566,0.1299) -- (0.2560,0.1245) -- (0.2555,0.1193) -- (0.2550,0.1143) -- (0.2545,0.1095) -- (0.2541,0.1048) -- (0.2537,0.1004) -- (0.2534,0.0960) -- (0.2531,0.0919) -- (0.2528,0.0878) -- (0.2525,0.0839) -- (0.2523,0.0801) -- (0.2520,0.0764) -- (0.2518,0.0728) -- (0.2516,0.0693) -- (0.2514,0.0658) -- (0.2513,0.0625) -- (0.2511,0.0592) -- (0.2509,0.0560) -- (0.2508,0.0529) -- (0.2507,0.0498) -- (0.2505,0.0468) -- (0.2504,0.0438) -- (0.2503,0.0408) -- (0.2502,0.0379) -- (0.2501,0.0351) -- (0.2501,0.0323) -- (0.2500,0.0295) -- (0.2499,0.0268) -- (0.2498,0.0240) -- (0.2498,0.0213) -- (0.2497,0.0186) -- (0.2497,0.0160) -- (0.2496,0.0133) -- (0.2496,0.0107) -- (0.2495,0.0081) -- (0.2495,0.0055) -- (0.2495,0.0028) -- (0.2495,0.0002) -- (0.2494,-0.0024) -- (0.2494,-0.0050) -- (0.2494,-0.0076) -- (0.2494,-0.0102) -- (0.2494,-0.0129) -- (0.2494,-0.0155) -- (0.2494,-0.0182) -- (0.2494,-0.0208) -- (0.2494,-0.0235) -- (0.2495,-0.0263) -- (0.2495,-0.0290) -- (0.2495,-0.0318) -- (0.2495,-0.0346) -- (0.2496,-0.0374) -- (0.2496,-0.0403) -- (0.2496,-0.0433) -- (0.2497,-0.0462) -- (0.2497,-0.0493) -- (0.2498,-0.0523) -- (0.2498,-0.0555) -- (0.2499,-0.0587) -- (0.2500,-0.0620) -- (0.2500,-0.0653) -- (0.2501,-0.0687) -- (0.2502,-0.0722) -- (0.2503,-0.0758) -- (0.2504,-0.0795) -- (0.2505,-0.0833) -- (0.2506,-0.0873) -- (0.2507,-0.0913) -- (0.2508,-0.0955) -- (0.2509,-0.0998) -- (0.2510,-0.1043) -- (0.2511,-0.1089) -- (0.2513,-0.1137) -- (0.2514,-0.1187) -- (0.2515,-0.1240) -- (0.2517,-0.1294) -- (0.2518,-0.1351) -- (0.2519,-0.1411) -- (0.2521,-0.1473) -- (0.2522,-0.1539) -- (0.2523,-0.1609) -- (0.2524,-0.1682) -- (0.2525,-0.1760) -- (0.2525,-0.1842) -- (0.2525,-0.1930) -- (0.2524,-0.2025) -- (0.2522,-0.2126) -- (0.2519,-0.2234) -- (0.2513,-0.2352) -- (0.2505,-0.2480) -- (0.2492,-0.2619) -- (0.2473,-0.2771) -- (0.2444,-0.2937) -- (0.2403,-0.3119) -- (0.2342,-0.3313) -- (0.2257,-0.3517) -- (0.2146,-0.3720) -- (0.2013,-0.3917) -- (0.1864,-0.4101) -- (0.1707,-0.4274) -- (0.1694,-0.4288) -- (0.1683,-0.4300)}
\newcommand{\rootpathW}{(-0.4083,-0.4300) -- (-0.4081,-0.4298) -- (-0.3923,-0.4135) -- (-0.3767,-0.3978) -- (-0.3617,-0.3822) -- (-0.3476,-0.3666) -- (-0.3345,-0.3509) -- (-0.3227,-0.3352) -- (-0.3064,-0.3096) -- (-0.3064,-0.3096) -- (-0.2934,-0.2839) -- (-0.2875,-0.2699) -- (-0.2825,-0.2567) -- (-0.2785,-0.2442) -- (-0.2750,-0.2325) -- (-0.2721,-0.2215) -- (-0.2697,-0.2113) -- (-0.2676,-0.2016) -- (-0.2658,-0.1925) -- (-0.2642,-0.1840) -- (-0.2628,-0.1759) -- (-0.2616,-0.1683) -- (-0.2605,-0.1611) -- (-0.2595,-0.1542) -- (-0.2587,-0.1477) -- (-0.2579,-0.1415) -- (-0.2572,-0.1356) -- (-0.2566,-0.1299) -- (-0.2560,-0.1245) -- (-0.2555,-0.1193) -- (-0.2550,-0.1143) -- (-0.2545,-0.1095) -- (-0.2541,-0.1048) -- (-0.2537,-0.1004) -- (-0.2534,-0.0960) -- (-0.2531,-0.0919) -- (-0.2528,-0.0878) -- (-0.2525,-0.0839) -- (-0.2523,-0.0801) -- (-0.2520,-0.0764) -- (-0.2518,-0.0728) -- (-0.2516,-0.0693) -- (-0.2514,-0.0658) -- (-0.2513,-0.0625) -- (-0.2511,-0.0592) -- (-0.2509,-0.0560) -- (-0.2508,-0.0529) -- (-0.2507,-0.0498) -- (-0.2505,-0.0468) -- (-0.2504,-0.0438) -- (-0.2503,-0.0408) -- (-0.2502,-0.0379) -- (-0.2501,-0.0351) -- (-0.2501,-0.0323) -- (-0.2500,-0.0295) -- (-0.2499,-0.0268) -- (-0.2498,-0.0240) -- (-0.2498,-0.0213) -- (-0.2497,-0.0186) -- (-0.2497,-0.0160) -- (-0.2496,-0.0133) -- (-0.2496,-0.0107) -- (-0.2495,-0.0081) -- (-0.2495,-0.0055) -- (-0.2495,-0.0028) -- (-0.2495,-0.0002) -- (-0.2494,0.0024) -- (-0.2494,0.0050) -- (-0.2494,0.0076) -- (-0.2494,0.0102) -- (-0.2494,0.0129) -- (-0.2494,0.0155) -- (-0.2494,0.0182) -- (-0.2494,0.0208) -- (-0.2494,0.0235) -- (-0.2495,0.0263) -- (-0.2495,0.0290) -- (-0.2495,0.0318) -- (-0.2495,0.0346) -- (-0.2496,0.0374) -- (-0.2496,0.0403) -- (-0.2496,0.0433) -- (-0.2497,0.0462) -- (-0.2497,0.0493) -- (-0.2498,0.0523) -- (-0.2498,0.0555) -- (-0.2499,0.0587) -- (-0.2500,0.0620) -- (-0.2500,0.0653) -- (-0.2501,0.0687) -- (-0.2502,0.0722) -- (-0.2503,0.0758) -- (-0.2504,0.0795) -- (-0.2505,0.0833) -- (-0.2506,0.0873) -- (-0.2507,0.0913) -- (-0.2508,0.0955) -- (-0.2509,0.0998) -- (-0.2510,0.1043) -- (-0.2511,0.1089) -- (-0.2513,0.1137) -- (-0.2514,0.1187) -- (-0.2515,0.1240) -- (-0.2517,0.1294) -- (-0.2518,0.1351) -- (-0.2519,0.1411) -- (-0.2521,0.1473) -- (-0.2522,0.1539) -- (-0.2523,0.1609) -- (-0.2524,0.1682) -- (-0.2525,0.1760) -- (-0.2525,0.1842) -- (-0.2525,0.1930) -- (-0.2524,0.2025) -- (-0.2522,0.2126) -- (-0.2519,0.2234) -- (-0.2513,0.2352) -- (-0.2505,0.2480) -- (-0.2492,0.2619) -- (-0.2473,0.2771) -- (-0.2444,0.2937) -- (-0.2403,0.3119) -- (-0.2342,0.3313) -- (-0.2257,0.3517) -- (-0.2146,0.3720) -- (-0.2013,0.3917) -- (-0.1864,0.4101) -- (-0.1707,0.4274) -- (-0.1694,0.4288) -- (-0.1683,0.4300)}
\newcommand{\rootregR}{(0.4083,0.4300) -- (0.4081,0.4298) -- (0.3923,0.4135) -- (0.3767,0.3978) -- (0.3617,0.3822) -- (0.3476,0.3666) -- (0.3345,0.3509) -- (0.3227,0.3352) -- (0.3064,0.3096) -- (0.3064,0.3096) -- (0.2934,0.2839) -- (0.2875,0.2699) -- (0.2825,0.2567) -- (0.2785,0.2442) -- (0.2750,0.2325) -- (0.2721,0.2215) -- (0.2697,0.2113) -- (0.2676,0.2016) -- (0.2658,0.1925) -- (0.2642,0.1840) -- (0.2628,0.1759) -- (0.2616,0.1683) -- (0.2605,0.1611) -- (0.2595,0.1542) -- (0.2587,0.1477) -- (0.2579,0.1415) -- (0.2572,0.1356) -- (0.2566,0.1299) -- (0.2560,0.1245) -- (0.2555,0.1193) -- (0.2550,0.1143) -- (0.2545,0.1095) -- (0.2541,0.1048) -- (0.2537,0.1004) -- (0.2534,0.0960) -- (0.2531,0.0919) -- (0.2528,0.0878) -- (0.2525,0.0839) -- (0.2523,0.0801) -- (0.2520,0.0764) -- (0.2518,0.0728) -- (0.2516,0.0693) -- (0.2514,0.0658) -- (0.2513,0.0625) -- (0.2511,0.0592) -- (0.2509,0.0560) -- (0.2508,0.0529) -- (0.2507,0.0498) -- (0.2505,0.0468) -- (0.2504,0.0438) -- (0.2503,0.0408) -- (0.2502,0.0379) -- (0.2501,0.0351) -- (0.2501,0.0323) -- (0.2500,0.0295) -- (0.2499,0.0268) -- (0.2498,0.0240) -- (0.2498,0.0213) -- (0.2497,0.0186) -- (0.2497,0.0160) -- (0.2496,0.0133) -- (0.2496,0.0107) -- (0.2495,0.0081) -- (0.2495,0.0055) -- (0.2495,0.0028) -- (0.2495,0.0002) -- (0.2494,-0.0024) -- (0.2494,-0.0050) -- (0.2494,-0.0076) -- (0.2494,-0.0102) -- (0.2494,-0.0129) -- (0.2494,-0.0155) -- (0.2494,-0.0182) -- (0.2494,-0.0208) -- (0.2494,-0.0235) -- (0.2495,-0.0263) -- (0.2495,-0.0290) -- (0.2495,-0.0318) -- (0.2495,-0.0346) -- (0.2496,-0.0374) -- (0.2496,-0.0403) -- (0.2496,-0.0433) -- (0.2497,-0.0462) -- (0.2497,-0.0493) -- (0.2498,-0.0523) -- (0.2498,-0.0555) -- (0.2499,-0.0587) -- (0.2500,-0.0620) -- (0.2500,-0.0653) -- (0.2501,-0.0687) -- (0.2502,-0.0722) -- (0.2503,-0.0758) -- (0.2504,-0.0795) -- (0.2505,-0.0833) -- (0.2506,-0.0873) -- (0.2507,-0.0913) -- (0.2508,-0.0955) -- (0.2509,-0.0998) -- (0.2510,-0.1043) -- (0.2511,-0.1089) -- (0.2513,-0.1137) -- (0.2514,-0.1187) -- (0.2515,-0.1240) -- (0.2517,-0.1294) -- (0.2518,-0.1351) -- (0.2519,-0.1411) -- (0.2521,-0.1473) -- (0.2522,-0.1539) -- (0.2523,-0.1609) -- (0.2524,-0.1682) -- (0.2525,-0.1760) -- (0.2525,-0.1842) -- (0.2525,-0.1930) -- (0.2524,-0.2025) -- (0.2522,-0.2126) -- (0.2519,-0.2234) -- (0.2513,-0.2352) -- (0.2505,-0.2480) -- (0.2492,-0.2619) -- (0.2473,-0.2771) -- (0.2444,-0.2937) -- (0.2403,-0.3119) -- (0.2342,-0.3313) -- (0.2257,-0.3517) -- (0.2146,-0.3720) -- (0.2013,-0.3917) -- (0.1864,-0.4101) -- (0.1707,-0.4274) -- (0.1694,-0.4288) -- (0.1683,-0.4300) -- (0.3800,-0.4300) -- (0.6200,0.4300) -- cycle}
\newcommand{\rootregL}{(-0.4083,-0.4300) -- (-0.4081,-0.4298) -- (-0.3923,-0.4135) -- (-0.3767,-0.3978) -- (-0.3617,-0.3822) -- (-0.3476,-0.3666) -- (-0.3345,-0.3509) -- (-0.3227,-0.3352) -- (-0.3064,-0.3096) -- (-0.3064,-0.3096) -- (-0.2934,-0.2839) -- (-0.2875,-0.2699) -- (-0.2825,-0.2567) -- (-0.2785,-0.2442) -- (-0.2750,-0.2325) -- (-0.2721,-0.2215) -- (-0.2697,-0.2113) -- (-0.2676,-0.2016) -- (-0.2658,-0.1925) -- (-0.2642,-0.1840) -- (-0.2628,-0.1759) -- (-0.2616,-0.1683) -- (-0.2605,-0.1611) -- (-0.2595,-0.1542) -- (-0.2587,-0.1477) -- (-0.2579,-0.1415) -- (-0.2572,-0.1356) -- (-0.2566,-0.1299) -- (-0.2560,-0.1245) -- (-0.2555,-0.1193) -- (-0.2550,-0.1143) -- (-0.2545,-0.1095) -- (-0.2541,-0.1048) -- (-0.2537,-0.1004) -- (-0.2534,-0.0960) -- (-0.2531,-0.0919) -- (-0.2528,-0.0878) -- (-0.2525,-0.0839) -- (-0.2523,-0.0801) -- (-0.2520,-0.0764) -- (-0.2518,-0.0728) -- (-0.2516,-0.0693) -- (-0.2514,-0.0658) -- (-0.2513,-0.0625) -- (-0.2511,-0.0592) -- (-0.2509,-0.0560) -- (-0.2508,-0.0529) -- (-0.2507,-0.0498) -- (-0.2505,-0.0468) -- (-0.2504,-0.0438) -- (-0.2503,-0.0408) -- (-0.2502,-0.0379) -- (-0.2501,-0.0351) -- (-0.2501,-0.0323) -- (-0.2500,-0.0295) -- (-0.2499,-0.0268) -- (-0.2498,-0.0240) -- (-0.2498,-0.0213) -- (-0.2497,-0.0186) -- (-0.2497,-0.0160) -- (-0.2496,-0.0133) -- (-0.2496,-0.0107) -- (-0.2495,-0.0081) -- (-0.2495,-0.0055) -- (-0.2495,-0.0028) -- (-0.2495,-0.0002) -- (-0.2494,0.0024) -- (-0.2494,0.0050) -- (-0.2494,0.0076) -- (-0.2494,0.0102) -- (-0.2494,0.0129) -- (-0.2494,0.0155) -- (-0.2494,0.0182) -- (-0.2494,0.0208) -- (-0.2494,0.0235) -- (-0.2495,0.0263) -- (-0.2495,0.0290) -- (-0.2495,0.0318) -- (-0.2495,0.0346) -- (-0.2496,0.0374) -- (-0.2496,0.0403) -- (-0.2496,0.0433) -- (-0.2497,0.0462) -- (-0.2497,0.0493) -- (-0.2498,0.0523) -- (-0.2498,0.0555) -- (-0.2499,0.0587) -- (-0.2500,0.0620) -- (-0.2500,0.0653) -- (-0.2501,0.0687) -- (-0.2502,0.0722) -- (-0.2503,0.0758) -- (-0.2504,0.0795) -- (-0.2505,0.0833) -- (-0.2506,0.0873) -- (-0.2507,0.0913) -- (-0.2508,0.0955) -- (-0.2509,0.0998) -- (-0.2510,0.1043) -- (-0.2511,0.1089) -- (-0.2513,0.1137) -- (-0.2514,0.1187) -- (-0.2515,0.1240) -- (-0.2517,0.1294) -- (-0.2518,0.1351) -- (-0.2519,0.1411) -- (-0.2521,0.1473) -- (-0.2522,0.1539) -- (-0.2523,0.1609) -- (-0.2524,0.1682) -- (-0.2525,0.1760) -- (-0.2525,0.1842) -- (-0.2525,0.1930) -- (-0.2524,0.2025) -- (-0.2522,0.2126) -- (-0.2519,0.2234) -- (-0.2513,0.2352) -- (-0.2505,0.2480) -- (-0.2492,0.2619) -- (-0.2473,0.2771) -- (-0.2444,0.2937) -- (-0.2403,0.3119) -- (-0.2342,0.3313) -- (-0.2257,0.3517) -- (-0.2146,0.3720) -- (-0.2013,0.3917) -- (-0.1864,0.4101) -- (-0.1707,0.4274) -- (-0.1694,0.4288) -- (-0.1683,0.4300) -- (-0.3800,0.4300) -- (-0.6200,-0.4300) -- cycle}

\AtBeginDocument{\binoppenalty=10000 \relpenalty=10000 }
\makeatletter
\patchcmd{\section}{{0.8cm \@plus1ex \@minus .2ex}{0.5cm}}{{0.5cm \@plus.6ex \@minus .2ex}{0.26cm}}{}{\PatchFailed}
\AtBeginDocument{\appto\bibfont{\fontsize{9}{9.95}\selectfont}\patchcmd{\bibsection}{\baselineskip26\p@}{\baselineskip12\p@}{}{\PatchFailed}%
 \patchcmd{\bibsection}{\addvspace{19\p@}}{\addvspace{8\p@}}{}{\PatchFailed}}
\patchcmd{\subsection}{{.8cm \@plus1ex \@minus .2ex}{.5cm}}{{.42cm \@plus.6ex \@minus .2ex}{.22cm}}{}{\PatchFailed}
\appto\normalsize{\abovedisplayskip 6\p@ \@plus1.5\p@ \@minus2.5\p@
 \belowdisplayskip\abovedisplayskip \abovedisplayshortskip\abovedisplayskip \belowdisplayshortskip\abovedisplayskip}
\makeatother
\AtBeginDocument{\normalsize\predisplaypenalty=150 \postdisplaypenalty=0
 \setlength{\textfloatsep}{12pt plus 2pt minus 3pt}\setlength{\dbltextfloatsep}{12pt plus 2pt minus 3pt}%
 \setlength{\floatsep}{10pt plus 2pt minus 2pt}\setlength{\dblfloatsep}{10pt plus 2pt minus 2pt}}
\setlist[itemize]{topsep=3pt plus 1pt,itemsep=1.5pt plus .5pt,parsep=0pt,partopsep=0pt}
\begin{document}

\title{The Elliptic Beta Integral, the Bethe Ansatz, and \texorpdfstring{$Q4$}{Q4}}

\author{Ilmar Gahramanov}
\email{ilmar.gahramanov@bogazici.edu.tr}
\affiliation{Department of Physics, Bo\u{g}azi\c{c}i University, 34342 Bebek, Istanbul, T\"urkiye}
\affiliation{Center for Mathematics and its Applications, Khazar University, Mehseti St.\ 41, AZ1096, Baku, Azerbaijan}
\author{\.{I}smail K{\i}l{\i}\c{c}}
\email{ismail.kilic@ens.psl.eu}
\affiliation{Department of Physics, Bo\u{g}azi\c{c}i University, 34342 Bebek, Istanbul, T\"urkiye}
\affiliation{D\'epartement de Physique, \'Ecole Normale Sup\'erieure, Universit\'e PSL, 24 rue Lhomond, 75005 Paris, France}
\author{Reyhan Yumu\c{s}ak}
\email{reyhan.yumusak@campus.lmu.de}
\affiliation{Department of Physics, Bo\u{g}azi\c{c}i University, 34342 Bebek, Istanbul, T\"urkiye}
\affiliation{Physics Department, Ludwig Maximilian University of Munich \& Technical University of Munich, Munich, Germany}

\date{\today}

\begin{abstract}
We study the elliptic beta integral, the superconformal index of the $SU(2)$ gauge theory with six fundamental chiral multiplets, by means of the Bethe Ansatz formula. For nomes $p=h^a$ and $q=h^b$ with coprime $a$ and $b$, we find the contributing Bethe root in closed form and express the integral through $ab$ shifted values of the integrand. We give a direct proof of the resulting identity. In the corresponding lattice model the Bethe root is the solution of the discrete integrable equation Q4. We also show that the twisted superpotentials of Seiberg-dual $USp(2N_c)$ theories agree at the Bethe roots up to a quadratic polynomial in the chemical potentials. This leads to an analytic proof of the identity for fibering operators proposed by Closset, Kim and Willett, and to Bloch's relation for the elliptic dilogarithm. In the limit of chiral symmetry breaking, the motion of the Bethe root produces the delta functions in the index.
\end{abstract}

\maketitle

\section{Introduction}

The superconformal index of a four-dimensional $\mathcal N=1$ gauge theory \cite{Romelsberger:2005eg,Kinney:2005ej,Dolan:2008qi} is an elliptic hypergeometric integral, and the equality of the indices of Seiberg dual theories \cite{Seiberg:1994pq} follows from non-trivial identities for such integrals, see \cite{Spiridonov:2009za,Gahramanov:2013xsa,Gahramanov:2013gpo,Gahramanov:2015tta} and references therein.

Closset, Kim and Willett \cite{Closset:2017bse} and Benini and Milan \cite{Benini:2018mlo} obtained another representation of the index, as a sum over solutions to a set of transcendental equations called the Bethe Ansatz equations. This formula plays a prominent role in the study of supersymmetric black holes \cite{Benini:2018ywd,GonzalezLezcano:2019nca,Lanir:2019abx,Aharony:2021zkr,Fazzi:2026bh,Eghrari:2026bc} and of other gravity solutions \cite{Colombo:2026ts}, and it was tested at finite rank in \cite{GonzalezLezcano:2021bfz,Benini:2021ano}.

The Bethe Ansatz equations are the vacuum equations of an effective two-dimensional theory. They are complicated, and their solutions are often found numerically or by algebraic methods. Exact solutions for toric quivers with $SU(2)$ gauge nodes were obtained in \cite{Amariti:2025vjd}, and new families of solutions for necklace quivers were found in \cite{Amariti:2026new}. In \cite{DeMarco:2026wud} the equations were rewritten as polynomial equations in the Weierstrass functions, and $\mathcal N=2$ $SU(2)$ SQCD with four flavors was studied. A polynomial method which applies to any $\mathcal N=1$ theory was developed in \cite{Eghrari:2026hhq} and used to solve the equations for $\mathcal N=4$ theories and for several quivers. The solutions of the Bethe Ansatz equations were related to the saddle points of the Cardy-like limit of the index in \cite{Eghrari:2026bc}\footnote{The contour issues in the Bethe Ansatz derivation for the Schur index are discussed in \cite{Li:2026bch}. The topologically twisted index of three-dimensional theories is also a sum over Bethe vacua. For recent results at finite rank see \cite{Peng:2026ads} for the ADHM theory and \cite{Faedo:2026abjm,Hosseini:2026cm} for the ABJM theory.}.

We first consider a theory with a single contributing Bethe vacuum. This is the $SU(2)$ gauge theory with six fundamental chiral multiplets, whose index is the elliptic beta integral \cite{Spiridonov:2001}\footnote{The integrand is the ground state density of the van Diejen model \cite{Spiridonov:2007cs}.}. Let $p=h^a$ and $q=h^b$ with coprime $a$ and $b$. By the counting of \cite{Closset:2017bse} this theory has one non-trivial Weyl orbit of Bethe roots, represented by $\zh$ and $\zh^{-1}$ on $\mathbb C^\times/h^{\mathbb Z}$. We find it in closed form in (\ref{eq:root}). Let $\Z$ be the integrand of the index, $Q$ the Bethe Ansatz operator, and $H=z\,\partial_zQ$. Then the index is
\begin{equation}\label{eq:BAintro}
I=\frac{(p;p)_\infty(q;q)_\infty}{H(\zh)}\sum_{m=1}^{ab}\Z(\zh h^{-m}).
\end{equation}
Substituting the Jacobian and the value of the integral, we obtain our main identity (\ref{eq:claim}), which expresses a product of fifteen elliptic gamma functions through $ab$ shifted values of the integrand. For $p=q$ there is just one value. We prove this identity without using the integral.

The sum in (\ref{eq:BAintro}) is finite because of the choice of the poles. The integral was expressed through bilinear combinations of infinite ${}_{10}V_9$ series in \cite{Spiridonov:series}, and a convergent residue expansion was obtained in \cite{vanLeuven:2025gwr}. These constructions use the poles of the original integrand. In the contour argument of Benini and Milan \cite{Benini:2018mlo} these poles cancel in a finite annulus, and the remaining poles come from $1/(1-Q)$. The integers $a$ and $b$ determine how many representatives of each solution lie in the annulus.

The same formula has an interpretation in statistical mechanics. Bazhanov and Sergeev showed \cite{Bazhanov:2010kz} that the elliptic beta integral is a star-triangle relation for an integrable lattice model, and that near a root of unity its saddle point equation is the three-leg form of the discrete integrable equation Q4. This is an example of the gauge/YBE correspondence \cite{Spiridonov:2010em,Yamazaki:2018xbx,Gahramanov:2015cva,Gahramanov:2016ilb,Gahramanov:2017ysd,Gahramanov:2022qge,Mullahasanoglu:2025ont}. Kels and Yamazaki identified the saddle point equation with the vacuum equation of an effective two-dimensional gauge theory \cite{Kels:2017vbc}. We show that at finite nomes the Bethe Ansatz equation itself is this three-leg equation, and that the Bethe root is the solution of Adler's affine-linear form of Q4.

The solutions of the Bethe Ansatz equation are the critical points of a twisted superpotential built from dilogarithms. We show that the superpotentials of the two dual theories agree at the Bethe root up to a quadratic polynomial in the chemical potentials. The derivative of this statement with respect to the chemical potentials gives the equations which determine the root. Its derivative with respect to the modulus $\omega$, where $h=e^{2\pi i\omega}$, gives an identity for the fibering operators of the dual $USp(2N_c)$ theories. For six chiral multiplets and equal nomes it recovers the evaluation of the index. The single-valued version of the same statement is Bloch's relation for the elliptic dilogarithm \cite{Bloch:2000}, applied to the Bethe Ansatz operator.

Finally, we consider the limit in which the chiral symmetry is broken\footnote{There is a similar breaking of the flavor symmetry in three-dimensional $\mathcal N=2$ supersymmetric gauge theories, which can also be studied by means of the superconformal index \cite{Gahramanov:2023lwk}.}. The index then becomes a sum of delta functions \cite{Spiridonov:2014cxa}. We obtain these delta functions, together with their coefficients, from the motion of the Bethe root near their support.

The link between these results is the divisor of $1-Q$. Its non-trivial zeros give the spins solving Q4. The factorization of $1-Q$, evaluated at the flavor fugacities, gives the relations for the flux operators, and its derivative at the Bethe root gives the Jacobian in the finite sum. The same zeros enter Bloch's relation, which leads back to the fibering identity.

Closset, Kim and Willett reduced the matching of the fibering operators of dual symplectic gauge theories to an elliptic gamma identity \cite{Closset:2017bse}. They proved the corresponding relations for the flux operators and left a direct analytic proof of the fibering identity open. We give such a proof for all $N_f$.

While we were working on this subject, the paper \cite{Cheng:2026ebv} appeared, where the Bethe Ansatz equation of the $\mathcal N=4$ theory with gauge group $SU(2)$ is made linear in the Weierstrass functions and is used to test S-duality. The methods are similar to ours, but the theory and the duality considered there are different.

The rest of this paper is organized as follows. In Section~\ref{sec:functions}, we collect the properties of the special functions. In Section~\ref{sec:ebi}, we describe the elliptic beta integral and the Bethe Ansatz formula. In Section~\ref{sec:solve}, we solve the Bethe Ansatz equation. In Section~\ref{sec:main}, we show that the Weyl-fixed solutions do not contribute and obtain the main formula, which is proved in Section~\ref{sec:proof}. Section~\ref{sec:str} explains the correspondence with the star-triangle relation and Q4, and Section~\ref{sec:dilog} the role of the twisted superpotential and of the elliptic dilogarithm. These two sections can be read largely independently of Section~\ref{sec:proof}. In Section~\ref{sec:csb}, we discuss chiral symmetry breaking. We conclude with a few remarks and open problems in Section~\ref{sec:concl}.

\section{Theta and elliptic gamma functions}\label{sec:functions}

We refer to \cite{Spiridonov:2008,Rosengren:2016lec} for more details on the functions of this section. For $0<|k|<1$ let $(x;k)_\infty=\prod_{j\ge0}(1-xk^j)$. The theta function
\begin{equation}\label{eq:thdef}
\theta(x;k)=(x;k)_\infty(k/x;k)_\infty
\end{equation}
is holomorphic for $x\ne0$ and has simple zeros at $x\in k^{\mathbb Z}$. Near $x=1$ one has $\theta(x;k)\simeq(1-x)(k;k)_\infty^2$. It is quasi-periodic,
\begin{gather}
\theta(kx;k)=\theta(1/x;k)=-x^{-1}\theta(x;k),\label{eq:th1}\\
\theta(k^Nx;k)=(-x)^{-N}k^{-N(N-1)/2}\,\theta(x;k),\label{eq:th2}
\end{gather}
for every integer $N$. We write $f(xy^{\pm1})=f(xy)f(x/y)$.

A meromorphic function $f$ on $\mathbb C^\times$ is called elliptic with nome $k$ if $f(kx)=f(x)$. We use two classical facts \cite{Freitag:2009}:
\begin{itemize}
\item[(E1)] an elliptic function without poles is constant;
\item[(E2)] a non-constant elliptic function has equally many zeros and poles modulo $k^{\mathbb Z}$, counted with multiplicity. A function with $d$ poles is said to be of order $d$, and it takes every value $d$ times.
\end{itemize}
The function which we need most is
\begin{equation}\label{eq:example}
f(x)=\frac{\theta(cx^{\pm1};k)}{\theta(dx^{\pm1};k)} .
\end{equation}
By (\ref{eq:th1}) the numerator and the denominator are multiplied by the same factor under $x\to kx$, so $f$ is elliptic. It has order two and satisfies $f(1/x)=f(x)$. Therefore it takes a generic value at exactly one pair of points $x$, $1/x$ modulo $k^{\mathbb Z}$.

For $0<|p|,|q|<1$ the elliptic gamma function is
\begin{equation}\label{eq:Gdef}
\G(z;p,q)=\prod_{j,k=0}^{\infty}\frac{1-z^{-1}p^{j+1}q^{k+1}}{1-zp^jq^k}.
\end{equation}
We write $\G(z)$ when the nomes are clear. It has poles at $z=p^{-j}q^{-k}$ and zeros at $z=p^{j+1}q^{k+1}$ with $j,k\ge0$, and it satisfies
\begin{gather}
\G(pz)=\theta(z;q)\,\G(z),\qquad \G(qz)=\theta(z;p)\,\G(z),\label{eq:G1}\\
\G(z)\,\G(pq/z)=1,\label{eq:G2}\\
\frac1{\G(w)\G(w^{-1})}=\theta(w;p)\,\theta(w^{-1};q),\label{eq:G3}\\
\G(z)\simeq\frac{1}{(1-z)\,(p;p)_\infty(q;q)_\infty}\quad (z\to1).\label{eq:G4}
\end{gather}

\section{The elliptic beta integral and the Bethe Ansatz formula}\label{sec:ebi}

\subsection{The elliptic beta integral and Seiberg duality}

Let $t_1,\dots,t_6$ be complex numbers with $|t_i|<1$ satisfying the balancing condition
\begin{equation}\label{eq:bal}
\prod_{i=1}^6t_i=pq .
\end{equation}
The elliptic beta integral is the identity \cite{Spiridonov:2001}
\begin{equation}\label{eq:ebi}
\frac{(p;p)_\infty(q;q)_\infty}{2}\int_{\mathbb T}\Z(z)\,\frac{dz}{2\pi iz}=\prod_{1\le i<j\le6}\G(t_it_j),
\end{equation}
where $\mathbb T$ is the unit circle and, by (\ref{eq:G3}), the integrand is
\begin{align}\label{eq:Z}
\Z(z)&=\frac{\prod_{i=1}^6\G(t_iz^{\pm1})}{\G(z^{\pm2})}\nonumber\\
&=\theta(z^2;p)\,\theta(z^{-2};q)\prod_{i=1}^6\G(t_iz^{\pm1}).
\end{align}
It satisfies $\Z(1/z)=\Z(z)$, which reflects the Weyl group of $SU(2)$. The two sides of (\ref{eq:ebi}) are the superconformal indices of the following theories.
\begin{itemize}
\item \textbf{Theory A:} $SU(2)$ gauge theory with six chiral multiplets in the fundamental representation. The variable $z$ is the gauge fugacity, and $t_i$ are the fugacities of the flavor group $SU(6)$ combined with the R-symmetry\footnote{Namely, $t_i=(pq)^{r_i/2}v_i$, where the R-charges satisfy $\sum_ir_i=2$ and the flavor fugacities satisfy $\prod_iv_i=1$. This is the origin of (\ref{eq:bal}).}.
\item \textbf{Theory B:} a theory without gauge degrees of freedom, with fifteen chiral multiplets of fugacities $t_it_j$, $i<j$. These are the mesons, i.e. the gauge-invariant bilinears of the chiral multiplets of Theory A.
\end{itemize}
The two theories are Seiberg dual, so their indices coincide~\cite{Dolan:2008qi}.

\subsection{From the integral to a sum over Bethe roots}\label{sec:BA}

\begin{figure}[t]
\centering
\begin{tikzpicture}[scale=0.88,>=Stealth]
\fill[black!6,even odd rule] (0,0) circle (3.70) (0,0) circle (1.35);
\draw[->,cInk,line width=0.4pt] (-4.05,0)--(4.15,0) node[below,black,lab]{$\mathrm{Re}\,z$};
\draw[->,cInk,line width=0.4pt] (0,-3.95)--(0,4.1) node[right,black,lab]{$\mathrm{Im}\,z$};
\draw[cInk,line width=0.6pt,dashed] (0,0) circle (1.08);
\draw[line width=1pt,postaction={decorate},decoration={markings,mark=at position 0.235 with {\arrow{>}}}] (0,0) circle (1.35);
\draw[line width=1pt,postaction={decorate},decoration={markings,mark=at position 0.215 with {\arrow{>}}}] (0,0) circle (3.70);
\foreach \t in {32,-32}{
 \draw[cOrb!45,line width=0.6pt] (\t:1.08)--(\t:2.96);
 \node[orbitopen] at (\t:1.08) {};
 \foreach \r in {1.51,2.12,2.96}{\node[orbitpt] at (\t:\r) {};}
}
\draw[cFix!50,line width=0.8pt] (180:1.08)--(180:2.96);
\node[fixedopen] at (180:1.08) {};
\foreach \r in {1.51,2.12,2.96}{\node[fixedpt] at (180:\r) {};}
\foreach \r in {1.62,2.27,3.17}{\node[poleQ,minimum size=5pt] at (130:\r) {};}
\node[lab,cOrb!80!black] at (30:0.72) {$\zh$};
\node[lab,cOrb!80!black] at (-31:0.66) {$\zh^{-1}$};
\node[lab,cFix!90!black] at (163:0.78) {$z_0$};
\node[lab,cOrb!80!black,anchor=south,inner sep=4pt] at (32:2.96) {$\zh h^{-3}$};
\node[lab,cOrb!80!black,anchor=north,inner sep=2pt] at (-34.5:3.0) {$\zh^{-1}h^{-3}$};
\node[lab,cFix!90!black,anchor=north] at (182.5:2.90) {$z_0h^{-3}$};
\node[lab,anchor=west] at ($(130:3.17)+(0.10,0.04)$) {$t_i^{-1}h^{-2}$};
\node[lab,anchor=west] at ($(130:2.27)+(0.10,0.04)$) {$t_i^{-1}h^{-1}$};
\node[lab,anchor=east] at ($(130:1.62)+(-0.10,0.04)$) {$t_i^{-1}$};
\draw[cInk,line width=0.4pt] (-68:1.35)--(-62:1.95) node[tag,fill=black!6,anchor=north,text=black]{$|z|=r_0$};
\draw[cInk,line width=0.4pt] (-112:1.08)--(-117:1.95) node[tag,fill=black!6,anchor=north,text=black]{$|z|=1$};
\node[lab,anchor=north west] at (-54:3.70) {$|z|=r_0|h|^{-ab}$};
\end{tikzpicture}
\caption{The contour argument of Section~\ref{sec:BA}, drawn for real $0<h<1$ and $ab=3$. The index is given by the residues in the shaded annulus. The open circles, placed schematically on the dashed unit circle, denote $\zh$ and $\zh^{-1}$, and the filled circles are their shifts. The squares are a Weyl-fixed solution, here $z_0=-1$, and its shifts, whose total contribution vanishes. The crosses are poles of the integrand, which are canceled by the poles of $1-Q$.}
\label{fig:contour}
\end{figure}
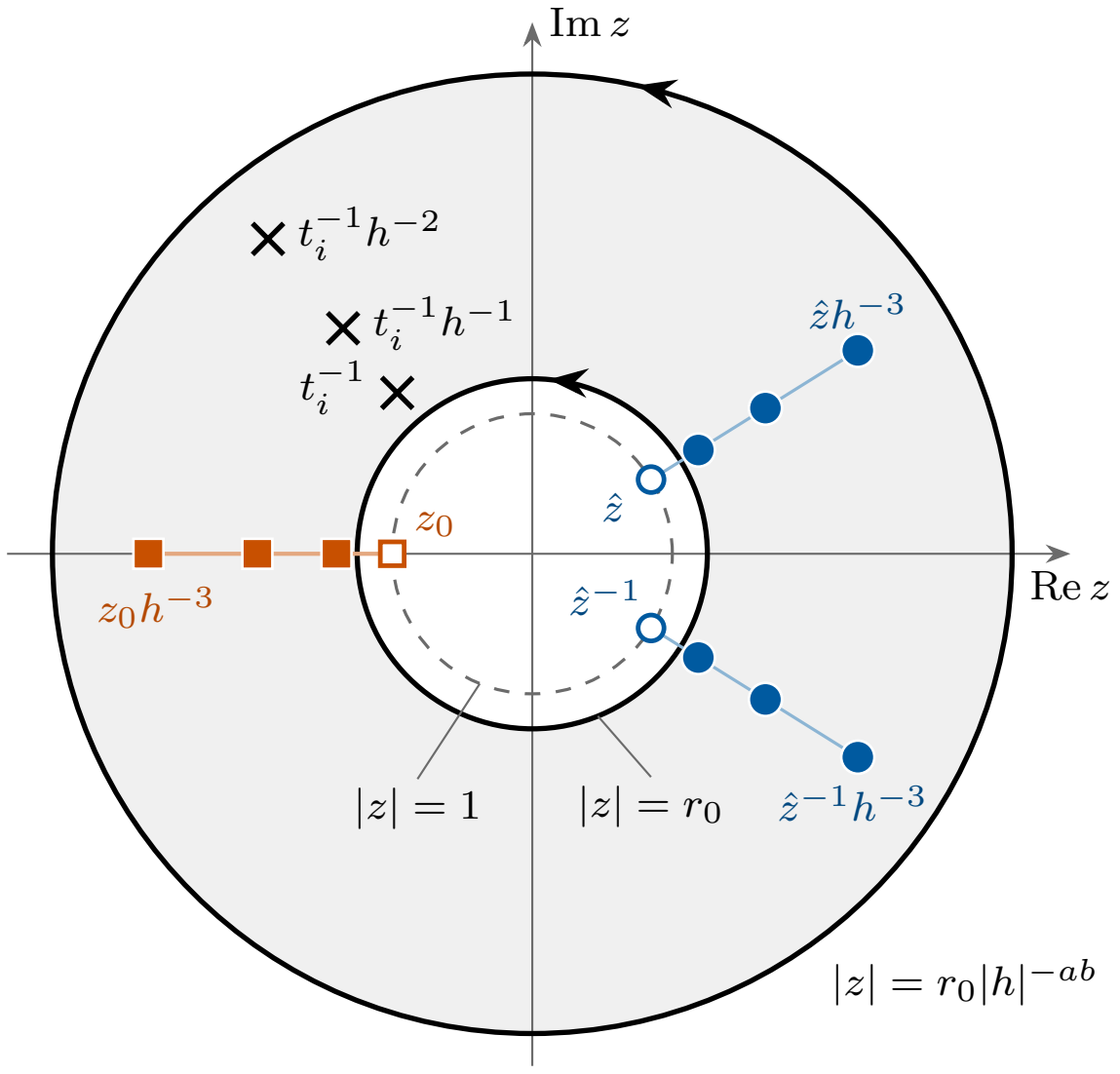

Assume now that the nomes are commensurate,
\begin{equation}\label{eq:pq}
p=h^a,\qquad q=h^b,
\end{equation}
where $0<|h|<1$ and $a$, $b$ are coprime positive integers\footnote{For the $\mathcal N=4$ theory the contributions to the Bethe Ansatz formula with $a\neq b$ were studied in \cite{Aharony:2024ntg}. For quiver theories see \cite{Benini:2020gjh}. For a different class of dualities, an index identity for Kutasov-Schwimmer duality with two flavors at independent nomes was proved in \cite{Huang:2026sci}.}. We recall the argument of Benini and Milan \cite{Benini:2018mlo} in our example. Since $h^{ab}=p^b=q^a$, the relations (\ref{eq:G1}) give
\begin{gather}
\Z(zh^{-ab})=Q(z)\,\Z(z),\label{eq:shift}\\
Q(z)=z^{\,6-2(a+b)}\prod_{i=1}^{6}\frac{\theta(t_i/z;h)}{\theta(t_iz;h)} .\label{eq:Q}
\end{gather}
The function $Q$ is called the Bethe Ansatz operator. We will see in Section~\ref{sec:count} that it is elliptic, $Q(hz)=Q(z)$. Choose a radius $r_0$ slightly larger than one\footnote{More precisely, $1<r_0<\min_i|t_i|^{-1}$, and no pole of $\Z/(1-Q)$ lies on the circles of radii $r_0$ and $r_0|h|^{-ab}$.}. Denote by $I$ the left-hand side of (\ref{eq:ebi}). We move the unit circle to $|z|=r_0$ and write
\begin{equation}
\Z(z)=\frac{\Z(z)-Q(z)\Z(z)}{1-Q(z)}.
\end{equation}
By (\ref{eq:shift}) and the ellipticity of $Q$, the second term is the first one evaluated at $zh^{-ab}$, and a change of variables gives
\begin{multline}
I=\frac{(p;p)_\infty(q;q)_\infty}{2}\bigg[\oint_{|z|=r_0}-\oint_{|z|=r_0|h|^{-ab}}\bigg]\\
\times\frac{\Z(z)}{1-Q(z)}\frac{dz}{2\pi iz}.
\end{multline}
The index is thus determined by the residues in the annulus between the two circles, see Figure~\ref{fig:contour}. For generic fugacities the poles of $\Z$ in the annulus are simple\footnote{They lie at $z=t_i^{-1}h^{-r}$ with $r=aj+bk<ab$ and $j,k\ge0$. They are simple because such $r$ have a unique representation of this form.}, and they are canceled by the poles of $1-Q$. The remaining residues come from the zeros of $1-Q$, i.e. from the solutions to the Bethe Ansatz equation
\begin{equation}\label{eq:BAE}
Q(\zh)=1 .
\end{equation}
Each class $\zh h^{\mathbb Z}$ has $ab$ representatives in the annulus, and one obtains
\begin{gather}
I=\frac{(p;p)_\infty(q;q)_\infty}{2}\sum_{\zh}\frac{\Z_{\rm tot}(\zh)}{H(\zh)},\label{eq:BA}\\
\Z_{\rm tot}(z)=\sum_{m=1}^{ab}\Z(zh^{-m}),\label{eq:Ztot}
\end{gather}
where $H=z\,\partial_zQ$ and $\zh$ runs over the solutions on $\mathbb C^\times/h^{\mathbb Z}$.

\section{Solving the Bethe Ansatz equation}\label{sec:solve}

\subsection{Counting the solutions}\label{sec:count}

By (\ref{eq:th1}), under $z\to hz$ the product over $i$ in (\ref{eq:Q}) is multiplied by $\prod_it_i^2/h^6=h^{2(a+b)-6}$, which cancels the factor from the power of $z$. Hence $Q$ is elliptic. This is where the balancing condition enters. For generic balanced fugacities $Q$ has six simple zeros at $z=t_i$ and six simple poles at $z=1/t_i$. By (E2), the equation $Q=1$ has six solutions on $\mathbb C^\times/h^{\mathbb Z}$, counted with multiplicity. They are simple for generic fugacities\footnote{The fugacities for which two solutions coincide form a closed analytic subset. It is proper: for $p=q$ and $t_{i+3}=-t_i$, $i=1,2,3$, the operator $Q$ depends only on $z^2$, and one finds six distinct solutions, with $\zh=ih^{1/2}$. The other values of $a$ and $b$ reduce to $a=b=1$ by the shift of one fugacity by a power of $h$, see Section~\ref{sec:setup}.}.

\begin{figure*}[t]
\centering
\begin{tikzpicture}[>=Stealth,scale=0.88]
\begin{scope}[x=5.3cm,y=5.3cm]
\coordinate (O) at (0,0); \coordinate (A) at (1,0); \coordinate (B) at (0.24,0.86); \coordinate (C) at (1.24,0.86);
\fill[black!4] (O)--(A)--(C)--(B)--cycle;
\draw[cell] (O)--(A)--(C)--(B)--cycle;
\node[orbitpt] (u) at (0.3025,0.7202) {}; \node[orbitpt] (mu) at (0.9375,0.1398) {};
\node[fixedpt] (m) at (0.62,0.43) {};
\draw[cInk,line width=0.5pt,densely dotted] (u)--(m)--(mu);
\draw[cOrb!70,line width=0.7pt,<->,shorten <=2pt,shorten >=2pt] (u) to[bend left=48] node[pos=0.5,above right=-1pt,lab,cOrb!80!black]{$u\to-u$} (mu);
\foreach \x/\y in {0/0,0.5/0,0.12/0.43}{\node[fixedpt] at (\x,\y) {};}
\foreach \x/\y in {1/0,0.24/0.86,1.24/0.86,0.74/0.86,1.12/0.43}{\node[fixedopen] at (\x,\y) {};}
\node[lab,below left] at (O) {$0$}; \node[lab,below right] at (A) {$1$};
\node[lab,above left] at (B) {$\omega$}; \node[lab,above right] at (C) {$1+\omega$};
\node[lab,below=2pt] at (0.5,0) {$\tfrac12$}; \node[lab,left=2pt] at (0.12,0.43) {$\tfrac\omega2$};
\node[lab,below left=0pt] at (m) {$\tfrac{1+\omega}2$};
\node[lab,left=2pt,cOrb!80!black] at (u) {$\uh$}; \node[lab,below=1pt,cOrb!80!black] at (mu) {$-\uh$};
\node[lab] at (0.5,-0.19) {(a)};
\end{scope}
\begin{scope}[xshift=9.95cm,yshift=1.14cm,x=5.3cm,y=5.3cm]
\levelsGeneric
\node[lab,cOrb!80!black,above left=1pt] at (Gorb0) {$-\uh$};
\node[lab,cOrb!80!black,above left=1pt] at (Gorb1) {$\uh$};
\node[lab,below right=1pt] at (0,0) {$0$};
\node[lab,above=2pt] at (0.5,0) {$\tfrac12$};
\node[lab,anchor=east] at (0.085,0.40) {$\tfrac\omega2$};
\node[lab,anchor=south west,inner sep=2pt] at (0.645,0.435) {$\tfrac{1+\omega}2$};
\node[lab] at (0.19,-0.405) {(b)};
\end{scope}
\begin{scope}[xshift=0.75cm,yshift=-1.7cm,scale=1.136]\levelslegend\end{scope}
\end{tikzpicture}
\caption{The Bethe torus $\mathbb C^\times/h^{\mathbb Z}$ in the additive coordinate $u$, $z=e^{2\pi iu}$, with opposite sides of the cell identified. (a) The six solutions of $Q=1$. The Weyl reflection $u\to-u$ is the point reflection through any of the four half-periods. It fixes the half-periods (filled squares, the open squares are their copies) and exchanges the two points of the non-trivial orbit. (b) The operator $Q$ for the same six solutions, drawn for $p=q$, $\omega=0.24+0.86\,i$ and generic fugacities. The cell is shifted so that no solution lies on its boundary. The zeros are at $z=t_i$ and the poles at $z=1/t_i$. The six solutions are the points where a solid curve $|Q|=1$ meets a dashed curve $\arg Q=0$.}
\label{fig:torus}
\end{figure*}
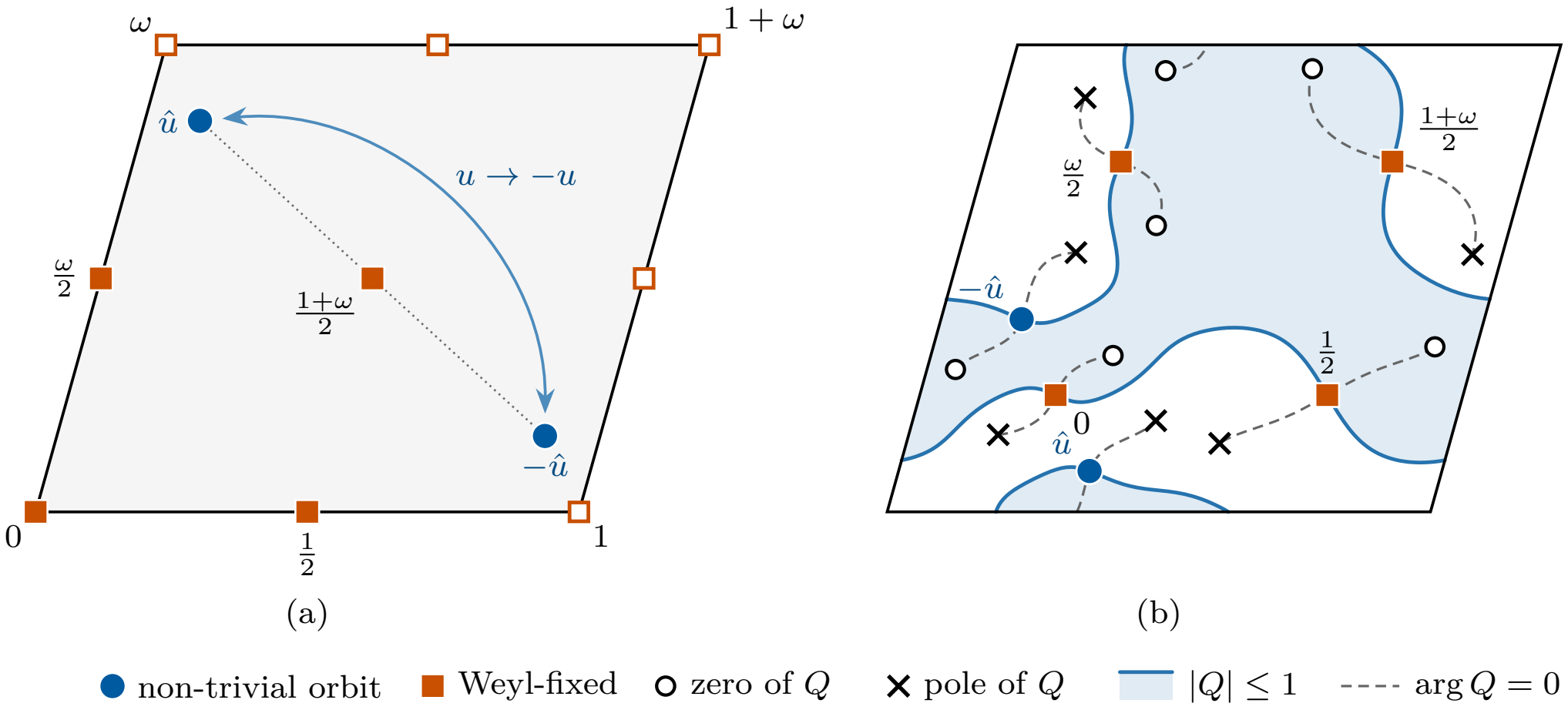

Four of the solutions can be written down immediately. From (\ref{eq:Q}) one has $Q(z)Q(1/z)=1$, so the solutions come in pairs $\{z,1/z\}$, except for the points fixed by the Weyl reflection modulo $h^{\mathbb Z}$,
\begin{equation}\label{eq:fixedpts}
z_0=\pm1,\qquad z_0=\pm h^{1/2}.
\end{equation}
All four are solutions. For $z_0=\pm1$ this is clear, and for $z_0=\pm h^{1/2}$ the relation (\ref{eq:th1}) gives
\begin{equation}\label{eq:Qfixed}
Q(z_0)=z_0^{\,6-2(a+b)}\prod_{i=1}^6\Big(-\frac{t_iz_0}{h}\Big)=1 .
\end{equation}
The remaining two solutions form a single non-trivial Weyl orbit $\{\zh,1/\zh\}$, see Figure~\ref{fig:torus}. The whole problem is therefore to find one number $\zh$.

\subsection{The non-trivial Weyl orbit in closed form}\label{sec:root}

A polynomial is fixed by its roots up to one constant. Similarly, an elliptic function is fixed by its zeros and poles up to one constant, and theta functions play the role of the linear factors \cite{Rosengren:2016lec}. We apply this to $1-Q(x)$, following the factorization introduced by Closset, Kim and Willett for the $USp(2N_c)$ theories \cite{Closset:2017bse}. The function $1-Q$ has the poles $x=1/t_j$ and the zeros $x^2\in h^{\mathbb Z}$ and $x=\zh^{\pm1}$. With
\begin{equation}
n=a+b-1
\end{equation}
this gives
\begin{equation}\label{eq:fact}
1-Q(x)=\frac{1}{M}\;\frac{\theta(x\zh^{\pm1};h)\,\theta(x^2;h)}{x^{\,n}\prod_{j=1}^6\theta(xt_j;h)} ,
\end{equation}
where the power of $x$ is fixed by ellipticity and $M$ is a constant.

The factorization contains two unknowns, $\zh$ and $M$. We evaluate it at the zeros of $Q$. At $x=t_i$ the left-hand side equals one, and
\begin{equation}\label{eq:M}
M=\frac{\theta(t_i\zh^{\pm1};h)}{t_i^{\,n}\prod_{j\neq i}\theta(t_it_j;h)}\qquad\text{for every } i=1,\dots,6.
\end{equation}
These are six equations for two unknowns. Eliminating $M$ from two of them we obtain
\begin{equation}\label{eq:root0}
\frac{\theta(t_1\zh^{\pm1};h)}{\theta(t_2\zh^{\pm1};h)}=\Big(\frac{t_1}{t_2}\Big)^{n}\prod_{j=3}^{6}\frac{\theta(t_1t_j;h)}{\theta(t_2t_j;h)} .
\end{equation}
The right-hand side depends only on the fugacities, and the left-hand side is the function (\ref{eq:example}) of order two. Thus the equation of order six has been reduced to an equation of order two, which determines the Weyl orbit of $\zh$.

Write $h=e^{2\pi i\omega}$, $z=e^{2\pi iu}$, $t_i=e^{2\pi i\Delta_i}$, and let $\wp(u)$ be the Weierstrass function with the periods $1$ and $\omega$. Comparing zeros, poles and the value at $u=0$, one finds
\begin{equation}\label{eq:wpratio}
\frac{\theta(t_1z^{\pm1};h)}{\theta(t_2z^{\pm1};h)}=\frac{\theta(t_1;h)^2}{\theta(t_2;h)^2}\,\frac{\wp(u)-\wp(\Delta_1)}{\wp(u)-\wp(\Delta_2)} .
\end{equation}
The equation (\ref{eq:root0}) is then linear in $\wp(\uh)$, with the solution
\begin{gather}
\wp(\uh)=\frac{\wp(\Delta_1)-\lambda\,\wp(\Delta_2)}{1-\lambda},\label{eq:root}\\
\lambda=\frac{\theta(t_2;h)^2}{\theta(t_1;h)^2}\Big(\frac{t_1}{t_2}\Big)^{n}\prod_{j=3}^{6}\frac{\theta(t_1t_j;h)}{\theta(t_2t_j;h)} .\nonumber
\end{gather}
For generic balanced fugacities, (\ref{eq:root}) determines the unique non-trivial Weyl orbit\footnote{In the general method of \cite{Eghrari:2026hhq} the Bethe Ansatz operator is reconstructed from its zeros and poles as a rational function of $\wp$ and $\wp'$. Here the factorization of $1-Q$ leads directly to a linear equation for $\wp(\uh)$.}. The two points of the torus with this value of $\wp$ are related by inversion. Any other pair of fugacities can be used instead of $t_1$ and $t_2$.

The factorization also gives the Jacobian. Applying $x\partial_x$ to (\ref{eq:fact}) at $x=\zh$, where only $\theta(x/\zh;h)$ vanishes, we find
\begin{equation}\label{eq:H}
H(\zh)=\frac{(h;h)_\infty^2\,\theta(\zh^2;h)^2}{M\,\zh^{\,n}\prod_{j=1}^6\theta(\zh t_j;h)} .
\end{equation}

\section{The elliptic beta integral from one Bethe orbit}\label{sec:main}

\subsection{Cancellation at the Weyl-fixed points}\label{sec:fixed}

The Weyl-fixed points (\ref{eq:fixedpts}) are simple zeros of $1-Q$, but they do not contribute to (\ref{eq:BA}), because $\Z_{\rm tot}(z_0)=0$. Benini and Milan gave a general argument for this \cite{Benini:2018mlo}\footnote{For other gauge groups there are exceptions. Weyl-fixed solutions which contribute to the index of $\mathcal N=4$ theories with gauge algebras beyond type $A$ were found in \cite{Fazzi:2026fao}.}. In our example the cancellation can be seen explicitly. For $a=1$ or $b=1$ every term $\Z(z_0h^{-m})$ vanishes separately, since one of the two theta functions in (\ref{eq:Z}) then has the nome $h$ and vanishes at $z^2\in h^{\mathbb Z}$. For $a,b>1$ the terms cancel in pairs by a partial Weyl reflection of the integrand. Let $\zeta_0^2=q^{\,j}$ with integer $j$, and let $l$ be an integer. Then
\begin{equation}\label{eq:anti}
\Z(\zeta_0p^{l/2})=-\Z(\zeta_0p^{-l/2}).
\end{equation}
The two points are exchanged by $z\to\zeta_0^2/z$, which is the Weyl reflection up to a shift by $q^{\,j}$, see Appendix~\ref{app:anti} for the proof.

Let $z_0^2=h^k$ with $k\in\{0,1\}$. By (\ref{eq:shift}) and $Q(z_0)=1$, the terms $\Z_m=\Z(z_0h^{-m})$ are periodic in $m$ with period $ab$. Since $a$ and $b$ are coprime, by the Chinese remainder theorem for each $m$ there is a unique $m'$ modulo $ab$ with
\begin{equation}\label{eq:pairing}
m'\equiv m\ (\mathrm{mod}\ a),\qquad m'\equiv k-m\ (\mathrm{mod}\ b).
\end{equation}
We pair the terms $m$ and $m'$. The corresponding points are
\begin{equation}
z_0h^{-m}=\zeta_0p^{l/2},\qquad z_0h^{-m'}=\zeta_0p^{-l/2},
\end{equation}
where the integers $l$ and $j$ are defined by
\begin{equation}
m'-m=la,\qquad k-m-m'=jb.
\end{equation}
Then $\zeta_0^2=h^{k-m-m'}=q^{\,j}$, and by (\ref{eq:anti}) we obtain
\begin{equation}
\Z_{m'}=-\Z_m.
\end{equation}
If $m'=m$, then $l=0$ and $\Z_m=0$. Summing over $m$, we find
\begin{equation}
\Z_{\rm tot}(z_0)=0.
\end{equation}

\subsection{The main formula}\label{sec:assemble}

We now take the nomes (\ref{eq:pq}) and generic fugacities $t_i$ with $|t_i|<1$ which satisfy the balancing condition (\ref{eq:bal}). Since the contributions of the Weyl-fixed points vanish, only the non-trivial orbit contributes to (\ref{eq:BA}). Its two representatives $\zh$ and $1/\zh$ give equal contributions. Indeed, differentiating $Q(z)Q(1/z)=1$ at $z=\zh$, and using the Weyl symmetry of $\Z$ together with (\ref{eq:shift}), we find
\begin{equation}
H(1/\zh)=H(\zh),\qquad \Z_{\rm tot}(1/\zh)=\Z_{\rm tot}(\zh).
\end{equation}
The sum of the two equal terms cancels the factor $1/2$ in (\ref{eq:BA}), and the index becomes
\begin{equation}
I=(p;p)_\infty(q;q)_\infty\,\frac{\Z_{\rm tot}(\zh)}{H(\zh)},
\end{equation}
which is the formula (\ref{eq:BAintro}). The Jacobian $H(\zh)$ is given by (\ref{eq:H}), with the constant $M$ from (\ref{eq:M}) for $i=1$, and the value of $I$ is given by (\ref{eq:ebi}). In this way we obtain our main formula
\begin{multline}\label{eq:claim}
\prod_{1\le i<j\le6}\G(t_it_j;p,q)=\frac{(p;p)_\infty(q;q)_\infty}{(h;h)_\infty^2}\\
\times\frac{\zh^{\,a+b-1}\,\theta(t_1\zh^{\pm1};h)\prod_{j=1}^6\theta(\zh t_j;h)}{\theta(\zh^2;h)^2\;t_1^{\,a+b-1}\prod_{j=2}^6\theta(t_1t_j;h)}\\
\times\sum_{m=1}^{ab}\frac{\prod_{j=1}^6\G(t_j\zh^{\pm1}h^{\mp m};p,q)}{\G(\zh^{\pm2}h^{\mp2m};p,q)},
\end{multline}
where $p=h^a$, $q=h^b$, $\prod_it_i=pq$, and $\zh$ is given by (\ref{eq:root}). By meromorphic continuation the identity holds for all balanced fugacities. The left-hand side is the index of Theory B, and the right-hand side is the Bethe Ansatz formula for the index of Theory A. The formula contains $ab$ values of the integrand, and the prefactor comes from the Jacobian.

For $p=q=h$ we have $a=b=1$. The sum has one term, $\Z(\zh/h)=\Z(\zh)$, and the theta functions of $\zh^2$ cancel,
\begin{multline}\label{eq:11}
\prod_{1\le i<j\le 6}\G(t_it_j)=-\,\frac{\theta(t_1\zh^{\pm1};h)}{\zh\,t_1\prod_{j=2}^6\theta(t_1t_j;h)}\\
\times\prod_{j=1}^6\G(t_j\zh^{\pm1})\,\theta(\zh t_j;h),
\end{multline}
where the gamma functions have the nomes $(h,h)$. Thus for equal nomes the elliptic beta integral equals its integrand at the single point $\zh$, multiplied by a factor built from theta functions.

\section{A proof without the integral}\label{sec:proof}

We now prove (\ref{eq:claim}) directly. In the proof of the elliptic beta integral in \cite{Spiridonov:short,Spiridonov:2008}, the shift of a parameter changes the normalized integrand by a total difference in the integration variable. Here the two sides are multiplied by factors which agree at the Bethe root by (\ref{eq:root0}). It then remains to show that their ratio is regular and to find its value at one point. We give the proof for $p=q$ here and for general coprime $a$ and $b$ in Appendix~\ref{app:general}.

Let $\Psi$ be the ratio of the right-hand side and the left-hand side of (\ref{eq:11}). By (\ref{eq:M}),
\begin{equation}\label{eq:Psi11}
\Psi=-\frac{M}{\zh}\;\frac{\prod_{j}\G(t_j\zh^{\pm1})\,\theta(\zh t_j;h)}{\prod_{i<j}\G(t_it_j)} .
\end{equation}
The argument at the beginning of Appendix~\ref{app:general} also applies here. Thus $\Psi$ is single-valued and meromorphic on $\prod_it_i=h^2$. We show that $\Psi$ is periodic, has no poles, and is equal to one at a special point.

\para{Step 1: periodicity} Replace $t_1\to ht_1$ and $t_2\to t_2/h$. The operator $Q$, the orbit of $\zh$ and $H$ do not change. By (\ref{eq:G1}) and (\ref{eq:th1}) the integrand at $\zh$ and the product $\prod_{i<j}\G(t_it_j)$ are multiplied by
\begin{equation}
\frac{h^2}{t_2^2}\,\frac{\theta(t_1\zh^{\pm1};h)}{\theta(t_2\zh^{\pm1};h)}\quad\text{and}\quad
\frac{t_1h^2}{t_2^3}\prod_{j=3}^6\frac{\theta(t_1t_j;h)}{\theta(t_2t_j;h)},
\end{equation}
respectively. The two factors coincide by (\ref{eq:root0}). Thus the equation for the Bethe root is exactly the condition for the periodicity of $\Psi$.

\para{Step 2: absence of poles} The gamma functions in (\ref{eq:Psi11}) can have zeros or poles only if $t_it_j$ or $t_j\zh^{\pm1}$ is a power of $h$. The second possibility alone does not give a divisor of poles\footnote{If $t_j\zh^{\pm1}\in h^{\mathbb Z}$ while no $t_it_k$ with $i\neq k$ is a power of $h$, then (\ref{eq:M}) gives $M=0$, and all six $t_i$ lie in the two classes $\zh^{\pm1}$. This locus has codimension greater than one.}. By Step 1 and symmetry it remains to consider $t_1t_2\to h$. By (\ref{eq:M}) with $i=3$ the constant $M$ stays finite, and with $i=1$ it follows that $\theta(t_1\zh^{\pm1};h)\to0$. We choose $\zh\to1/t_1$. The pole of $\G(t_1\zh)$ is canceled by the zero of $\theta(\zh t_1;h)$, since by (\ref{eq:G4})
\begin{equation}\label{eq:lim}
\G(y;h,h)\,\theta(y;h)\to1\qquad\text{for } y\to1 ,
\end{equation}
and all other factors are finite. In particular, $\G(t_1t_2)$ tends to $\G(h;h,h)=1$.

\para{Step 3: normalization} At $t_1t_2=h$ we have $\zh=1/t_1$ and $t_3t_4t_5t_6=h$. The relations (\ref{eq:G1}) and (\ref{eq:G2}) give
\begin{gather}
\G(t_2t_j)=\theta(t_j/t_1;h)\,\G(t_j/t_1),\nonumber\\
\G(t_1^2)\,\G(t_2/t_1)\,\theta(t_2/t_1;h)=1,\\
\G(t_3t_4)\,\G(t_5t_6)=\theta(t_3t_4;h)^{-1},\nonumber
\end{gather}
and similarly for the pairs $(35)(46)$ and $(36)(45)$. All gamma functions cancel, and with $M$ from (\ref{eq:M}) for $i=3$ we find
\begin{equation}
\Psi\big|_{t_1t_2=h}=-\frac{t_1}{t_3}\,\frac{\theta(t_3/t_1;h)}{\theta(t_2t_3;h)}=1 .
\end{equation}

By Steps 1 and 2, $\Psi$ is a holomorphic function on a compact complex torus, so it is constant, and by Step 3 the constant is one. This proves (\ref{eq:11}). A second proof, which does not require an analysis of the poles, is given in Section~\ref{sec:omega}.

For general $a$ and $b$ the steps are the same, with the shift by $h$ replaced by the shift by $h^{ab}=p^b=q^a$, see Appendix~\ref{app:general}. Combined with the contour argument of Section~\ref{sec:BA}, the formula (\ref{eq:claim}) gives an alternative derivation of the elliptic beta integral for $p^b=q^a$, and by continuity for all nomes\footnote{The pairs of nomes with $p^b=q^a$ for some coprime $a$ and $b$ are dense \cite{Benini:2018mlo}.}.

\section{The star-triangle relation and the equation Q4}\label{sec:str}

The elliptic beta integral has several readings. In gauge theory it is the equality of the indices of two dual theories. In statistical mechanics it is a star-triangle relation, in which the integration variable is a spin with three neighbors. In the theory of discrete integrable systems the associated equation is Q4, which relates four fields on an elementary square. In this section we explain how these readings are related, and what the Bethe root is in each of them.

The integral over the gauge group is a sum over the values of a central spin which interacts with three outer spins. This configuration is called a star. Seiberg duality eliminates the central spin and leaves three outer spins which interact directly, i.e. a triangle. The Bethe Ansatz equation fixes the central spin in terms of the outer ones. It is a relation between four spins, and we will see that these four spins enter it on the same footing. This relation is Q4.

\subsection{The gauge theory as a star}\label{sec:star}

\begin{figure*}[t]
\centering
\begin{tikzpicture}[scale=0.95,every node/.style={font=\footnotesize},scale=0.88]
\begin{scope}
\coordinate (x0) at (0,0); \coordinate (x1) at (90:1.7); \coordinate (x2) at (210:1.7); \coordinate (x3) at (330:1.7);
\foreach \i in {1,2,3}{\draw[star] (x0)--(x\i) node[tag,pos=0.52,text=black]{$a_\i$};}
\node[cspin] at (x0) {}; \node[below=4pt] at (x0) {$x_0$};
\foreach \i in {1,2,3}{\node[spin] at (x\i) {};}
\node[above=3pt] at (x1) {$x_1$}; \node[below left=1pt] at (x2) {$x_2$}; \node[below right=1pt] at (x3) {$x_3$};
\end{scope}
\node at (2.55,0.25) {$=\;R\;\times$};
\begin{scope}[xshift=5.1cm]
\coordinate (x1) at (90:1.7); \coordinate (x2) at (210:1.7); \coordinate (x3) at (330:1.7);
\foreach \i/\j in {1/2,1/3,2/3}{\draw[tri] (x\i)--(x\j) node[tag,midway,text=black]{$a_\i a_\j$};}
\foreach \i in {1,2,3}{\node[spin] at (x\i) {};}
\node[above=3pt] at (x1) {$x_1$}; \node[below left=1pt] at (x2) {$x_2$}; \node[below right=1pt] at (x3) {$x_3$};
\node at (-2.55,-1.85) {(a)};
\end{scope}
\begin{scope}[xshift=11.2cm,yshift=-0.25cm]
\coordinate (x1) at (0,2.0); \coordinate (x2) at (-1.7,-0.55); \coordinate (x3) at (1.75,-0.25); \coordinate (x0) at (0.35,-1.1);
\fill[cFix!9] (x1)--(x2)--(x0)--cycle; \fill[cFix!17] (x1)--(x0)--(x3)--cycle;
\draw[tri,line width=0.8pt,dashed] (x2)--(x3);
\draw[tri] (x1)--(x2); \draw[tri] (x1)--(x3);
\draw[star,line width=0.8pt] (x0)--(x2); \draw[star,line width=0.8pt] (x0)--(x3); \draw[star] (x0)--(x1);
\node[lab,above left=0pt] at ($(x1)!0.5!(x2)$) {$a_1a_2$}; \node[lab,above right=0pt] at ($(x1)!0.5!(x3)$) {$a_1a_3$};
\node[lab,left=0pt] at ($(x1)!0.45!(x0)$) {$a_1$}; \node[lab,below=1pt] at ($(x0)!0.55!(x2)$) {$a_2$}; \node[lab,below right=-1pt] at ($(x0)!0.5!(x3)$) {$a_3$};
\foreach \i in {1,2,3}{\node[spin] at (x\i) {};} \node[cspin] at (x0) {};
\node[above=3pt] at (x1) {$x_1$}; \node[left=3pt] at (x2) {$x_2$}; \node[right=3pt] at (x3) {$x_3$}; \node[right=4pt,yshift=-2pt] at (x0) {$x_0$};
\node at (0.05,-1.6) {(b)};
\end{scope}
\end{tikzpicture}
\caption{(a) The star-triangle relation (\ref{eq:str}). Each edge with parameter $a$ carries the weight $W_a$, the filled vertex $x_0$ is integrated with the weight $S$, and open vertices are fixed. (b) The edges of the star and of the triangle form a tetrahedron. The Bethe Ansatz equation is the three-leg equation centered at $x_0$, where the three edges of the star meet. The equation (\ref{eq:threeleg1}) is the three-leg equation centered at $x_1$, where one edge of the star and two edges of the triangle meet (thick lines).}
\label{fig:str}
\end{figure*}
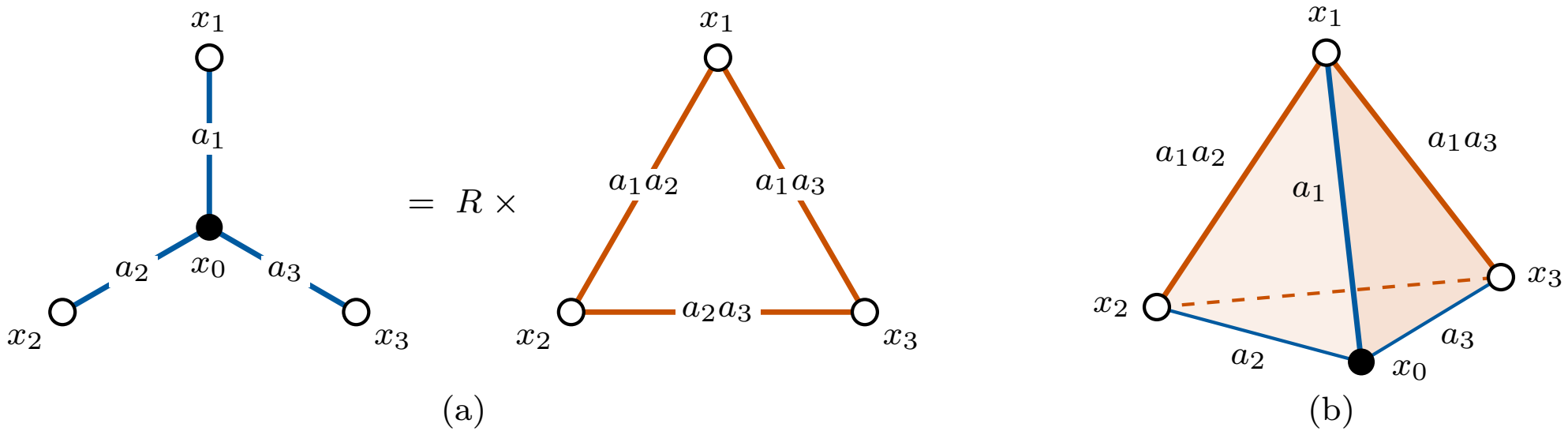

We parametrize the six fugacities by three spins $x_i$ and three spectral parameters $a_i$,
\begin{equation}\label{eq:str-par}
t_{2i-1}=a_ix_i,\quad t_{2i}=a_i/x_i,\quad a_1a_2a_3=(pq)^{1/2}.
\end{equation}
This splits the six chiral multiplets into three pairs. Each pair is one edge of the star. The weight of an edge and the weight of a spin are
\begin{gather}
W_a(x,y)=\G(ax^{\pm1}y^{\pm1}),\nonumber\\
S(z)=\theta(z^2;p)\,\theta(z^{-2};q),
\end{gather}
where $W_a$ is a product of four gamma functions. The elliptic beta integral (\ref{eq:ebi}) takes the form \cite{Bazhanov:2010kz}
\begin{multline}\label{eq:str}
\frac{(p;p)_\infty(q;q)_\infty}{2}\oint\frac{dz}{2\pi iz}\,S(z)\prod_{i=1}^3W_{a_i}(x_i,z)\\
=R\,W_{a_1a_2}(x_1,x_2)\,W_{a_1a_3}(x_1,x_3)\,W_{a_2a_3}(x_2,x_3),
\end{multline}
where $R=\prod_i\G(a_i^2)$ does not depend on the spins. The two sides are shown in Figure~\ref{fig:str}(a). On the left the central spin $x_0=z$ interacts with three fixed spins and is integrated over. This is the integration over the gauge group of Theory A. On the right the center has disappeared and the outer spins interact directly. The interaction of $x_i$ and $x_j$ comes from the four mesons which contain one chiral multiplet of each pair, and its parameter is $a_ia_j$. Seiberg duality is thus the statement that the star can be replaced by the triangle. This is the content of the gauge/YBE correspondence for the present example \cite{Spiridonov:2010em,Yamazaki:2018xbx}\footnote{For other solutions of the star-triangle relation and of related equations which come from dualities see \cite{Gahramanov:2015cva,Gahramanov:2016ilb,Gahramanov:2017ysd,Eren:2019ibl,Bozkurt:2020gyy,Catak:2021coz,Gahramanov:2022qge,Cetin:2026}.}.

\subsection{The Bethe Ansatz equation as a three-leg equation}\label{sec:balance}

In the variables (\ref{eq:str-par}) the Bethe Ansatz operator (\ref{eq:Q}) splits into three factors, one for each edge of the star,
\begin{gather}
Q(z)=z^{\,6-2(a+b)}\prod_{i=1}^3\psi_{a_i}(z,x_i),\label{eq:threeleg}\\
\psi_a(z,x)=\frac{\theta(a\,x^{\pm1}/z;h)}{\theta(a\,x^{\pm1}z;h)} .\label{eq:leg}
\end{gather}
Each factor depends on the central spin and on one outer spin only. An equation of the form $Q=1$ with this structure is called a three-leg equation, and the factors $\psi_{a_i}(z,x_i)$ are called its legs. Apart from the Weyl-fixed solutions, it fixes the central spin in terms of the three outer spins.

The meaning of the Weyl-fixed solutions is simple. The Weyl reflection inverts every leg, $\psi_a(1/z,x)=\psi_a(z,x)^{-1}$. At a point which is its own image this gives $Q(z_0)^2=1$, and by (\ref{eq:Qfixed}) the equation $Q(z_0)=1$ holds for any values of the spins and of the spectral parameters. The four Weyl-fixed solutions carry no information about the outer spins, and they do not contribute to the index. The information is contained in the non-trivial orbit.

\begin{figure}[t]
\centering
\begin{tikzpicture}[scale=0.92,every node/.append style={font=\footnotesize},scale=0.92]
\begin{scope}
\fill[black!10] (1.5,1.5)--(2.25,0.75)--(3,1.5)--(2.25,2.25)--cycle;
\begin{scope}
\clip (-0.45,-0.45) rectangle (3.45,3.45);
\foreach \x in {0,1.5,3}{\draw[star] (\x,-0.5)--(\x,3.5); \draw[star] (-0.5,\x)--(3.5,\x);}
\foreach \c in {-4.5,-3,-1.5,0,1.5,3,4.5}{\draw[cInk,line width=0.5pt] (-1.5,-1.5+\c)--(4.5,4.5+\c);}
\foreach \c in {-1.5,0,1.5,3,4.5,6,7.5}{\draw[cInk,line width=0.5pt] (-1.5,\c+1.5)--(4.5,\c-4.5);}
\end{scope}
\foreach \x in {0,1.5,3}{\foreach \y in {0,1.5,3}{\node[cspin,minimum size=5.4pt] at (\x,\y) {};}}
\foreach \x in {0.75,2.25}{\foreach \y in {0.75,2.25}{\node[spin,draw=cInk,minimum size=5pt] at (\x,\y) {};}}
\node at (1.5,-0.95) {(a)};
\end{scope}
\begin{scope}[xshift=5.95cm,yshift=1.5cm]
\coordinate (u0) at (-1.35,0); \coordinate (u2) at (1.35,0); \coordinate (u1) at (0,-1.35); \coordinate (u3) at (0,1.35);
\fill[black!10] (u0)--(u1)--(u2)--(u3)--cycle;
\draw[cInk,line width=0.7pt] (u0)--(u1)--(u2)--(u3)--cycle;
\draw[star] (u0)--(u2) node[midway,tag,fill=black!10,text=black]{$\beta-\alpha$};
\node[below left=-1pt] at ($(u0)!0.5!(u1)$) {$\alpha$}; \node[above right=-1pt] at ($(u3)!0.5!(u2)$) {$\alpha$};
\node[above left=-1pt] at ($(u0)!0.5!(u3)$) {$\beta$}; \node[below right=-1pt] at ($(u1)!0.5!(u2)$) {$\beta$};
\node[cspin] at (u0) {}; \node[cspin] at (u2) {}; \node[spin,draw=cInk] at (u1) {}; \node[spin,draw=cInk] at (u3) {};
\node[left=3pt] at (u0) {$u_0$}; \node[right=3pt] at (u2) {$u_2$}; \node[below=3pt] at (u1) {$u_1$}; \node[above=3pt] at (u3) {$u_3$};
\node at (0,-2.45) {(b)};
\end{scope}
\end{tikzpicture}
\caption{(a) A lattice of spins (filled vertices, blue edges) and its quad-graph (gray). The open vertices are placed in the faces of the lattice. Every edge of the lattice is a diagonal of one square, for example of the shaded one. (b) One square of the quad-graph. Opposite sides carry the same rapidity, and the diagonal which joins the two spins carries the difference of the rapidities. The equation Q4 relates the four fields at the vertices.}
\label{fig:quad}
\end{figure}
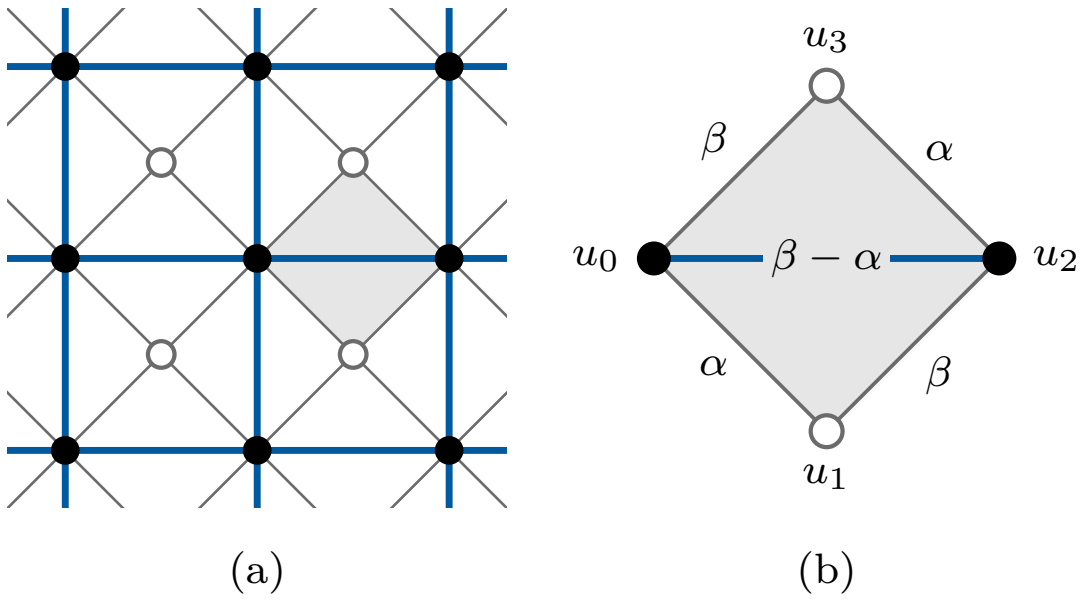

\para{From the lattice to the quad-graph} So far each equation involves the spins at the ends of the edges. The spectral parameters suggest a finer structure. In the lattice model the parameter of an edge is not arbitrary. In additive variables it is the difference of two rapidities, and the star-triangle relation is the statement that the lines which carry these rapidities can be moved through each other \cite{Bazhanov:2010kz}. To make this visible, we place an additional vertex in every face of the lattice and connect it to the spins around this face, see Figure~\ref{fig:quad}(a). The original edges are then removed. What remains is a graph all of whose faces are squares, called a quad-graph \cite{Bobenko:2002quad}. There is one square for every original edge, and this edge is a diagonal of its square. The two rapidities $\alpha$ and $\beta$ are attached to the two pairs of opposite sides of the square, and the diagonal carries their difference, see Figure~\ref{fig:quad}(b).

The simplest dynamics on such a graph is one equation $\mathcal Q(U_0,U_1,U_2,U_3)=0$ for the four fields at the vertices of each square. If $\mathcal Q$ is a polynomial of degree one in each field, any three fields determine the fourth one. Under some natural assumptions, Adler, Bobenko and Suris classified the equations of this type which are integrable \cite{Adler:2002abs}. The master equation is Q4, and the other equations of their list Q are its degenerations\footnote{Q4 was found by Adler as the superposition principle for the B\"acklund transformations of the Krichever-Novikov equation \cite{Adler:1998}. For the derivation of the equations of the list from star-triangle relations see \cite{Bazhanov:2016ajm,Kels:2018qzx}.}. An equation on a square can be centered at one of its vertices, say $u_0$. It then becomes a product of three legs, two along the sides and one along the diagonal \cite{Adler:2004as},
\begin{equation}\label{eq:AS}
F(u_0,u_1;\alpha)\,F(u_0,u_3;-\beta)\,F(u_0,u_2;\beta-\alpha)=1 .
\end{equation}
The three parameters add up to zero. This is the equation which we want to compare with $Q=1$.

\para{The leg function} The form of $F$ can be understood from the gauge theory. Write $z=e^{2\pi iu}$, $x_i=e^{2\pi iv_i}$ and $a_i=e^{2\pi iA_i}$. A leg of the Bethe Ansatz equation comes from two of the chiral multiplets, with the chemical potentials $A\pm v$, and as a function of $u$ it has zeros at $u=A\pm v$ and poles at $u=-A\pm v$. The basic function with simple zeros at the points of the period lattice is the Weierstrass function $\sigma(u)$ with the periods $1$ and $\omega$, which is odd and differs from $\theta(e^{2\pi iu};h)$ by the exponential of a quadratic polynomial. The function with the required zeros and poles is therefore
\begin{equation}\label{eq:F}
F(u,v;\alpha)=\frac{\sigma(u+v+\alpha)\,\sigma(u-v+\alpha)}{\sigma(u+v-\alpha)\,\sigma(u-v-\alpha)}
\end{equation}
with $\alpha=-A$. It is the leg $\psi_a(z,x)$ up to an exponential factor linear in $u$. This function has the following properties.
\begin{itemize}
\item It is invariant under $v\to-v$ and is inverted by $u\to-u$ and by $\alpha\to-\alpha$. The first two properties express the Weyl symmetry, and the last one exchanges zeros and poles.
\item Under $u\to u+\omega$ it is multiplied by a constant of the form $e^{4\eta\alpha}$, where $\eta$ depends only on $\omega$, and similarly for $u\to u+1$. A product of legs is elliptic if the parameters add up to zero. This corresponds to the balancing condition of the gauge theory.
\item It depends on the outer field only through $V=\wp(v)$, and as a function of $V$ it is a ratio of two linear functions,
\begin{equation}\label{eq:Flin}
F(u,v;\alpha)=\frac{\sigma(u+\alpha)^2}{\sigma(u-\alpha)^2}\;\frac{V-\wp(u+\alpha)}{V-\wp(u-\alpha)} .
\end{equation}
\end{itemize}
The last property is the origin of the linearity of Q4. Each outer field enters (\ref{eq:AS}) through one leg, so the equation is linear in it. Since every vertex of the square can be chosen as the center, the equation is linear in all four fields.

\para{The identification} In the gauge theory the parameters add up to $A_1+A_2+A_3=\frac12(a+b)\omega$ and not to zero. This is repaired by moving the shift $\frac12(a+b)\omega$ from $A_3$ to $v_3$, which changes $A_3\pm v_3$ only by periods. Then $Q$ and the product in (\ref{eq:AS}) are elliptic functions with the same zeros and poles, both equal to one at $u=0$, so they coincide by (E1). The Bethe Ansatz equation is therefore Q4 with
\begin{equation}\label{eq:Q4id}
\begin{gathered}
u_0=\uh,\qquad u_1=v_1,\qquad u_3=v_2,\\
u_2=v_3+\tfrac12(a+b)\omega,\qquad \alpha=-A_1,\qquad \beta=A_2 .
\end{gathered}
\end{equation}

The step from the three-leg form to the polynomial form of Q4 has a clear meaning in the gauge theory. The three-leg equation holds automatically at the four points $2u_0=0$ of the torus, and these are the Weyl-fixed solutions. The polynomial equation, given in Appendix~\ref{app:Q4map}, does not contain them. Since it has degree one in $U_0=\wp(u_0)$, it has one solution, and the two values $\pm\uh$ with this $\wp(\uh)$ form the non-trivial Weyl orbit. In other words, \textit{the statement that the theory has one contributing Bethe vacuum is the statement that Q4 is linear in the field at each vertex}\footnote{Solving for $U_0$ gives a second closed form of the Bethe root, which contains only Weierstrass functions.}.

The Q4 equation and its three-leg form are classical \cite{Adler:1998,Adler:2004as}. Bazhanov and Sergeev obtained the three-leg equation in a limit in which one of the nomes tends to a root of unity and the integral over the central spin is dominated by a saddle point \cite{Bazhanov:2010kz}. Kels and Yamazaki compared Q4 with the vacuum equation of an effective two-dimensional gauge theory \cite{Kels:2017vbc}. Here the nomes $p=h^a$ and $q=h^b$ remain finite. The three-leg equation is the condition for the zeros of $1-Q$, and after the four half-periods are removed the remaining zeros form the orbit which contributes to the four-dimensional index.

\subsection{The equations at the outer spins}\label{sec:outer}

The central spin is one of the four vertices of the tetrahedron in Figure~\ref{fig:str}(b), and there are similar equations centered at the other three. They are contained in the relations (\ref{eq:M}). For $t_1=a_1x_1$ and $t_2=a_1/x_1$ the equation (\ref{eq:root0}) reads
\begin{equation}\label{eq:threeleg1}
\frac{\theta(a_1x_1\zh^{\pm1};h)}{\theta(a_1x_1^{-1}\zh^{\pm1};h)}
=x_1^{\,2n}\prod_{i=2,3}\frac{\theta(a_1a_i\,x_1x_i^{\pm1};h)}{\theta(a_1a_i\,x_1^{-1}x_i^{\pm1};h)} .
\end{equation}
This is a three-leg equation centered at $x_1$. The left-hand side is the leg along the edge of the star which joins $x_1$ to the central spin. The right-hand side contains the two legs along the edges of the triangle, with the parameters $a_1a_2$ and $a_1a_3$ of the dual description. Thus, at the Bethe root, one leg of the star can be replaced by two legs of the triangle. This is the star-triangle relation seen from an outer spin, i.e. the replacement of Theory A by Theory B.

This explains why the Bethe Ansatz equation could be solved in Section~\ref{sec:root}. In the equation at $x_0$ the unknown $\zh$ enters through all three legs, which gives an equation of order six. In the equation at $x_1$ it enters through one leg only, which gives an equation of order two. The factorization of $1-Q$ relates the equations at the two vertices.

The equation (\ref{eq:threeleg1}) also shows that the central spin is not special. We may read it as a Bethe Ansatz equation in which $x_1$ is the unknown and $\zh$, $x_2$, $x_3$ are given. Since $\psi_a(z,x)^{-1}=\psi_{h/a}(z,x)$, it is the equation for the six fugacities
\begin{equation}\label{eq:exchange}
(h/a_1)\,\zh^{\pm1},\qquad a_1a_2\,x_2^{\pm1},\qquad a_1a_3\,x_3^{\pm1},
\end{equation}
up to integer powers of $h$. Such powers change $Q$ only by a power of $z$, which is fixed by the product of the fugacities, see Section~\ref{sec:setup}. Thus the gauge fugacity and the three flavor spins enter on the same footing, and each of them is the Bethe root of the problem defined by the other three. The natural picture is the tetrahedron, with one three-leg equation at every vertex.

\subsection{The cube}\label{sec:cube}

The spectral parameters of the star obey the constraint $a_1a_2a_3=(pq)^{1/2}$, which in gauge theory is the anomaly cancellation condition for the R-symmetry. On the quad-graph it has a geometric origin. The star has three edges, so it corresponds to three squares which meet at the central spin. The triangle also has three edges and corresponds to three squares. The two sets of squares have the same boundary, and together they form the surface of a cube. We put the fields at the vertices of the cube, assign the lattice parameters $\alpha_1,\alpha_2,\alpha_3$ to the three directions of its edges, and impose Q4 on all six faces. Starting from one vertex and its three neighbors, one can compute the field at the opposite vertex in three ways. The equation is called consistent around the cube if the three results agree. This is the definition of integrability in \cite{Adler:2002abs}, and Q4 has this property.

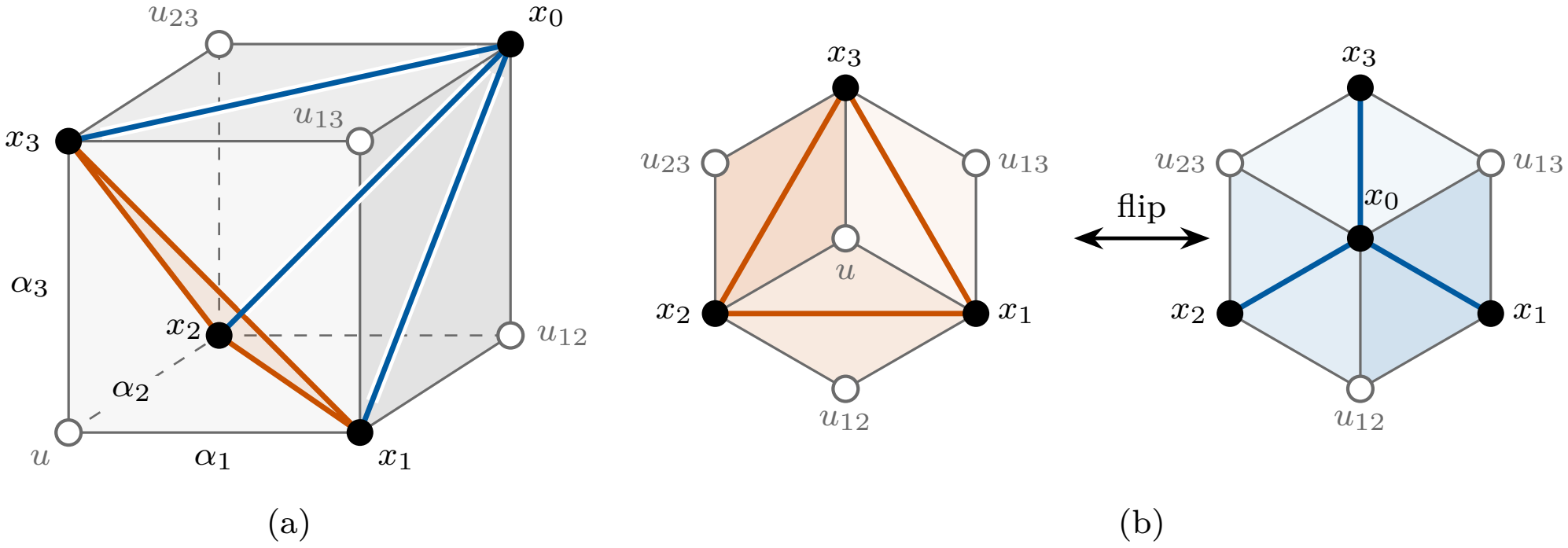
\begin{figure*}[t]
\centering
\begin{tikzpicture}[scale=0.95,every node/.append style={font=\footnotesize},scale=0.86]
\begin{scope}
\coordinate (x) at (0,0); \coordinate (x1) at (3.0,0); \coordinate (x2) at (1.55,1.0); \coordinate (x3) at (0,3.0);
\coordinate (x12) at (4.55,1.0); \coordinate (x13) at (3.0,3.0); \coordinate (x23) at (1.55,4.0); \coordinate (x123) at (4.55,4.0);
\fill[black!3] (x)--(x1)--(x13)--(x3)--cycle; \fill[black!7] (x3)--(x13)--(x123)--(x23)--cycle; \fill[black!11] (x1)--(x12)--(x123)--(x13)--cycle;
\draw[cInk,line width=0.5pt,dashed] (x)--(x2) (x2)--(x12) (x2)--(x23);
\draw[cInk,line width=0.6pt] (x)--(x1)--(x12)--(x123)--(x23)--(x3)--(x) (x1)--(x13)--(x3) (x13)--(x123);
\fill[cFix,opacity=0.10] (x1)--(x2)--(x3)--cycle;
\draw[tri] (x1)--(x2)--(x3)--cycle;
\foreach \q in {x1,x2,x3}{\draw[white,line width=3pt,shorten <=8pt,shorten >=8pt] (x123)--(\q);}
\draw[star] (x123)--(x1) (x123)--(x2) (x123)--(x3);
\node[below=1pt] at ($(x)!0.5!(x1)$) {$\alpha_1$}; \node[left=1pt] at ($(x)!0.5!(x3)$) {$\alpha_3$};
\node[tag,fill=black!3] at ($(x)!0.42!(x2)$) {$\alpha_2$};
\foreach \q in {x,x12,x13,x23}{\node[spin,draw=cInk] at (\q) {};}
\foreach \q in {x1,x2,x3,x123}{\node[cspin] at (\q) {};}
\node[above right=1pt] at (x123) {$x_0$}; \node[below right=1pt] at (x1) {$x_1$}; \node[anchor=west,inner sep=1pt] at ($(x2)+(-0.60,0.06)$) {$x_2$}; \node[left=3pt] at (x3) {$x_3$};
\node[below left=1pt,cInk] at (x) {$u$}; \node[right=3pt,cInk] at (x12) {$u_{12}$}; \node[above left=0pt,cInk] at (x13) {$u_{13}$}; \node[above left=1pt,cInk] at (x23) {$u_{23}$};
\node at (2.27,-0.95) {(a)};
\end{scope}
\begin{scope}[xshift=8.0cm,yshift=2.0cm]
\coordinate (h1) at (330:1.55); \coordinate (h12) at (270:1.55); \coordinate (h2) at (210:1.55); \coordinate (h23) at (150:1.55); \coordinate (h3) at (90:1.55); \coordinate (h13) at (30:1.55); \coordinate (c) at (0,0);
\fill[cFix!5] (c)--(h1)--(h13)--(h3)--cycle; \fill[cFix!12] (c)--(h1)--(h12)--(h2)--cycle; \fill[cFix!20] (c)--(h2)--(h23)--(h3)--cycle;
\draw[cInk,line width=0.6pt] (h1)--(h12)--(h2)--(h23)--(h3)--(h13)--cycle;
\draw[cInk,line width=0.6pt] (c)--(h1) (c)--(h2) (c)--(h3);
\draw[tri] (h1)--(h2)--(h3)--cycle;
\foreach \q in {h12,h23,h13}{\node[spin,draw=cInk] at (\q) {};}
\foreach \q in {h1,h2,h3}{\node[cspin] at (\q) {};}
\node[spin,draw=cInk] at (c) {}; \node[below=3pt,cInk] at (c) {$u$};
\node[right=2pt] at (h1) {$x_1$}; \node[left=2pt] at (h2) {$x_2$}; \node[above=2pt] at (h3) {$x_3$};
\node[below=2pt,cInk] at (h12) {$u_{12}$}; \node[left=2pt,cInk] at (h23) {$u_{23}$}; \node[right=2pt,cInk] at (h13) {$u_{13}$};
\end{scope}
\draw[{Stealth}-{Stealth},line width=0.9pt] (10.35,2.0)--(11.75,2.0) node[midway,above]{flip};
\begin{scope}[xshift=13.3cm,yshift=2.0cm]
\coordinate (h1) at (330:1.55); \coordinate (h12) at (270:1.55); \coordinate (h2) at (210:1.55); \coordinate (h23) at (150:1.55); \coordinate (h3) at (90:1.55); \coordinate (h13) at (30:1.55); \coordinate (c) at (0,0);
\fill[cOrb!5] (c)--(h23)--(h3)--(h13)--cycle; \fill[cOrb!11] (c)--(h23)--(h2)--(h12)--cycle; \fill[cOrb!18] (c)--(h13)--(h1)--(h12)--cycle;
\draw[cInk,line width=0.6pt] (h1)--(h12)--(h2)--(h23)--(h3)--(h13)--cycle;
\draw[cInk,line width=0.6pt] (c)--(h12) (c)--(h23) (c)--(h13);
\draw[star] (c)--(h1) (c)--(h2) (c)--(h3);
\foreach \q in {h12,h23,h13}{\node[spin,draw=cInk] at (\q) {};}
\foreach \q in {h1,h2,h3}{\node[cspin] at (\q) {};}
\node[cspin] at (c) {}; \node[inner sep=0pt] at (60:0.46) {$x_0$};
\node[right=2pt] at (h1) {$x_1$}; \node[left=2pt] at (h2) {$x_2$}; \node[above=2pt] at (h3) {$x_3$};
\node[below=2pt,cInk] at (h12) {$u_{12}$}; \node[left=2pt,cInk] at (h23) {$u_{23}$}; \node[right=2pt,cInk] at (h13) {$u_{13}$};
\end{scope}
\node at (11.05,-0.95) {(b)};
\end{tikzpicture}
\caption{(a) The cube of Adler, Bobenko and Suris. The filled vertices form the tetrahedron of the star-triangle relation: the central spin $x_0$, which corresponds to $u_{123}$ in the text, and the spins $x_1,x_2,x_3$. The diagonals which meet at $x_0$ form the star (blue), and the other three diagonals form the triangle (orange). The fields at the open vertices drop out of the equation for the filled tetrahedron. (b) The same cube seen along the diagonal from $u$ to $x_0$. The three faces at $u$ and the three faces at $x_0$ are two tilings of one hexagon. Each face carries one diagonal between filled vertices. The flip from one tiling to the other replaces the triangle by the star and leaves the boundary unchanged.}
\label{fig:cube}
\end{figure*}

The eight vertices split into two tetrahedra, see Figure~\ref{fig:cube}(a). Consider the three faces which meet at one vertex $u_0$, and multiply their three-leg equations centered at $u_0$. Each edge of the cube at $u_0$ belongs to two of these faces, and its two legs cancel. Only the legs along the diagonals of the faces remain,
\begin{multline}\label{eq:tetra}
F(u_0,u_1;\alpha_2-\alpha_3)\,F(u_0,u_2;\alpha_3-\alpha_1)\\
\times F(u_0,u_3;\alpha_1-\alpha_2)=1 .
\end{multline}
This equation involves the fields of one tetrahedron only. Comparing it with (\ref{eq:AS}), we see that it is the Bethe Ansatz equation, and that the spectral parameters are differences of lattice parameters,
\begin{equation}\label{eq:rapidity}
\begin{gathered}
A_1=\alpha_3-\alpha_2,\qquad A_2=\alpha_1-\alpha_3,\\ A_3-\tfrac12(a+b)\,\omega=\alpha_2-\alpha_1 ,
\end{gathered}
\end{equation}
up to the labeling of the vertices and the shift of one spin in (\ref{eq:Q4id}). The balancing condition is the statement that these differences add up to zero. The three diagonals at $u_0$ form the star. The diagonals of the three opposite faces form the triangle, and their parameters are the sums $A_i+A_j$, in agreement with (\ref{eq:str}).

For Q4 the leg functions along an edge and along a diagonal coincide \cite{Adler:2002abs}. Therefore every face of the cube is itself a Bethe Ansatz equation of the $SU(2)$ theory with six chiral multiplets, and the consistency around the cube is a statement about Bethe roots. Start from generic spins $u,u_1,u_2,u_3$, for which the equations of the faces are nonsingular, and let $u_{12},u_{13},u_{23}$ be the Bethe roots of the three faces adjacent to $u$. Then the three remaining faces have a common Bethe root $u_{123}$. Its Weyl orbit is independent of $u$ and is the solution of (\ref{eq:tetra}) with the spins $u_1,u_2,u_3$. The star-triangle move is then the replacement of three faces of the cube by the opposite three, see Figure~\ref{fig:cube}(b)\footnote{We refer to \cite{Bazhanov:2016ajm} for a systematic discussion of the relation between star-triangle relations and quad-equations.}.

\begin{figure*}[t]
\centering
\begin{tikzpicture}[scale=0.95,every node/.style={font=\footnotesize},line width=0.9pt]
\node[gauge] (z1) at (0,0) {$z_1$}; \node[plain gauge] (z2) at (2.3,0) {$z_2$};
\node[flav] (f1) at (-1.65,0.95) {$x_1$}; \node[flav] (f2) at (-1.65,-0.95) {$x_2$};
\node[flav] (f3) at (3.95,0.95) {$x_3$}; \node[flav] (f4) at (3.95,-0.95) {$x_4$};
\draw[star] (z1)--(z2) node[tag,midway,text=black]{$c$};
\draw[star] (z1)--(f1) node[tag,midway,text=black]{$a_1$}; \draw[star] (z1)--(f2) node[tag,midway,text=black]{$a_2$};
\draw (z2)--(f3) node[tag,midway]{$b_1$}; \draw (z2)--(f4) node[tag,midway]{$b_2$};
\draw[-{Stealth}] (4.85,0)--(6.75,0) node[midway,above]{duality at $z_1$};
\begin{scope}[xshift=9.15cm]
\node[plain gauge] (w) at (0,0) {$z_2$};
\node[flav] (g1) at (-1.65,0.95) {$x_1$}; \node[flav] (g2) at (-1.65,-0.95) {$x_2$};
\node[flav] (g3) at (1.65,0.95) {$x_3$}; \node[flav] (g4) at (1.65,-0.95) {$x_4$};
\draw[tri] (w)--(g1) node[tag,midway,text=black]{$ca_1$}; \draw[tri] (w)--(g2) node[tag,midway,text=black]{$ca_2$};
\draw[tri] (g1)--(g2) node[tag,midway,text=black]{$a_1a_2$};
\draw (w)--(g3) node[tag,midway]{$b_1$}; \draw (w)--(g4) node[tag,midway]{$b_2$};
\end{scope}
\end{tikzpicture}
\caption{A quiver with two nodes. Circles are $SU(2)$ gauge groups and squares are external spins. An edge with parameter $a$ joining $z$ and $x$ contributes the factor $\psi_a(z,x)$ to the Bethe Ansatz operator of the node $z$. The duality at $z_1$ replaces the star centered at $z_1$ (blue) by a triangle (orange) and gives the $SU(2)$ theory with eight fundamental chiral multiplets. The edge joining $x_1$ and $x_2$ stands for gauge singlets and does not enter the equation of $z_2$.}
\label{fig:quiver}
\end{figure*}
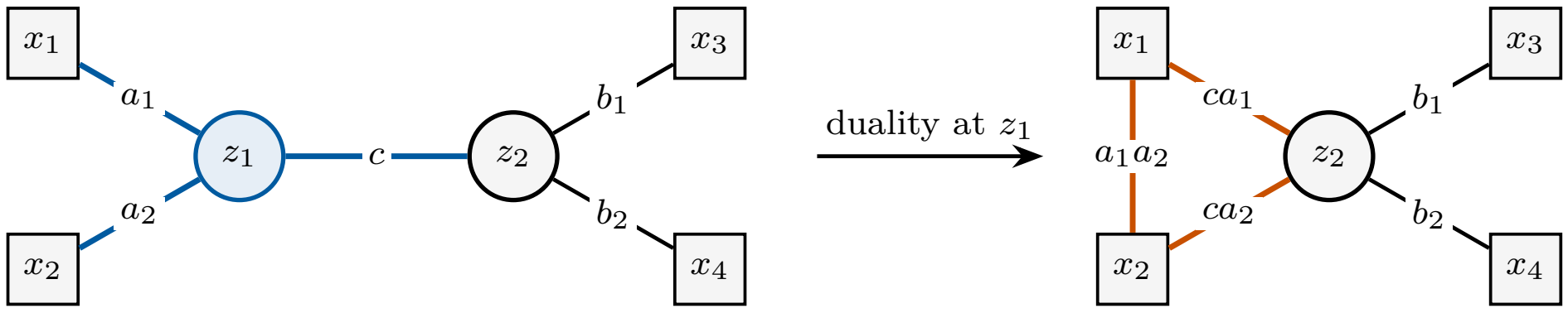

\subsection{Quivers and the Bethe sum for the star-triangle relation}\label{sec:quiver}

A lattice of spins corresponds to a quiver theory with one $SU(2)$ gauge group for every integrated spin. The Bethe Ansatz equations of the quiver are the equations $Q=1$ at all these spins\footnote{In \cite{Adler:2002abs} such systems are called discrete Toda-type equations.}. The duality of one gauge node is a local move on the lattice, and the Bethe Ansatz equations are compatible with it. For the quiver of Figure~\ref{fig:quiver}, let $z_1$ be the non-trivial solution at the first node. The three-leg equation (\ref{eq:threeleg1}) centered at its neighbor $z_2$ gives
\begin{equation}
\psi_c(z_2,z_1)=z_2^{-2n}\,\psi_{ca_1}(z_2,x_1)\,\psi_{ca_2}(z_2,x_2).
\end{equation}
One leg is traded for two legs, and the equation at $z_2$ becomes the Bethe Ansatz equation of the $SU(2)$ theory with eight fundamental chiral multiplets. Thus the Bethe roots of the two dual descriptions are mapped to each other.

Finally, we return to the index. In the spin variables the main formula (\ref{eq:claim}) reads
\begin{multline}\label{eq:strBA}
\frac{(p;p)_\infty(q;q)_\infty}{H(\hat x_0)}\sum_{m=1}^{ab}S(\hat x_0h^{-m})\prod_{i=1}^3W_{a_i}(x_i,\hat x_0h^{-m})\\
=R\,W_{a_1a_2}(x_1,x_2)\,W_{a_1a_3}(x_1,x_3)\,W_{a_2a_3}(x_2,x_3),
\end{multline}
where $\hat x_0=\zh$ is the solution of Q4 for the given outer spins. This is an exact form of the star-triangle relation, in which the integral over the central spin is replaced by a Bethe sum. It is reminiscent of the picture found in \cite{Bazhanov:2010kz,Kels:2017vbc} near a root of unity, where the continuous spin model reduces to a model with discrete spins placed around a Q4 solution\footnote{It seems that the two pictures are related by a modular transformation of the elliptic gamma function, but we do not know how to make this precise. The root-of-unity limit for multi-component spins was studied by Yamazaki \cite{Yamazaki:2026}.}. However, in (\ref{eq:strBA}) both the $ab$ positions and the Jacobian depend on all three neighbors, so a discrete model with a fixed set of spin values would require a further construction which separates this dependence into local weights.

The correspondence is summarized in Table~\ref{tab:dict}.

\begin{table*}[t]
\caption{The correspondence of Section~\ref{sec:str}. The last two rows are explained in Section~\ref{sec:dilog}.}
\label{tab:dict}
\begin{ruledtabular}
\begin{tabular}{lll}
lattice model & gauge theory & quad-equations\\
\hline
central spin & gauge fugacity $z$ & field at a vertex\\
spins $x_i$, spectral parameters $a_i$ & flavor fugacities $a_ix_i^{\pm1}$ & fields, differences of $\alpha_i$\\
saddle point equation & Bethe Ansatz equation & three-leg form of Q4\\
classical solution & non-trivial Weyl orbit & solution of the affine-linear equation\\
 & Weyl-fixed solutions & points $2u_0=0$\\
equations at the outer spins & relations (\ref{eq:M}) & three-leg forms at other vertices\\
star-triangle relation & Seiberg duality & flip of the cube\\
lattice & quiver & discrete Toda-type equations\\
action & twisted superpotential & Lagrangian of the three-leg form\\
classical star-triangle relation & on-shell duality (\ref{eq:dW}) & flip invariance of the action\\
\end{tabular}
\end{ruledtabular}
\end{table*}

\section{Twisted superpotential and the elliptic dilogarithm}\label{sec:dilog}

In Section~\ref{sec:str} we discussed the Bethe Ansatz equation. We now turn to the function whose critical points are its solutions. In gauge theory it is the twisted superpotential, and in the lattice model it is the action. The main point of this section is that a single statement, the agreement of the actions of the star and of the triangle at the Bethe root up to a quadratic polynomial, contains the equations for the Bethe root, the formula for the index at $p=q$, and Bloch's relation for the elliptic dilogarithm. The first two are its derivatives, and the last one is its single-valued form. The argument does not depend on the number of flavors, and we present it for all $N_f$.

\subsection{Setup for all \texorpdfstring{$N_f$}{Nf}}\label{sec:setup}

It is convenient to remove the nomes $p$ and $q$ from the equation. By (\ref{eq:th2}), the shift $t\to h^{-N}t$ of one fugacity multiplies $\theta(t/z;h)/\theta(tz;h)$ by $z^{-2N}$. Hence the operator (\ref{eq:Q}) does not change if we replace $t_i$ by
\begin{equation}\label{eq:ynorm}
y_i=t_i\quad(i\le5),\qquad y_6=t_6h^{-a-b},
\end{equation}
with $\prod_iy_i=1$, and drop the term with $a+b$ in the exponent\footnote{In this normalization $Q$ is a ratio of Jacobi theta functions $\theta_1$ without an exponential factor. It was shown in \cite{Eghrari:2026hhq} for equal nomes that such a form exists if and only if the theory has an anomaly-free R-symmetry with integer charges. For $p=q$ the choice (\ref{eq:ynorm}) corresponds to the charge $2$ for one chiral multiplet and $0$ for the others.}. In general, let $N_f\ge2$, $\prod_{i=1}^{2N_f}y_i=1$ and
\begin{equation}\label{eq:QNf}
Q(z)=z^{2N_f}\prod_{i=1}^{2N_f}\frac{\theta(y_i/z;h)}{\theta(y_iz;h)} .
\end{equation}
The equation $Q=1$ is the Bethe Ansatz equation of the $USp(2N_c)$ theory with $2N_f$ fundamental chiral multiplets in the normalization of \cite{Closset:2017bse}. As in Section~\ref{sec:count}, the solutions of $Q=1$ are the four Weyl-fixed points and $N_f-2$ non-trivial Weyl orbits, represented by $\zh_l^{\pm1}$. The factorization of $1-Q$, evaluated at $x=y_i$, gives the analogue of (\ref{eq:M}),
\begin{equation}\label{eq:mu}
\mu=\frac{y_i\prod_{l=1}^{N_f-2}\theta(y_i\zh_l^{\pm1};h)}{\prod_{j\neq i}\theta(y_iy_j;h)}\qquad\text{for every } i.
\end{equation}

These relations determine the orbits. Write $y_i=e^{2\pi i\nu_i}$, $\zh_l=e^{2\pi i\uh_l}$, $X_i=\wp(\nu_i)$ and $\Pi(X)=\prod_l(X-\wp(\uh_l))$. By (\ref{eq:wpratio}) and (\ref{eq:mu}),
\begin{equation}
\Pi(X_i)=C\,r_i,\qquad r_i=\frac{\prod_{j\neq i}\theta(y_iy_j;h)}{y_i\,\theta(y_i;h)^{2(N_f-2)}},
\end{equation}
with the same constant $C$ for all $i$. A polynomial of degree $N_f-2$ is fixed by its values at $N_f-1$ points, so for generic fugacities, by Lagrange interpolation, the numbers $\wp(\uh_l)$ are the roots of
\begin{equation}\label{eq:Lagrange}
\sum_{i=1}^{N_f-1}r_i\prod_{\substack{1\le j\le N_f-1\\ j\neq i}}\frac{X-X_j}{X_i-X_j}=0 .
\end{equation}
For $N_f=3$ this equation is linear and its solution is (\ref{eq:root}). For $N_f=4$ it is quadratic.

For the index, let $N_f\ge3$ and $|t_i|<1$, and denote by $\Z_{N_f}$ the integrand (\ref{eq:Z}) with $2N_f$ chiral multiplets and $\prod_i t_i=(pq)^{N_f-2}$. Under the shift by $T=h^{ab}$ one has
\begin{align*}
\Z_{N_f}(z/T)&=Q_{N_f}(z)\Z_{N_f}(z),\\
Q_{N_f}(z)&=z^{2N_f-2(N_f-2)(a+b)}
\prod_{i=1}^{2N_f}\frac{\theta(t_i/z;h)}{\theta(t_i z;h)}.
\end{align*}
Indeed, the contribution of each chiral multiplet is given by $\Lambda(t_i/z)/\Lambda(t_i z/T)$, where $\Lambda$ is the function in (\ref{eq:Lambda}). By (\ref{eq:th2}) this is the corresponding ratio of theta functions times
$(-t_i)^{-ab}z^{1-a-b}h^{ab(a+b)/2}$.
The vector multiplet contributes $z^{4(a+b)}h^{-2ab(a+b)}$, so all powers of $h$ cancel by the balancing condition. Thus the contour argument of Section~\ref{sec:BA} applies with $\Z_{N_f}$ in (\ref{eq:Ztot}) and $H=z\partial_z Q_{N_f}$. In the argument of Appendix~\ref{app:anti} the double product becomes $(pq)^{N_fjl}(\prod_i t_i)^{-jl}=(pq)^{2jl}$, so the cancellation at the Weyl-fixed points does not change. Therefore the index of the $SU(2)$ theory with $\prod_it_i=(pq)^{N_f-2}$ is
\begin{equation}\label{eq:BANf}
I=(p;p)_\infty(q;q)_\infty\sum_{l=1}^{N_f-2}\frac{\Z_{\rm tot}(\zh_l)}{H(\zh_l)} ,
\end{equation}
where the orbits are those of (\ref{eq:QNf}) with $y_i=t_i$ for $i<2N_f$ and $y_{2N_f}=t_{2N_f}h^{-(N_f-2)(a+b)}$.

For $N_f=2$ the product of the four $t_i$ is equal to one, which is incompatible with $|t_i|<1$ for all $i$. In this case there are no non-trivial orbits, and the index has to be defined as a limit, see Section~\ref{sec:csb}. The case $N_f=2$ will be the starting point of an induction in Section~\ref{sec:omega}.

\subsection{The twisted superpotential as an action}\label{sec:W}

The logarithm of the Bethe Ansatz operator is a sum of functions $\log\theta$, and $\log\theta$ is the derivative of a sum of dilogarithms. Let
\begin{equation}\label{eq:Ldef}
L(y)=\sum_{m=0}^\infty\Big[\mathrm{Li}_2\big(h^{m+1}/y\big)-\mathrm{Li}_2\big(yh^m\big)\Big]
\end{equation}
for $|h|<|y|<1$, and by analytic continuation for other $y$. Since $y\,\partial_y\mathrm{Li}_2(y)=-\log(1-y)$, one has $y\,\partial_yL(y)=\log\theta(y;h)$. This function has a simple origin \cite{Closset:2017bse}. On a torus, a four-dimensional chiral multiplet of fugacity $y$ becomes a tower of three-dimensional chiral multiplets on a circle, with fugacities $yh^m$, $m\in\mathbb Z$. Each of them contributes a dilogarithm to the twisted superpotential, and up to polynomial terms the sum over the tower is $L(y)$.

The twisted superpotentials of the gauge theory and of the mesons are
\begin{gather}
\cW_A(u)=\frac{1}{2\pi i}\sum_{j=1}^{2N_f}\big[L(y_jz)+L(y_j/z)\big]-2\pi i\,N_f\,u^2,\nonumber\\
\cW_B=\frac{1}{2\pi i}\sum_{i<j}L(y_iy_j),\label{eq:WAB}
\end{gather}
and the Bethe Ansatz operator is
\begin{equation}\label{eq:QW}
Q(z)=\exp\big(-\partial_u\cW_A(u)\big).
\end{equation}
The Bethe root is a critical point of $\cW_A$, up to the integers $k_l$ in $\partial_u\cW_A(\uh_l)=-2\pi ik_l$.

For $N_f=3$ the superpotential splits into edge and one-spin terms. The contribution of an edge is
\begin{multline}\label{eq:Lagr}
\mathcal L_a(x,y)=\frac{1}{2\pi i}\big[L(axy)+L(ax/y)\\
+L(ay/x)+L(a/xy)\big].
\end{multline}
The leg function is $\psi_a(z,x)=\exp(-\partial_u\mathcal L_a(z,x))$. We write the normalized fugacities as $y_{2i-1}=b_ix_i'$ and $y_{2i}=b_i/x_i'$ with $b_1b_2b_3=1$. Then
\begin{align*}
\cW_A(u)&=\sum_i\mathcal L_{b_i}(z,x_i')-6\pi i u^2,\\
\cW_B&=\sum_{i<j}\mathcal L_{b_ib_j}(x_i',x_j')
+\frac{1}{2\pi i}\sum_i L(b_i^2).
\end{align*}
Thus $\mathcal L_a$ is the action of an edge, $\cW_A$ is the action of the star, and $\cW_B$ is the action of the triangle. The quadratic term in $\cW_A$ depends only on the central spin and gives the factor $z^6$ in (\ref{eq:QNf}). The last sum in $\cW_B$ does not depend on the spins. The change from $(a_i,x_i)$ to $(b_i,x_i')$ is the shift in (\ref{eq:Q4id})\footnote{In the theory of quad-equations $\mathcal L_a$ is the Lagrangian of the three-leg form \cite{Adler:2002abs}. Kels \cite{Kels:2020zjn} gives the Lagrangian of the quasi-classical limit in a similar form, as an infinite sum of dilogarithms.}.

The Jacobian $H(\zh)=-\cW_A''(\uh)/2\pi i$ is given by the second derivative of the superpotential, so (\ref{eq:BAintro}) can be written as
\begin{equation}
I=-2\pi i\,(p;p)_\infty(q;q)_\infty\,\frac{\Z_{\rm tot}(\zh)}{\cW_A''(\uh)} .
\end{equation}
This has the form of a saddle point approximation, but it is exact. The inverse of the second derivative is the residue of $1/(1-Q)$ in the variable $u$ at a simple Bethe root.

\subsection{Duality on shell and its derivatives}\label{sec:omega}

We compare the two superpotentials at the Bethe roots. Define
\begin{equation}
\Phi=\sum_{l=1}^{N_f-2}\big[\cW_A(\uh_l)+2\pi ik_l\uh_l\big]-\cW_B ,
\end{equation}
as a function of the chemical potentials $\nu_i$ with $\sum_i\nu_i=0$ and of the modulus $\omega$. For $N_f=3$ this is the difference of the superpotentials of Theory A and Theory B. In general, a Bethe vacuum of the $USp(2N_c)$ theory is a choice of $N_c$ of the $N_f-2$ orbits, and the vacuum of the dual theory is given by the remaining orbits \cite{Closset:2017bse}. The sum over all orbits is the case $N_c=N_f-2$, in which the dual theory consists of the mesons only. We continue to call the two theories A and B. The variables $\nu_i$ and $\omega$ are independent, which is the advantage of the normalization (\ref{eq:ynorm}). Since $\uh_l$ is a critical point, its dependence on the parameters does not contribute to the first derivatives of $\Phi$. Only the explicit dependence of $\cW_A$ and $\cW_B$ on $\nu_i$ and $\omega$ has to be differentiated. We take the two derivatives in turn, near a generic point and with fixed branches of all functions. The derivatives of one superpotential with respect to the gauge variable and the modulus were used in \cite{Cheng:2026ebv} to compute the fibering operator of the $\mathcal N=4$ theory with gauge group $SU(2)$.

\para{The chemical potentials} Put $d=2N_f$. We take $\nu_i$ with $i<d$ as independent variables, with $\nu_d=-\sum_{i<d}\nu_i$. The derivative with respect to $\nu_i$ is then $D_i=\partial_{\nu_i}-\partial_{\nu_d}$. Define
\begin{equation*}
R_i=\frac{\prod_l\theta(y_i\zh_l^{\pm1};h)}
{\prod_{j\ne i}\theta(y_iy_j;h)}.
\end{equation*}
Since the roots are critical points, $\exp(D_i\Phi)=R_i/R_d$. By (\ref{eq:mu}) one has $y_iR_i=\mu$ for every $i$, so $\mu$ cancels in the ratio, and
\begin{equation}
D_i\Phi=-2\pi i(\nu_i-\nu_d)+2\pi i(m_i-m_d),
\end{equation}
where the $m_i$ are integers which depend on the branches. A common shift of all $m_i$ has no effect, since $\sum_i\nu_i=0$. Integrating, we obtain the duality of the on-shell superpotentials,
\begin{equation}\label{eq:dW}
\Phi=-\pi i\sum_{i=1}^{2N_f}\nu_i^2+2\pi i\sum_{i=1}^{2N_f}m_i\nu_i+c(\omega) .
\end{equation}
In other words, \textit{at the Bethe roots the superpotential of Theory A is equal to the superpotential of Theory B, up to a quadratic polynomial in the chemical potentials}\footnote{The constant can also be found. Under $\omega\to-1/\omega$ the function $\log\vartheta$ defined in (\ref{eq:vtheta}) transforms with an anomaly which contains $L$ \cite{Pasol:2017pob}. Combining the identity (\ref{eq:CKW}) below with its modular transform, one obtains $\Phi=-\pi i\sum_i\nu_i^2+\frac{1}{12}\pi i\,N_f(2N_f-7)$ modulo $2\pi i(\mathbb Z+\mathbb Z\omega+\sum_i\mathbb Z\nu_i)$.}. The relations (\ref{eq:mu}), which determine the Bethe roots, are its derivatives. They express the matching of the flux operators of the dual theories \cite{Closset:2017bse}\footnote{The integers $m_i$ reflect the choice of branches. Shifting a branch of $\mathrm{Li}_2$ or of a logarithm changes a twisted superpotential by $2\pi i$ times an integer combination of $1$, $\omega$ and the chemical potentials, and superpotentials which differ in this way are equivalent \cite{Closset:2017bse}. Linear terms with integer coefficients also appear in the classical star-triangle relation \cite{Kels:2020zjn}, and such integers are needed for the variational description of the equations of the list \cite{Richardson:2025}.}. In the lattice model (\ref{eq:dW}) is the finite-nome counterpart of the classical star-triangle relation of Bazhanov and Sergeev \cite{Bazhanov:2010kz}. In the theory of quad-equations it is the invariance of the action under the flip of the cube. This property was found by Lobb and Nijhoff for several equations \cite{Lobb:2009} and proved by Bobenko and Suris for all equations of the list \cite{Bobenko:2009}.

\para{The modulus} The modulus $\omega$ enters all edges at once. Differentiating (\ref{eq:Ldef}) term by term, one finds
\begin{gather}
\frac{1}{2\pi i}\frac{\partial L(y)}{\partial\omega}=-\log\vartheta(y),\label{eq:Lomega}\\
\vartheta(y)=\prod_{m=0}^\infty\frac{(1-h^{m+1}/y)^{m+1}}{(1-yh^m)^{m}}=\theta(y;h)\,\G(y;h,h).\label{eq:vtheta}
\end{gather}
Thus the elliptic gamma function with equal nomes appears as the derivative of the superpotential of a chiral multiplet with respect to the modulus. The function $\vartheta$ was studied by Pa\c{s}ol and Zudilin \cite{Pasol:2017pob}, and it is the building block of the fibering operator of Closset, Kim and Willett \cite{Closset:2017bse}. The derivative of $\Phi$ is
\begin{equation}\label{eq:dPhi}
\frac{\partial\Phi}{\partial\omega}=\sum_{i<j}\log\vartheta(y_iy_j)-\sum_{l,j}\log\big[\vartheta(y_j\zh_l)\,\vartheta(y_j/\zh_l)\big].
\end{equation}
On the other hand, by (\ref{eq:dW}) it is equal to $c'(\omega)$ and does not depend on the chemical potentials. This leads to the identity for the fibering operators. Namely, for generic $y_i$ with $\prod_i y_i=1$ and $N_f\ge2$, the non-trivial orbits of (\ref{eq:QNf}) satisfy
\begin{equation}\label{eq:CKW}
\prod_{l=1}^{N_f-2}\prod_{i=1}^{2N_f}\vartheta(y_i\zh_l)\,\vartheta(y_i/\zh_l)=\prod_{1\le i<j\le2N_f}\vartheta(y_iy_j),
\end{equation}
which is the identity of Closset, Kim and Willett \cite{Closset:2017bse} in multiplicative variables. Let $\Psi_{N_f}$ be the ratio of the left-hand side and the right-hand side. By (\ref{eq:dPhi}) it is equal to $\exp[-c'(\omega)]$, so it depends only on $h$, and it remains to fix the normalization.

To show that $\Psi_{N_f}=1$ we use a point where the duality becomes trivial. The ratio $\Psi_{N_f}$ is a single-valued meromorphic function of the fugacities, since by $\vartheta(hx)=-x^{-1}\theta(x;h)\vartheta(x)$ and $Q(\zh_l)=1$ it does not depend on the representatives $\zh_l$. We may therefore evaluate it at $y_1y_2=1$. There the factors with $y_1$ and $y_2$ in $Q$ reduce to $z^{-2}$, and we are left with the equation for $N_f-1$ flavors and the fugacities $y_3,\dots,y_{2N_f}$. One orbit tends to $1/y_1$ and disappears, and the others become the orbits of the reduced equation. Using $\vartheta(x)\vartheta(1/x)=1$, which follows from (\ref{eq:G2}), and $\vartheta(1)=1$, we see that the factors with $y_1,y_2$ on the surviving orbits cancel in reciprocal pairs. The disappearing orbit contributes $\prod_{j\ge3}\vartheta(y_1y_j)\vartheta(y_2y_j)$, which are the remaining factors with $y_1$ or $y_2$ on the right-hand side. Hence $\Psi_{N_f}=\Psi_{N_f-1}$. For $N_f=2$ there are no non-trivial orbits, and the right-hand side of (\ref{eq:CKW}) is equal to one. This proves (\ref{eq:CKW}) for all $N_f$. In gauge theory this corresponds to giving a mass to one flavor at a time.

For a Bethe vacuum of the $USp(2N_c)$ theory, we move the factors of the $N_f-N_c-2$ complementary orbits to the other side and use $\vartheta(x)^{-1}=\vartheta(1/x)$. For $0\le N_c\le N_f-2$ this gives the matching of the fibering operators for every pair of dual vacua\footnote{For three-dimensional dualities see \cite{Closset:2018ghr}.}.

\begin{figure*}[t]
\centering
\begin{tikzpicture}[>=Stealth,every node/.append style={font=\footnotesize}]
\node[rbox,draw=cOrb,fill=cOrb!8] (W) at (0,0) {\textbf{Off shell} $\cW_A(u)$\\ action of the star\\ with a free central spin\\[3pt] $\partial_u$: equation $Q=1$\\ $\partial_u^2$: Jacobian $H$,\\ \phantom{$\partial_u^2$: }handle-gluing operator};
\node[rbox,draw=black,fill=black!4] (P) at (5.75,0) {\textbf{On-shell difference}\\[2pt] $\Phi=\cW_A(\uh)-\cW_B$\\ $\quad+2\pi i k\uh$\\[2pt] quadratic in the $\nu_i$};
\node[rbox,draw=cFix,fill=cFix!7,anchor=west,text width=5.0cm] (N) at (10.35,1.42) {\textbf{Relations} (\ref{eq:mu}), built from $\theta(y;h)$\\ \mbox{flux operators, outer-spin equations,}\\ closed form of the Bethe root};
\node[rbox,draw=cFix,fill=cFix!7,anchor=west,text width=5.0cm] (O) at (10.35,0) {\textbf{Identity} (\ref{eq:CKW}), built from $\vartheta(y)$\\ \mbox{fibering operators, index at $p=q$,}\\ \mbox{star-triangle relation at $p=q$}};
\node[rbox,draw=cFix,fill=cFix!7,anchor=west,text width=5.0cm] (D) at (10.35,-1.42) {\textbf{Bloch's relation} (\ref{eq:Drel}), from $D(h;y)$\\ star action $=$ triangle action,\\ \mbox{no polynomial and no integers}};
\draw[->,line width=0.9pt] (W)--(P) node[midway,above]{put $u=\uh$};
\draw[->,line width=0.9pt] (P.east)--(O.west) node[midway,above,fill=white,inner sep=1.5pt]{$\partial/\partial\omega$};
\draw[->,line width=0.9pt] (P.north) |- (N.west) node[pos=0.72,above]{$D_i$};
\draw[->,line width=0.9pt] (P.south) |- (D.west) node[pos=0.72,above]{single-valued version};
\end{tikzpicture}
\caption{The six-chiral case ($N_f=3$) of Section~\ref{sec:dilog}. The integer $k$ fixes the branch. The equality of the on-shell superpotentials of the two dual theories has two derivatives and one single-valued form, and these are the three results on the right. The operators are those of \cite{Closset:2017bse}.}
\label{fig:logic}
\end{figure*}
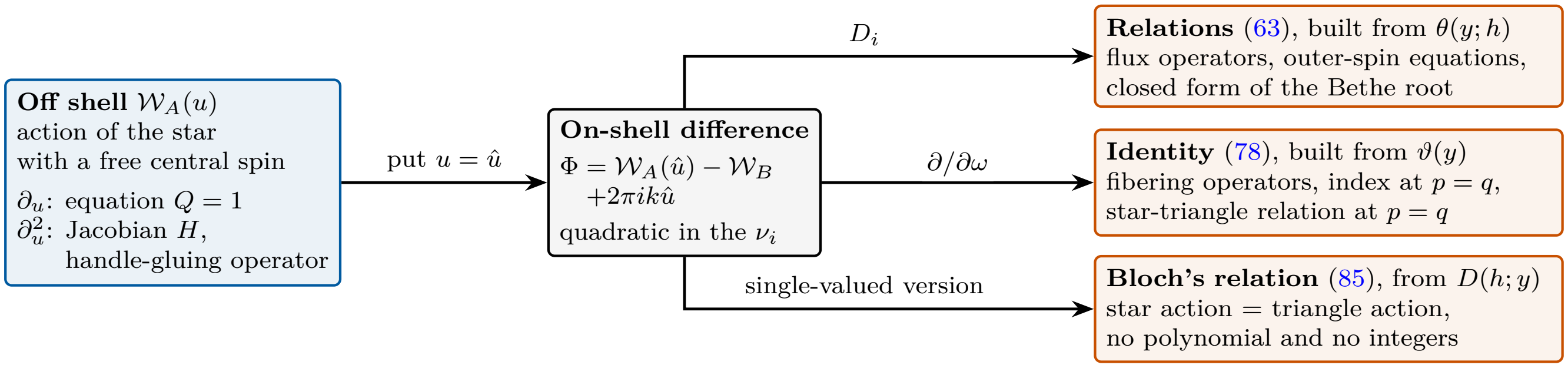

\para{The index at equal nomes} For $N_f=3$ and $p=q$ the identity (\ref{eq:CKW}) is our main formula. In terms of the fugacities $t_i$ it reads
\begin{equation}\label{eq:CKW3}
\prod_{1\le i<j\le6}\vartheta(t_it_j)=-\frac{1}{h\,M^2}\prod_{j=1}^6\vartheta(t_j\zh)\,\vartheta(t_j/\zh) ,
\end{equation}
and by (\ref{eq:M}) this is equivalent to (\ref{eq:11})\footnote{One needs the relation $hM^3\prod_{i<j}\theta(t_it_j;h)=\zh\prod_j\theta(t_j/\zh;h)$. Its square follows from the product of the six relations (\ref{eq:M}) and from $Q(\zh)=1$. The sign is found at $t_1t_2=h$, as in Step~3 of Section~\ref{sec:proof}.}. This is a second proof of (\ref{eq:11}). It explains why the value of the elliptic beta integral is related to its integrand at the Bethe root: both sides are derivatives with respect to $\omega$ of superpotentials which agree on shell. The logic of the argument is summarized in Figure~\ref{fig:logic}.

\subsection{Why the elliptic dilogarithm}\label{sec:bloch}

The duality (\ref{eq:dW}) contains a quadratic polynomial and integers which depend on the choice of branches. They appear because $L$ is a multivalued function. It is natural to ask whether the action of an edge can be replaced by a single-valued function for which the star and the triangle agree exactly.

For the ordinary dilogarithm the answer is well known. The function $\mathrm{Li}_2$ satisfies its functional equations only up to products of logarithms. These terms disappear for the Bloch-Wigner function
\begin{equation}\label{eq:BW}
D(y)=\mathrm{Im}\,\mathrm{Li}_2(y)+\log|y|\,\arg(1-y),
\end{equation}
which is single-valued. The correction is $\log|y|$ times the imaginary part of the derivative of $\mathrm{Li}_2$, up to a sign. The elliptic version is the sum over the same tower as in (\ref{eq:Ldef}),
\begin{equation}\label{eq:Ddef}
D(h;x)=\sum_{m\in\mathbb Z}D(xh^m) .
\end{equation}
This is the elliptic dilogarithm of Bloch \cite{Bloch:2000}\footnote{In \cite{Closset:2017bse} the name elliptic dilogarithm is used for a holomorphic multivalued function, which plays the role of our $L$. Here it always denotes the single-valued function (\ref{eq:Ddef}).}. It is single-valued and invariant under $x\to hx$, and it satisfies $D(h;1/x)=-D(h;x)$. Its relation to the superpotential is the same as in (\ref{eq:BW}). To write it explicitly, put $A=\log|x|/\log|h|$. For $|h|<|x|<1$ define, with the principal logarithm for each factor,
\begin{align*}
a_m&=\log(1-xh^m),\quad b_m=\log(1-h^{m+1}/x),\\
\ell_\theta&=\sum_{m\ge0}(a_m+b_m),\\
\ell_\vartheta&=\sum_{m\ge0}\big[(m+1)b_m-ma_m\big].
\end{align*}
The sums $\ell_\theta$ and $\ell_\vartheta$ are logarithms of $\theta(x;h)$ and $\vartheta(x)$, and their imaginary parts can differ from the principal arguments by multiples of $2\pi$. Pairing the terms $m$ and $-m-1$ in (\ref{eq:Ddef}) and using $D(1/y)=-D(y)$ gives
\begin{equation}\label{eq:DL}
D(h;x)=-\mathrm{Im}\,L(x)
-\log|h|\,\mathrm{Im}\big(\ell_\vartheta-A\ell_\theta\big).
\end{equation}
The first term comes from the superpotential, and the correction contains its two derivatives\footnote{The elliptic dilogarithm also appears in the study of the index of the $\mathcal N=4$ theory at large $N$ \cite{Cabo-Bizet:2019eaf}.}. The function $-\mathrm{Im}\,L(x)$ is not invariant under $x\to hx$, and the second term restores the invariance.

\para{Bloch's relation} Let $f$ be a non-constant elliptic function. Denote by $c_i$ the zeros and poles of $f$ with the multiplicities $\rho_i$, and by $d_j$ the zeros and poles of $1-f$ with the multiplicities $\sigma_j$, where poles have negative multiplicities. Bloch showed that \cite{Bloch:2000,Zagier:2000}
\begin{equation}\label{eq:Bloch}
\sum_{i,j}\rho_i\,\sigma_j\,D(h;c_i/d_j)=0 .
\end{equation}
To use this relation one needs a function for which the zeros and poles of both $f$ and $1-f$ are known. The Bethe Ansatz operator $f=Q$ is such a function. Its zeros and poles are $y_i^{\pm1}$, and the zeros of $1-Q$ are, by definition, the solutions to the Bethe Ansatz equation. They are the orbits $\zh_l^{\pm1}$ and the four Weyl-fixed points, which we denote by $w_k$. In general, elliptic Bloch relations reduce to antisymmetry and to relations for functions of degree three \cite{Bolbachan:2019}. For our purpose the function $Q$ of higher degree is more useful, since its zeros and poles are the flavor fugacities and the zeros of $1-Q$ are the Bethe vacua. The relation (\ref{eq:Bloch}) reads
\begin{multline}
2\sum_{i,l}\big[D(h;y_i\zh_l)+D(h;y_i/\zh_l)\big]\\
+2\sum_{i}\sum_{k=1}^4D(h;y_iw_k)-\sum_{i,j}D(h;y_iy_j)=0 .
\end{multline}
By the duplication formula $D(h;x^2)=2\sum_kD(h;xw_k)$ the Weyl-fixed points cancel against the diagonal terms $i=j$. They drop out of Bloch's relation, as they drop out of the index. We are left with
\begin{equation}\label{eq:Drel}
\sum_{i<j}D(h;y_iy_j)=\sum_{l,i}\big[D(h;y_i\zh_l)+D(h;y_i/\zh_l)\big].
\end{equation}

For $N_f=3$ let $\mathcal D_a(x,y)$ be the sum of $D(h;\cdot)$ over the four arguments in (\ref{eq:Lagr}). In the spin variables
\begin{equation}\label{eq:Dflip}
\sum_{i=1}^3\mathcal D_{a_i}(\zh,x_i)=\sum_{i<j}\mathcal D_{a_ia_j}(x_i,x_j)+\sum_{i=1}^3D(h;a_i^2).
\end{equation}
Thus the action of the star is equal to the action of the triangle, without polynomial terms and without integers, which answers the question above. \textit{Bloch's relation for the Bethe Ansatz operator is the exact form of the classical star-triangle relation}, in which the Lagrangian $\mathcal L_a$ is replaced by the single-valued function $\mathcal D_a$ of the same edge\footnote{Since $D(h;x)$ does not change when a fugacity is multiplied by $h$, the relation holds for all coprime $a$ and $b$ with $y_i$ replaced by $t_i$.}.

\subsection{From Bloch's relation back to the index}\label{sec:back}

The function $D(h;x)$ has a companion \cite{Zagier:1990,Zagier:2000}, which measures the modulus of $\vartheta$ in the same way as $D(h;x)$ measures its phase,
\begin{multline}\label{eq:Jdef}
J(h;x)=-\log|h|\,\big[\log|\vartheta(x)|-A\log|\theta(x;h)|\big]\\
+\frac{\log^2|h|}{3}\Big(A^3-\frac32A^2+\frac12A\Big).
\end{multline}
It is also invariant under $x\to hx$. The two functions are the real and the imaginary parts of one Kronecker double series \cite{Bloch:2000,Zagier:1990,Pasol:2017pob},
\begin{multline}\label{eq:Kron}
D(h;x)+iJ(h;x)=\frac{(\mathrm{Im}\,\omega)^2}{\pi}\\
\times\sum_{(m,n)\neq(0,0)}e^{2\pi i(m\hat A+nA)}\,\frac{m\omega+n}{|m\omega+n|^4},
\end{multline}
where $x=e^{2\pi iu}$ and $u=A\omega-\hat A$ with real $A$ and $\hat A$. The series is a sum over the lattice of periods, so its modular properties are manifest. For $\tilde\omega=-1/\omega$, $\tilde h=e^{2\pi i\tilde\omega}$ and $\tilde x=e^{2\pi iu/\omega}$ one has
\begin{equation}\label{eq:DJ}
(D+iJ)(\tilde h;\tilde x)=\frac1\omega\,(D+iJ)(h;x).
\end{equation}
The Bethe Ansatz equation is covariant under this transformation, and $\uh_l/\omega$ are the transformed Bethe roots\footnote{The operator (\ref{eq:QNf}) with the nome $\tilde h$ and the fugacities $e^{2\pi i\nu_i/\omega}$, taken at $u/\omega$, is an elliptic function of $u$ with the same zeros and poles as $Q$. Both are equal to one at $u=0$, so they coincide.}.

These facts allow us to reverse the argument. Let $\mathcal R$ be the difference of the two sides of (\ref{eq:Drel}) with $D$ replaced by $D+iJ$. Bloch's relation for $Q$ gives $\mathrm{Re}\,\mathcal R=0$, and for the transformed operator, by (\ref{eq:DJ}), it gives $\mathrm{Re}\,(\mathcal R/\omega)=0$. Since $\omega$ is not real, $\mathcal R=0$, and in particular
\begin{equation}\label{eq:Jrel}
\sum_{i<j}J(h;y_iy_j)=\sum_{l,i}\big[J(h;y_i\zh_l)+J(h;y_i/\zh_l)\big].
\end{equation}
In Appendix~\ref{app:J} we show that this relation is equivalent to $|\Psi_{N_f}|=1$. A meromorphic function of constant modulus is constant, and the evaluation at $y_1y_2=1$ gives $\Psi_{N_f}=1$. Thus Bloch's relation, together with a normalization at one point, implies the identity (\ref{eq:CKW}), and for $N_f=3$ the formula (\ref{eq:11}). Together with the contour argument of Section~\ref{sec:BA}, it gives the elliptic beta integral for $p=q$. In this sense the elliptic beta integral at equal nomes is a multiplicative lift of Bloch's relation.

Holomorphic analogues of the elliptic Bloch relation were obtained in \cite{Broedel:2019tlz}. The modular relation between products of elliptic gamma functions with equal nomes and the functions $D$ and $J$ was studied by Pa\c{s}ol and Zudilin \cite{Pasol:2017pob}. In our case the relation is applied to the zeros and poles of $Q$ and $1-Q$. The duplication formula removes the four Weyl-fixed points, the relations (\ref{eq:mu}) cancel the additional terms in $J$, and the reduction at $y_1y_2=1$ fixes the remaining phase.

\subsection{Three proofs at equal nomes}

We have obtained three proofs of the formula (\ref{eq:11}). All of them use the zeros and poles of $1-Q$, and they differ in how the ratio of the two sides is controlled. In Section~\ref{sec:proof} we used shifts of the fugacities and regularity on a compact torus, with the normalization at $t_1t_2=h$. In Section~\ref{sec:omega} we used the derivatives of the on-shell superpotential. In Section~\ref{sec:back} we used Bloch's relation on two tori related by a modular transformation, which fixes the modulus of the ratio. The last two proofs share the normalization at $y_1y_2=1$ and the relation (\ref{eq:CKW3}), and they do not need an analysis of the poles. Only the proof of Section~\ref{sec:proof} extends directly to unequal commensurate nomes.

\section{Chiral symmetry breaking}\label{sec:csb}

We now consider the limit in which
\begin{equation}\label{eq:csb}
t_5t_6=pq,\qquad t_i=s_i\ (i\le4),\qquad s_1s_2s_3s_4=1 .
\end{equation}
By (\ref{eq:G2}) the gamma functions with $t_5$ and $t_6$ cancel. This corresponds to integrating out one flavor, which leaves four fundamental chiral multiplets. In this theory the moduli space is deformed at the quantum level and the chiral symmetry is broken \cite{Seiberg:1994bz}. To take the limit on the unitary flavor torus $s_i=e^{2\pi i\varphi_i}$ we set $t_i=\rho s_i$ for $i\le4$ and $t_5t_6=pq\,\rho^{-4}$ with $\rho\to1$ from below. For generic $s_i$ the right-hand side of (\ref{eq:ebi}) vanishes, because $\G(t_5t_6)\to\G(pq)=0$. The limit of the index is supported on the loci $s_1s_j=1$, and at generic points of the support it is given by \cite{Spiridonov:2014cxa}
\begin{multline}\label{eq:delta}
I=\frac{1}{(p;p)_\infty(q;q)_\infty}\sum_{j=2}^4\G(s_1s_k)\G(s_1s_l)\\
\times\G(s_js_k)\G(s_js_l)\;\delta(\varphi_1+\varphi_j),
\end{multline}
where $(j,k,l)$ is a cyclic permutation of $(2,3,4)$ and $\delta$ is the delta function of period $1$. The delta functions can be seen directly on the right-hand side of (\ref{eq:ebi}). For $X=t_1t_3$ and $Y=t_2t_4$ near one, (\ref{eq:G2}) and (\ref{eq:G4}) give
\begin{equation}\label{eq:XY}
\G(X)\G(Y)\G(t_5t_6)\simeq\frac{(p;p)_\infty^{-1}(q;q)_\infty^{-1}\,(1-XY)}{(1-X)(1-Y)} ,
\end{equation}
and for $X=\rho^2e^{2\pi i\varphi}$, $Y=\rho^2e^{-2\pi i\varphi}$, where $\varphi=\varphi_1+\varphi_3$, the ratio $(1-XY)/[(1-X)(1-Y)]$ is the Poisson kernel\footnote{A similar behavior of a three-dimensional index was found in \cite{Gahramanov:2023lwk}.}, which tends to $\delta(\varphi)$.

The same result can be obtained from the Bethe Ansatz equation, without using the right-hand side of (\ref{eq:ebi}). For $t_5t_6=pq$ the operator (\ref{eq:Q}) reduces to
\begin{equation}\label{eq:Q4f}
Q(z)=z^4\prod_{i=1}^4\frac{\theta(s_i/z;h)}{\theta(s_iz;h)} .
\end{equation}

\para{Generic vanishing} For generic fugacities $Q$ has order four, and the four Weyl-fixed points are the only solutions of $Q=1$. The contributing orbit has disappeared\footnote{An empty set of solutions does not by itself imply that the index vanishes, since the formula (\ref{eq:BA}) was derived for generic fugacities. For example, for $0<h<1$, $(a,b)=(1,3)$ and $(t_1,\dots,t_6)=(h,-h,\sqrt h,-\sqrt h,x,h/x)$ with $h<x<1$ all zeros and poles of $Q$ cancel and $Q\equiv-1$, but the index is finite and nonzero. It is then given by the poles of the integrand.}. As $t_5t_6\to pq$, the representative $\zh$ tends to $1/t_5$ modulo $h^{\mathbb Z}$, where a zero and a pole of $Q$ meet. In this limit $\Z_{\rm tot}(\zh)$ remains finite and $H(\zh)$ diverges, so the index (\ref{eq:BAintro}) vanishes\footnote{Put $y=t_5\zh$ and $\rho\to1$. Near $y=1$ the operator $Q$ contains the factor $(1-\rho^4y)/(1-y)$, and the other factors have a finite limit. The equation $Q=1$ keeps this factor finite and different from one, so $1-y$ is of order $1-\rho$ and $H$ is of order $1/(1-\rho)$. The same factor appears in $\G(t_5\zh)\G(t_6/\zh)$, so $\Z_{\rm tot}$ is finite. In the Cardy-like limit there are solutions which end next to a pole of the integrand \cite{Eghrari:2026bc}. For them both $\Z$ and $H$ diverge, and the contribution is a residue.}.

\para{Support of the delta functions} Let $s_1s_3=1$, so that $s_2s_4=1$. By (\ref{eq:th1}) each of the two reciprocal pairs contributes $z^{-2}$ to (\ref{eq:Q4f}), and
\begin{equation}
Q(z)\equiv1 .
\end{equation}
Every point of the Bethe torus is a solution. In the language of Section~\ref{sec:str}, the legs cancel identically and the outer spins do not fix the central spin. Thus the support of the delta functions is the locus where the Bethe Ansatz equation has a continuous family of solutions\footnote{Conversely, for distinct unit-modulus fugacities $Q\equiv1$ requires two reciprocal pairs, since the zeros and poles of $Q$ must cancel.}. On this locus $H=0$, and the formula (\ref{eq:BA}) has to be understood as a limit.

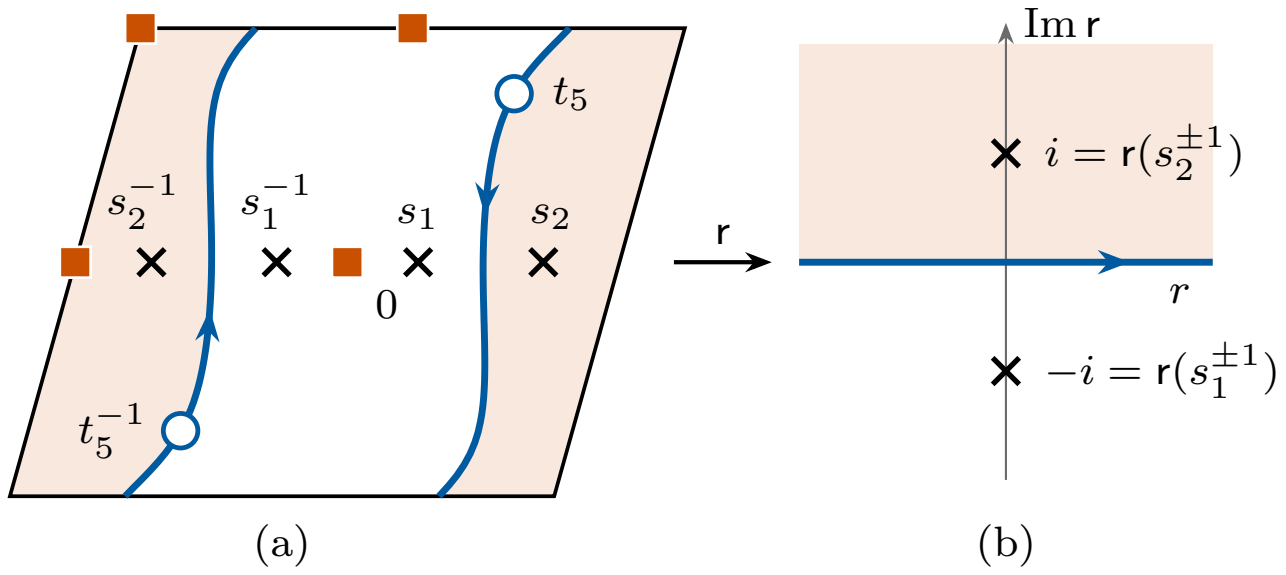
\begin{figure}[t]
\centering
\begin{tikzpicture}[x=5.0cm,y=5.0cm,scale=0.72]
\begin{scope}
\fill[cFix!13] \rootregR; \fill[cFix!13] \rootregL;
\draw[cell] (-0.62,-0.43)--(0.38,-0.43)--(0.62,0.43)--(-0.38,0.43)--cycle;
\draw[cOrb,line width=1.3pt,postaction={decorate,decoration={markings,mark=at position 0.42 with {\arrow{Stealth[length=6pt]}}}}] \rootpath;
\draw[cOrb,line width=1.3pt,postaction={decorate,decoration={markings,mark=at position 0.42 with {\arrow{Stealth[length=6pt]}}}}] \rootpathW;
\foreach \x in {0.13,-0.13,0.36,-0.36} \node[poleQ] at (\x,0) {};
\foreach \p in {(0,0),(-0.5,0),(0.12,0.43),(-0.38,0.43)} \node[fixedpt] at \p {};
\node[orbitopen,minimum size=6.5pt] at (0.3064,0.3096) {}; \node[orbitopen,minimum size=6.5pt] at (-0.3064,-0.3096) {};
\node[lab,right=4pt] at (0.3064,0.3096) {$t_5$}; \node[lab,left=3pt] at (-0.3064,-0.3096) {$t_5^{-1}$};
\node[lab,above=3pt] at (0.13,0) {$s_1$}; \node[lab,above=3pt] at (-0.13,0) {$s_1^{-1}$};
\node[lab,above=3pt] at (0.375,0) {$s_2$}; \node[lab,above=3pt] at (-0.375,0) {$s_2^{-1}$};
\node[lab,below right=2pt] at (0,0) {$0$};
\node[lab] at (-0.12,-0.52) {(a)};
\end{scope}
\draw[-{Stealth[length=5pt]},line width=0.8pt] (0.60,0)--(0.78,0) node[midway,above,lab] {$\mathsf r$};
\begin{scope}[xshift=6.05cm]
\fill[cFix!13] (-0.38,0) rectangle (0.38,0.40);
\draw[cInk,line width=0.4pt,-{Stealth[length=4pt]}] (0,-0.40)--(0,0.44) node[right,lab,black]{$\mathrm{Im}\,\mathsf r$};
\draw[cOrb,line width=1.3pt,postaction={decorate,decoration={markings,mark=at position 0.8 with {\arrow{Stealth[length=6pt]}}}}] (-0.38,0)--(0.38,0);
\node[poleQ] at (0,0.2) {}; \node[poleQ] at (0,-0.2) {};
\node[lab,right=4pt] at (0,0.2) {$i=\mathsf r(s_2^{\pm1})$}; \node[lab,right=4pt] at (0,-0.2) {$-i=\mathsf r(s_1^{\pm1})$};
\node[lab,below=1pt] at (0.32,0) {$r$};
\node[lab] at (0,-0.52) {(b)};
\end{scope}
\end{tikzpicture}
\caption{The Bethe root near the support $s_1s_3=1$, drawn for $\omega=0.24+0.86\,i$. (a) The path of the non-trivial orbit on the Bethe torus as $r$ runs from $-\infty$ to $\infty$ (blue). The two curves are exchanged by the Weyl reflection. They start and end at $t_5^{\pm1}$ (open circles), and in this example each of them winds once around the torus. The squares are the Weyl-fixed points. (b) The function $\mathsf r$ maps the torus two-to-one to the sphere and the path to the real line. The weight (\ref{eq:Kr}) has poles only at $\mathsf r=\pm i$ (crosses). The shaded regions correspond to each other.}
\label{fig:path}
\end{figure}

\para{The root near the support} Let us approach a generic point of the locus $s_1s_3=1$ from the balanced theory, with $s_1^2$, $s_2^2$ and $s_1s_2^{\pm1}$ different from one and $t_5$ fixed. Write
\begin{equation}\label{eq:scaling}
X=e^{-\epsilon(1-ir)},\qquad Y=e^{-\epsilon(1+ir)},
\end{equation}
where $\epsilon=-2\log\rho$ and $2\pi\varphi=\epsilon r$. We take $\epsilon\to0^+$ with $r$ real and fixed. Since $Q\equiv1$ at $\epsilon=0$, only the first order of $\log Q$ is needed. A pair of fugacities with the product $e^{\beta}$ contributes to $Q$ the factor $z^{-2}[1+\beta\,e_s(z)+O(\beta^2)]$, where $s$ is one of the two fugacities and
\begin{equation}
e_s(z)=1-\xi(sz)-\xi(z/s),\quad \xi(x)=\frac{x\,\theta'(x;h)}{\theta(x;h)}.
\end{equation}
This function is odd under $z\to1/z$. For the pair $t_5$, $t_6$ the product is $pq/(XY)$, and the factor $pq$ changes only the power of $z$. All powers of $z$ cancel, and the three pairs give
\begin{gather}
\log Q(z)=-i\epsilon\,\big[e_{s_1}(z)-e_{s_2}(z)\big]\big[\mathsf r(z)-r\big]+O(\epsilon^2),\label{eq:logQ}\\
\mathsf r(z)=-i\,\frac{e_{s_1}(z)+e_{s_2}(z)-2e_{t_5}(z)}{e_{s_1}(z)-e_{s_2}(z)} .\label{eq:rz}
\end{gather}
The first bracket vanishes at the four Weyl-fixed points. Up to corrections of order $\epsilon$, the non-trivial root is therefore the solution of
\begin{equation}\label{eq:rroot}
\mathsf r(\zh)=r .
\end{equation}
The function $\mathsf r$ is elliptic and invariant under $z\to1/z$. In (\ref{eq:rz}) the zeros at the Weyl-fixed points and the poles at $s_1^{\pm1}$, $s_2^{\pm1}$ cancel, and $\mathsf r$ has only two simple poles, at $t_5^{\pm1}$. Hence it takes every value on exactly one Weyl orbit, and
\begin{equation}
\mathsf r(s_1^{\pm1})=-i,\qquad \mathsf r(s_2^{\pm1})=i .
\end{equation}
On the support every point of the torus is a solution, and the direction in which the support is approached selects one Weyl orbit. For $r\to\pm\infty$ the root tends to $t_5^{\pm1}$, in agreement with the generic case. Thus the Weyl orbit of the root leaves the orbit $t_5^{\pm1}$ and returns to it when $\varphi$ crosses the support, see Figure~\ref{fig:path}.

\para{Coefficients of the delta functions} By (\ref{eq:logQ}) the Jacobian is $H(\zh)=-i\epsilon\,(e_{s_1}-e_{s_2})\,z\partial_z\mathsf r$ at $z=\zh$. The formula (\ref{eq:BAintro}) for the index becomes
\begin{gather}
I\simeq\frac{i\,(p;p)_\infty(q;q)_\infty}{\epsilon}\,\mathcal K(\zh),\\
\mathcal K(z)=\frac{\Z_{\rm tot}(z)}{[e_{s_1}(z)-e_{s_2}(z)]\,z\partial_z\mathsf r(z)} ,\label{eq:Kr}
\end{gather}
where $\Z_{\rm tot}$ is evaluated on the locus, where it is elliptic because $Q\equiv1$. The function $\mathcal K$ is elliptic and invariant under $z\to1/z$, so it is a rational function of $\mathsf r$. We find it from its poles. Near a Weyl-fixed point $z_0$ the function $\Z_{\rm tot}$ is even in $\log(z/z_0)$, and it vanishes at $z_0$ by Section~\ref{sec:fixed}. It therefore has at least a double zero, which cancels the simple zeros of the two factors in the denominator. At $t_5^{\pm1}$ the function $\mathcal K$ has a double zero, because $\mathsf r$ has a simple pole. The remaining points are $s_1^{\pm1}$ and $s_2^{\pm1}$. There the term $m=ab$ of $\Z_{\rm tot}$ has a double pole and the other terms have at most simple poles\footnote{A double pole of $\Z(zh^{-m})$ at $z=s_2$ requires that $h^m$ is a power of $p$ and also a power of $q$.}, and $e_{s_1}-e_{s_2}$ has a simple pole. Hence $\mathcal K$ has simple poles at $\mathsf r=\pm i$ and decays as $\mathsf r^{-2}$ at infinity, which gives $\mathcal K=c/(1+\mathsf r^2)$.

To find the constant $c$ we consider the point $z=s_2$. For $w=\log(z/s_2)\to0$ one has $e_{s_1}-e_{s_2}\simeq1/w$ and, by (\ref{eq:G4}),
\begin{equation}
\Z_{\rm tot}\simeq-\frac{\G(s_1^{\pm1}s_2^{\pm1})}{(p;p)_\infty^2(q;q)_\infty^2\,w^2},
\end{equation}
where the product is taken over the four choices of signs. This gives
\begin{equation*}
c=-\frac{2i\,\G(s_1^{\pm1}s_2^{\pm1})}{(p;p)_\infty^2(q;q)_\infty^2},
\end{equation*}
and the index becomes
\begin{equation}\label{eq:Poisson}
I\simeq\frac{\G(s_1^{\pm1}s_2^{\pm1})}{(p;p)_\infty(q;q)_\infty}\;\frac{2\epsilon}{\epsilon^2+(2\pi\varphi)^2} .
\end{equation}
This fixes the coefficient for a fixed value of $r=2\pi\varphi/\epsilon$. To obtain the limit as a distribution, we also need control when $|\varphi|/\epsilon$ is large.

\para{Distributional limit} We now show that in a neighborhood of a generic point of $s_1s_3=1$, away from the other two components of the support, the Bethe sum converges weakly to
\begin{equation*}
\frac{\G(s_1^{\pm1}s_2^{\pm1})}{(p;p)_\infty(q;q)_\infty}\;\delta(\varphi).
\end{equation*}
The other two components follow by permuting the fugacities.

We take $X$ and $Y$ as complex variables near one, together with the independent parameters $t_1,t_2,t_5$. Then $t_3=X/t_1$, $t_4=Y/t_2$ and $t_6=pq/(XYt_5)$. Denote by $B$ the right-hand side of (\ref{eq:BAintro}) and consider
\begin{equation*}
\mathcal F(X,Y)=\frac{(1-X)(1-Y)}{1-XY}\, B.
\end{equation*}
We need only the local order estimates of Appendix~\ref{app:general}, before its normalization step. They imply that $B$ has at most simple poles along $X=1$ and $Y=1$, and a zero of order at least one along $XY=1$. Indeed, by these estimates the order of $B$ along a divisor is not smaller than the order of the product on the left-hand side of (\ref{eq:claim}), whose only singular or vanishing factors here are $\G(X)$, $\G(Y)$ and $\G(pq/(XY))=1/\G(XY)$. This does not use the value of the integral or of the ratio $\Psi$. Hence $\mathcal F$ has no poles outside the locus $X=Y=1$ of codimension two, and by Hartogs' theorem it is holomorphic there as well.

For (\ref{eq:scaling}) with fixed $r$, the factor in front of $B$ behaves as $\epsilon(1+r^2)/2$, so (\ref{eq:Poisson}) gives
\begin{equation*}
\mathcal F(1,1)=\frac{\G(s_1^{\pm1}s_2^{\pm1})}{(p;p)_\infty(q;q)_\infty}.
\end{equation*}
The Taylor expansion of $\mathcal F$ then gives, uniformly for small $\epsilon$ and $|\varphi|$,
\begin{equation*}
B=\frac{1-e^{-2\epsilon}}{|1-e^{-\epsilon+2\pi i\varphi}|^2}
\big[\mathcal F(1,1)+O(\epsilon+|\varphi|)\big].
\end{equation*}
Here $\mathcal F(1,1)$ is evaluated on the support with the same $s_1$ and $s_2$. The first factor is the Poisson kernel. Its integral over a period is one, and near $\varphi=0$ it is bounded by a constant times $\epsilon/(\epsilon^2+\varphi^2)$. For a smooth test function supported in this neighborhood, the contribution of the correction is therefore of order $\epsilon\log(1/\epsilon)$, which proves the statement. We do not consider the points where different components of the support intersect. On the support one has
\begin{equation*}
\G(s_1^{\pm1}s_2^{\pm1})=\G(s_1s_4)\G(s_1s_2)\G(s_3s_4)\G(s_3s_2),
\end{equation*}
in agreement with (\ref{eq:delta}).

Thus the delta function is produced by the single contributing orbit. Its width is of order $\epsilon$, its profile comes from the motion of the root (\ref{eq:rroot}), and its coefficient comes from the points where the integrand on the locus has a double pole. In the integral these are the points where the poles at $z=t_1$ and $z=1/t_3$, or $z=t_2$ and $z=1/t_4$, pinch the unit circle.

\section{Concluding remarks}\label{sec:concl}

We have proved the identity (\ref{eq:CKW}) for the fibering operators of Seiberg-dual $USp(2N_c)$ theories. The two dual superpotentials agree at the Bethe roots up to a quadratic polynomial in the chemical potentials. The derivatives of this relation with respect to the chemical potentials determine the Bethe roots, and its derivative with respect to the modulus gives the identity for the fibering operators. All $N_f-2$ non-trivial orbits enter at once, so one identity gives the matching for every pair of dual ranks. The single-valued form of the same statement is Bloch's relation for the elliptic dilogarithm, which provides a second proof.

For the $SU(2)$ gauge theory with six fundamental chiral multiplets, we found the single non-trivial Weyl orbit in closed form. The elliptic beta integral is then given by $ab$ shifted integrand values associated with this orbit, with one value when $p=q$. We proved the resulting identity (\ref{eq:claim}) using the properties of theta and elliptic gamma functions, without using the integral. In the lattice model the Bethe root is the value of the central spin which is fixed by the outer spins. It solves the affine-linear Q4 equation, and the gauge fugacity and the flavor spins enter this equation on the same footing. In the limit of chiral symmetry breaking the non-trivial orbit disappears for generic fugacities, and near the support of the index it produces the delta functions with their coefficients.

There are several potential directions to extend our work. The elliptic beta integral has many generalizations to root systems of higher rank, see \cite{Rosengren:2017rs} for a survey, and to the integrals describing Seiberg dualities \cite{Spiridonov:2009za,Rains:2005lkc}. For orthogonal gauge groups on the lens space such identities were derived recently by Kels and Yamazaki \cite{Kels:2026so}. It would be interesting to study the Bethe Ansatz equations of the corresponding gauge theories. The indices of the $SU(N)$ and $USp(2N)$ theories with chiral symmetry breaking also vanish for generic fugacities \cite{Spiridonov:2014cxa}. Do the contributing vacua disappear in higher rank, or do their contributions cancel?

The index of the $SU(2)$ theory with $N_f=4$ has a symmetry under the Weyl group of $E_7$ \cite{Rains:2005lkc,Spiridonov:2009za}. It would be interesting to find how this symmetry acts on the two non-trivial Bethe orbits and on their contributions to the index.

It would be interesting to extend the formula (\ref{eq:claim}) to generic $p$ and $q$. The number of terms grows with $a$ and $b$, and we do not know whether the formula has a reasonable limit. It is also not clear whether the sum over $ab$ terms leads to new relations of the type (\ref{eq:Jrel}). Pa\c{s}ol and Zudilin studied more general products, which are related to elliptic polylogarithms of higher weight \cite{Pasol:2017pob}. It is natural to ask whether such functions appear at the Bethe root.

In our example the contribution of a continuous family of solutions was found as a limit of one isolated root, whose position depends on the direction of the limit. In \cite{Cheng:2026ebv} the Schur limit of the index of the $\mathcal N=4$ theory with gauge group $SU(2)$, where the solutions are also not isolated, was obtained as a limit of the sum over isolated vacua. Continuous families appear in theories of higher rank as well \cite{ArabiArdehali:2019orz,Benini:2021ano}, and it would be interesting to know whether they can be treated in the same way. For Laufer's theory at equal nomes it was found in \cite{Eghrari:2026bc} that, on the usual sheet of the index, there are no isolated solutions but only a continuous family. See also \cite{Cabo-Bizet:2024kfe} for a residue treatment in $\mathcal N=4$ theories and \cite{Fazzi:2026fao} for a general proposal.

There are many solutions to the star-triangle relation which come from supersymmetric dualities in three and two dimensions \cite{Gahramanov:2015cva,Gahramanov:2016ilb,Eren:2019ibl,Bozkurt:2020gyy,Mullahasanoglu:2024stv,Bulbul:2025ryz}. For $h\to0$ the leg function (\ref{eq:leg}) becomes trigonometric, and Q4 degenerates to Q3. A different limit, in which only the nome $p$ tends to zero, relates the indices of s-confining theories, including the $SU(2)$ theory considered here, to half-indices of three-dimensional theories \cite{Dogan:2026hi}. It would be interesting to find the analogues of the formula (\ref{eq:strBA}) for these solutions and limits, and to understand the gauge theory meaning of the free vertex $u$ of the cube, which generates the B\"acklund transformations.

\begin{acknowledgments}
This project grew out of the Thursday seminars of the Istanbul Integrability and Stringy Topics Initiative (istringy.org), and we are very grateful to all the participants of the seminars. I.~Gahramanov thanks Wadim Zudilin for sharing his paper, slides and notes on the elliptic gamma function and the elliptic dilogarithm.

For R. Yumu\c{s}ak, the work was made possible with the support of a scholarship from the German Academic Exchange Service (DAAD) and the Turkish Education Foundation (TEV). \.{I}. K{\i}l{\i}\c{c} and R. Yumu\c{s}ak also gratefully acknowledge the support of the Community Volunteers Foundation (TOG) through the Bezmen Science Scholarship.

The drafting of this paper and the computational checks were carried out with the assistance of Claude (Anthropic) and ChatGPT (OpenAI). We thank Anthropic and OpenAI for access to their models through the Claude Team plan for scientists and the ChatGPT for Academic Researchers program.
\end{acknowledgments}

\appendix

\section{Partial Weyl reflection}\label{app:anti}

We prove (\ref{eq:anti}). By (\ref{eq:G1}) and (\ref{eq:th2}),
\begin{equation}
\frac{\Z(zp)}{\Z(z)}=\frac{1}{z^{4}p}\;\frac{\theta(z^{-2}p^{-2};q)}{\theta(z^{-2};q)}\;\prod_{r=1}^6\frac{\theta(t_rz;q)}{\theta(t_r/(zp);q)} .
\end{equation}
Iterating this relation $l>0$ times starting from $z=\zeta_0p^{-l/2}$ we obtain
\begin{multline}\label{eq:iter}
\frac{\Z(\zeta_0p^{l/2})}{\Z(\zeta_0p^{-l/2})}=\zeta_0^{-4l}p^{\,l}\;
\frac{\theta(\zeta_0^{-2}p^{-l};q)}{\theta(\zeta_0^{-2}p^{\,l};q)}\\
\times\prod_{r=1}^6\prod_{i=0}^{l-1}\frac{\theta(t_r\zeta_0p^{\,c_i};q)}{\theta(t_r\zeta_0^{-1}p^{\,c_i};q)},\qquad c_i=i-\tfrac l2 .
\end{multline}
For $\zeta_0^2=q^{\,j}$ the arguments in the numerators and denominators of the double product differ by $q^{\,j}$. By (\ref{eq:th2}) and the balancing condition the double product is $(pq)^{2jl}$. The ratio of theta functions in the first line is $-p^{-l}p^{-2jl}$, and the prefactor is $q^{-2jl}p^{\,l}$. The product of the three contributions is $-1$. For $l<0$ one exchanges the two sides. If $a$ divides $j$ or $b$ divides $l$, the factor $\theta(z^2;p)\theta(z^{-2};q)$ vanishes at both points, and (\ref{eq:anti}) holds trivially.

\section{Proof for general coprime \texorpdfstring{$a$}{a} and \texorpdfstring{$b$}{b}}\label{app:general}

Put $T=h^{ab}=p^b=q^a$ and $K=\frac12(a-1)(b-1)$, so that $n=ab-2K$, and let $\Psi$ be the ratio of the right-hand side and the left-hand side of (\ref{eq:claim}). By (\ref{eq:H}) the right-hand side is $(p;p)_\infty(q;q)_\infty\Z_{\rm tot}(\zh)/H(\zh)$.

\para{Single-valuedness} We first show that $\Psi$ is a single-valued meromorphic function of the fugacities. For a free variable $z$ the definition (\ref{eq:Ztot}) and (\ref{eq:shift}) give
\begin{equation*}
\Z_{\rm tot}(hz)-\Z_{\rm tot}(z)=(1-Q(z))\Z(z).
\end{equation*}
Thus $\Z_{\rm tot}(h\zh)=\Z_{\rm tot}(\zh)$ at a solution of $Q(\zh)=1$, and $H$ is elliptic. Moreover, $\Z_{\rm tot}(\zh)$ is invariant under $\zh\to1/\zh$, which reverses the order of the shifts modulo $ab$, and $H(1/\zh)=H(\zh)$ since $H(1/z)=H(z)/Q(z)^2$. Hence, away from the points where the two solutions coincide, both choices of $\zh$ in (\ref{eq:root}) give the same local meromorphic function.

We now restrict to the open set where the right-hand side of (\ref{eq:root}) defines a holomorphic map to $\mathbb P^1$, allowing the value $\infty$. After common factors are removed, the complement of this set has codimension at least two. The function $\wp$ defines a double cover of $\mathbb P^1$ by the torus $\mathbb C^\times/h^{\mathbb Z}$. Locally on the cover we can choose a representative $\zh$ in $\mathbb C^\times$, and all products and quotients are meromorphic there. Near a half-period, in a local coordinate $v$ centered at it, the two choices are exchanged by $v\to-v$. An even meromorphic function of $v$ is a meromorphic function of $v^2$, so the invariant expression is meromorphic in $\wp(\uh)$ also at these points. This holds also at the fugacities where a zero and a pole of $Q$ cancel, if $\zh$ is understood as the limit of the generic solution. The extension to the remaining set of codimension two follows from Hartogs' theorem. It is therefore enough to look for poles of $\Psi$ at generic points of divisors.

We need one more property of the elliptic gamma function,
\begin{equation}\label{eq:Lambda}
\G(Ty)=\Lambda(y)\,\G(y),\qquad \Lambda(y)=c\,(-y)^{-K}\theta(y;h),
\end{equation}
where $c$ depends only on $h$, $a$ and $b$. Indeed, $\G(p^by)/\G(y)=\prod_{i=0}^{b-1}\theta(yp^i;q)$. Write $p^i=h^{r_i}q^{k_i}$ with $0\le r_i<b$. Since $a$ and $b$ are coprime, $r_i$ takes every value once and $\sum_ik_i=K$, and (\ref{eq:Lambda}) follows from (\ref{eq:th2}) and $\prod_{r=0}^{b-1}\theta(yh^r;h^b)=\theta(y;h)$.

\para{Step 1: periodicity} Under $t_1\to Tt_1$, $t_2\to t_2/T$ the orbit of $\zh$ and $H$ do not change. By (\ref{eq:Lambda}) every term $\Z(z)$, $z=\zh h^{-m}$, is multiplied by
\begin{equation}
\Big(\frac{t_1}{t_2}\Big)^{-2K}t_2^{-2ab}\,h^{ab(ab+1)-2abK}\;\frac{\theta(t_1z^{\pm1};h)}{\theta(t_2z^{\pm1};h)} .
\end{equation}
This is an elliptic function of $z$, so the factor is the same for all $m$, and it is given by (\ref{eq:root0}). The product $\prod_{i<j}\G(t_it_j)$ is multiplied by
\begin{multline}
\Big(\frac{t_1}{t_2}\Big)^{-4K}t_1^{ab}\,t_2^{-3ab}\,h^{2ab(ab+1)-4abK-ab(a+b)}\\
\times\prod_{j=3}^6\frac{\theta(t_1t_j;h)}{\theta(t_2t_j;h)} .
\end{multline}
The two factors coincide because $n=ab-2K$.

\para{Step 2a: collisions with the Weyl-fixed points} As in Section~\ref{sec:proof}, the gamma functions can produce poles only on the divisors $t_it_j=h^N$. The factor $\theta(\zh^2;h)^{-2}$ is singular when $\zh$ approaches a Weyl-fixed point $f$, $f^2=h^k$ with $k\in\{0,1\}$. Let $\Sigma(\delta)=\sum_{m=1}^{ab}\Z(f\delta h^{-m})$ for a free variable $\delta$. The Weyl symmetry and (\ref{eq:shift}) give
\begin{equation}
\Sigma(\delta)-\Sigma(1/\delta)=\big(Q(f\delta)-1\big)\sum_{j=0}^{ab-k}\Z(f\delta h^j),
\end{equation}
hence $2\Sigma'(1)=H(f)\sum_j\Z(fh^j)$. By (\ref{eq:fact}), $H(f)$ contains $\theta(f\zh^{\pm1};h)$, which vanishes to second order as $\zh\to f$. Since also $\Sigma(1)=0$ by Section~\ref{sec:fixed}, $\Sigma(\zh/f)$ vanishes to second order and cancels the double pole.

\para{Step 2b: products of two fugacities} Let $t_1t_2=h^N(1+\alpha)$ with $\alpha\to0$. By Step 1 we may take $1\le N\le ab$. As for $p=q$, we choose $\zh\to1/t_1$, where $M$ has a finite limit $M_0$, and $M_0\ne0$ at a generic point. Indeed, (\ref{eq:M}) with $i=3$ gives a finite limit, and with $i=1$ forces the limiting orbit to contain $1/t_1$. With this orbit, (\ref{eq:M}) with $i=3$ is nonzero for generic values of the other fugacities. For $i=1,2$ we have
\begin{equation*}
\theta(t_i\zh^{\pm1};h)
=M t_i^n\theta(t_1t_2;h)\,{\textstyle\prod_{j=3}^6}\theta(t_it_j;h).
\end{equation*}
Only $\theta(t_1t_2;h)$ vanishes on the right, with a simple zero. Since the factors $\theta(t_1/\zh;h)$ and $\theta(t_2\zh;h)$ are nonzero, both $\theta(t_1\zh;h)$ and $\theta(t_2/\zh;h)$ vanish to first order in $\alpha$.

Let $r(m)$ be the number of solutions of $aj+bk=m$ in integers $j,k\ge0$. In particular, $r(m)=0$ for $m<0$. By (\ref{eq:Gdef}), $\G(y)$ has a pole of order $r(m)$ at $y=h^{-m}$ and a zero of order $r(m-a-b)$ at $y=h^m$. Counting the orders in the $m$-th term of $\Psi$, we find that it behaves as $\alpha^{e_m}$ with
\begin{equation}
e_m=1-r(m)+r(N+m-a-b)-r(N-a-b) \label{eq:em}
\end{equation}
for $m=1,\dots,ab$. To show that $e_m\ge0$ we use the following properties of $r$:
\begin{itemize}
\item[(i)] $r(m+m')\ge r(m)$ if $r(m')\ge1$;
\item[(ii)] $r(m+m')\ge r(m)-1$ for $m'\ge0$;
\item[(iii)] $r(m+ab)=r(m)+1$ for $m>-a-b$;
\item[(iv)] $r(ab-a-b)=0$, and $r(m)\ge1$ for $m>ab-a-b$;
\item[(v)] $r(m)\le1$ for $m<ab$, and $r(ab)=2$.
\end{itemize}
Property (i) holds because the sum of a solution for $m$ and a solution for $m'$ is a solution for $m+m'$, and different solutions for $m$ give different sums. Property (iv) is a classical result of Sylvester.

The other properties follow from a formula for $r(m)$. For $m\ge0$ let $j_0$ be the smallest non-negative integer such that $m-aj_0$ is divisible by $b$. The solutions then have $j=j_0,\ j_0+b,\ j_0+2b$ and so on, as long as $k$ is not negative. Counting them, we obtain
\begin{equation}
r(m)=\Big\lfloor\frac{m-aj_0}{ab}\Big\rfloor+1,\qquad 0\le aj_0<ab. \label{eq:rcount}
\end{equation}
If we add $ab$ to $m$, then $j_0$ does not change and the right-hand side grows by one. This is property (iii) for $m\ge0$. The bound on $aj_0$ gives
\begin{equation}
\Big\lfloor\frac{m}{ab}\Big\rfloor\le r(m)\le\Big\lfloor\frac{m}{ab}\Big\rfloor+1. \label{eq:rbound}
\end{equation}
Property (ii) follows from the upper bound for $m$ and the lower bound for $m+m'$. Property (v) follows from the upper bound and from (iii) at $m=0$. For negative $m$ we have $r(m)=0$, so (ii) is trivial, and (iii) follows from (iv) and (v).

We can now show that $e_m\ge0$. For $m<ab$ there are two cases by (v). If $r(m)=0$, we use (ii),
\begin{equation*}
r(N+m-a-b)\ge r(N-a-b)-1.
\end{equation*}
If $r(m)=1$, we use (i),
\begin{equation*}
r(N+m-a-b)\ge r(N-a-b).
\end{equation*}
In both cases (\ref{eq:em}) gives $e_m\ge0$. For $m=ab$ we have $r(m)=2$, and (iii) gives $e_m=0$. Thus $\Psi$ has no poles.

\para{Step 3: normalization} Take $N=ab$, i.e. $t_1t_2=T$. By (iv) and (v), $e_m\ge1$ for $m<ab$, so only the term $\Z(\zh h^{-ab})=\Z(\zh)$ survives. In the limit $\zh\to1/t_1$ the factor $\G(t_2/\zh)$ cancels $\G(t_1t_2)$, and (\ref{eq:G4}) gives
\begin{multline}
\Psi=\frac{M_0}{t_1^{\,n}}\;\frac{\theta(t_1^{-2};p)\,\theta(t_1^{2};q)}{\theta(t_1^{-2};h)^2}\;\theta(t_2/t_1;h)\,\G(t_1^2)\,\G(t_2/t_1)\\
\times\frac{\prod_{j\ge3}\theta(t_j/t_1;h)\,\G(t_j/t_1)}{\prod_{j\ge3}\G(t_2t_j)\prod_{3\le i<j}\G(t_it_j)} .
\end{multline}
Since $t_2=T/t_1$ and $t_3t_4t_5t_6=pq/T$, one has
\begin{gather}
\G(t_2t_j)=\Lambda(t_j/t_1)\,\G(t_j/t_1),\nonumber\\
{\textstyle\prod_{3\le i<j}\G(t_it_j)=\prod_{j=4}^6\Lambda(t_3t_j)^{-1}},\\
\G(t_1^2)\,\G(t_2/t_1)=\frac{\Lambda(t_1^{-2})}{\theta(t_1^2;p)\,\theta(t_1^{-2};q)} .\nonumber
\end{gather}
All elliptic gamma functions cancel. Substituting $\Lambda$ and $M_0$, we find that the theta functions cancel as well, and
\begin{equation}
\Psi\big|_{t_1t_2=T}=(t_1t_3)^{ab-n-2K}=1 .
\end{equation}
As for $p=q$, $\Psi$ is a holomorphic function on a compact complex torus, and therefore $\Psi=1$. This proves (\ref{eq:claim}).

\section{Q4 in the affine-linear form}\label{app:Q4map}

For the variables $U_i=\wp(u_i)$, the equation (\ref{eq:AS}) is equivalent for generic data to \cite{Adler:2004as}
\begin{multline}\label{eq:Q4}
\mathsf A\big[(U_0-\mathsf b)(U_3-\mathsf b)-\kappa_{\mathsf b}\big]\big[(U_1-\mathsf b)(U_2-\mathsf b)-\kappa_{\mathsf b}\big]\\
+\mathsf B\big[(U_0-\mathsf a)(U_1-\mathsf a)-\kappa_{\mathsf a}\big]\big[(U_3-\mathsf a)(U_2-\mathsf a)-\kappa_{\mathsf a}\big]\\
=\mathsf A\mathsf B\mathsf C(\mathsf a-\mathsf b),
\end{multline}
where
\begin{gather}
(\mathsf a,\mathsf A)=(\wp(\alpha),\wp'(\alpha)),\qquad (\mathsf b,\mathsf B)=(\wp(\beta),\wp'(\beta)),\nonumber\\
(\mathsf c,\mathsf C)=(\wp(\beta-\alpha),\wp'(\beta-\alpha)),\\
\kappa_{\mathsf a}=(\mathsf b-\mathsf a)(\mathsf c-\mathsf a),\qquad \kappa_{\mathsf b}=(\mathsf a-\mathsf b)(\mathsf c-\mathsf b).\nonumber
\end{gather}
With the identification (\ref{eq:Q4id}), this linear equation for $U_0$ gives $\wp(\uh)$ as a rational function of the Weierstrass functions of the spins and of the spectral parameters.

\section{The relation for the function \texorpdfstring{$J$}{J}}\label{app:J}

We show that (\ref{eq:Jrel}) is equivalent to $|\Psi_{N_f}|=1$, i.e. to the modulus of (\ref{eq:CKW}). Write $\gamma_i=\log|y_i|/\log|h|$ and $g_l=\log|\zh_l|/\log|h|$, with $\sum_i\gamma_i=0$. We express $\log|\vartheta|$ in (\ref{eq:CKW}) through $J$ by (\ref{eq:Jdef}). The difference of the two sides then contains, besides $J$, terms with $\log|\theta|$ and the cubic polynomials in the second line of (\ref{eq:Jdef}). For the first we use the modulus of (\ref{eq:mu}), multiplied by $\gamma_i$ and summed over $i$, and the modulus of the Bethe Ansatz equation,
\begin{gather}
\sum_{i<j}(\gamma_i+\gamma_j)\log|\theta(y_iy_j;h)|=\log|h|\sum_i\gamma_i^2\nonumber\\
\qquad\qquad+\sum_{i,l}\gamma_i\log|\theta(y_i\zh_l^{\pm1};h)|,\\
\sum_i\log\Big|\frac{\theta(y_i\zh_l;h)}{\theta(y_i/\zh_l;h)}\Big|=2N_f\,g_l\log|h| .
\end{gather}
The terms with $\log|\theta|$ add up to the expression $\log|h|\,\big[\sum_i\gamma_i^2-2N_f\sum_lg_l^2\big]$.
The cubic and linear terms of the polynomials cancel because $\sum_i\gamma_i=0$, and the quadratic terms give the same expression with the opposite sign. Only the terms with $J$ remain, which gives (\ref{eq:Jrel}).

\bibliography{refs}

@article{Dolan:2008qi,
    author = "Dolan, F. A. and Osborn, H.",
    title = "{Applications of the Superconformal Index for Protected Operators and q-Hypergeometric Identities to N=1 Dual Theories}",
    eprint = "0801.4947",
    archivePrefix = "arXiv",
    primaryClass = "hep-th",
    reportNumber = "DAMTP-08-07, DIAS-STP-08-02, SHEP-08-06",
    doi = "10.1016/j.nuclphysb.2009.01.028",
    journal = "Nucl. Phys. B",
    volume = "818",
    pages = "137--178",
    year = "2009"
}

@article{Spiridonov:2009za,
    author = "Spiridonov, V. P. and Vartanov, G. S.",
    title = "{Elliptic Hypergeometry of Supersymmetric Dualities}",
    eprint = "0910.5944",
    archivePrefix = "arXiv",
    primaryClass = "hep-th",
    reportNumber = "AEI-2009-106",
    doi = "10.1007/s00220-011-1218-9",
    journal = "Commun. Math. Phys.",
    volume = "304",
    pages = "797--874",
    year = "2011"
}

@article{Bazhanov:2010kz,
    author = "Bazhanov, Vladimir V. and Sergeev, Sergey M.",
    title = "{A Master solution of the quantum Yang-Baxter equation and classical discrete integrable equations}",
    eprint = "1006.0651",
    archivePrefix = "arXiv",
    primaryClass = "math-ph",
    doi = "10.4310/ATMP.2012.v16.n1.a3",
    journal = "Adv. Theor. Math. Phys.",
    volume = "16",
    number = "1",
    pages = "65--95",
    year = "2012"
}

@article{Spiridonov:2010em,
    author = "Spiridonov, V. P.",
    title = "{Elliptic beta integrals and solvable models of statistical mechanics}",
    eprint = "1011.3798",
    archivePrefix = "arXiv",
    primaryClass = "hep-th",
    journal = "Contemp. Math.",
    volume = "563",
    pages = "181--211",
    year = "2012"
}

@article{Gahramanov:2013xsa,
    author = "Gahramanov, Ilmar and Vartanov, Grigory",
    title = "{Extended global symmetries for 4D $N$ = 1 SQCD theories}",
    eprint = "1303.1443",
    archivePrefix = "arXiv",
    primaryClass = "hep-th",
    reportNumber = "HU-EP-13-11, DESY-13-041",
    doi = "10.1088/1751-8113/46/28/285403",
    journal = "J. Phys. A",
    volume = "46",
    pages = "285403",
    year = "2013"
}

@inproceedings{Gahramanov:2013gpo,
    author = "Gahramanov, Ilmar B. and Vartanov, Grigory S.",
    title = "{Superconformal Indices and Partition Functions for Supersymmetric Field Theories}",
    booktitle = "{17th International Congress on Mathematical Physics}",
    eprint = "1310.8507",
    archivePrefix = "arXiv",
    primaryClass = "hep-th",
    reportNumber = "DESY-12-184, HU-EP-36",
    doi = "10.1142/9789814449243_0076",
    month = "10",
    year = "2013"
}

@article{Spiridonov:2014cxa,
    author = "Spiridonov, V. P. and Vartanov, G. S.",
    title = "{Vanishing superconformal indices and the chiral symmetry breaking}",
    eprint = "1402.2312",
    archivePrefix = "arXiv",
    primaryClass = "hep-th",
    doi = "10.1007/JHEP06(2014)062",
    journal = "JHEP",
    number = "2014",
    volume = "06",
    pages = "062",
    year = "2014"
}

@article{Gahramanov:2015cva,
    author = "Gahramanov, I. and Spiridonov, V. P.",
    title = "{The star-triangle relation and 3d superconformal indices}",
    eprint = "1505.00765",
    archivePrefix = "arXiv",
    primaryClass = "hep-th",
    reportNumber = "HU-EP-15-24",
    doi = "10.1007/JHEP08(2015)040",
    journal = "JHEP",
    number = "2015",
    volume = "08",
    pages = "040",
    year = "2015"
}

@article{Gahramanov:2015tta,
    author = "Gahramanov, Ilmar",
    title = "{Mathematical structures behind supersymmetric dualities}",
    eprint = "1505.05656",
    archivePrefix = "arXiv",
    primaryClass = "math-ph",
    reportNumber = "HU-EP-15-14",
    doi = "10.5817/AM2015-5-273",
    journal = "Archivum Math.",
    volume = "51",
    number = "5",
    pages = "273--286",
    year = "2015"
}

@article{Gahramanov:2016ilb,
    author = "Gahramanov, Ilmar and Kels, Andrew P.",
    title = "{The star-triangle relation, lens partition function, and hypergeometric sum/integrals}",
    eprint = "1610.09229",
    archivePrefix = "arXiv",
    primaryClass = "math-ph",
    doi = "10.1007/JHEP02(2017)040",
    journal = "JHEP",
    number = "2017",
    volume = "02",
    pages = "040",
    year = "2017"
}

@article{Closset:2017bse,
    author = "Closset, Cyril and Kim, Heeyeon and Willett, Brian",
    title = "{$ \mathcal{N} $ = 1 supersymmetric indices and the four-dimensional A-model}",
    eprint = "1707.05774",
    archivePrefix = "arXiv",
    primaryClass = "hep-th",
    reportNumber = "CERN-TH-2017-180",
    doi = "10.1007/JHEP08(2017)090",
    journal = "JHEP",
    number = "2017",
    volume = "08",
    pages = "090",
    year = "2017"
}

@article{Kels:2017vbc,
    author = "Kels, Andrew P. and Yamazaki, Masahito",
    title = "{Lens elliptic gamma function solution of the Yang-Baxter equation at roots of unity}",
    eprint = "1709.07148",
    archivePrefix = "arXiv",
    primaryClass = "math-ph",
    reportNumber = "IPMU17-0127",
    doi = "10.1088/1742-5468/aaa8fd",
    journal = "J. Stat. Mech.",
    volume = "1802",
    number = "2",
    pages = "023108",
    year = "2018"
}

@article{Gahramanov:2017ysd,
    author = "Gahramanov, Ilmar and Jafarzade, Shahriyar",
    title = "{Integrable lattice spin models from supersymmetric dualities}",
    eprint = "1712.09651",
    archivePrefix = "arXiv",
    primaryClass = "math-ph",
    doi = "10.1134/S1547477118060079",
    journal = "Phys. Part. Nucl. Lett.",
    volume = "15",
    number = "6",
    pages = "650--667",
    year = "2018"
}

@article{Yamazaki:2018xbx,
    author = "Yamazaki, Masahito",
    title = "{Integrability As Duality: The Gauge/YBE Correspondence}",
    eprint = "1808.04374",
    archivePrefix = "arXiv",
    primaryClass = "hep-th",
    reportNumber = "IPMU-18-0134",
    doi = "10.1016/j.physrep.2020.01.006",
    journal = "Phys. Rept.",
    volume = "859",
    pages = "1--20",
    year = "2020"
}

@article{Benini:2018mlo,
    author = "Benini, Francesco and Milan, Elisa",
    title = "{A Bethe Ansatz type formula for the superconformal index}",
    eprint = "1811.04107",
    archivePrefix = "arXiv",
    primaryClass = "hep-th",
    reportNumber = "SISSA 46/2018/FISI",
    doi = "10.1007/s00220-019-03679-y",
    journal = "Commun. Math. Phys.",
    volume = "376",
    number = "2",
    pages = "1413--1440",
    year = "2020"
}

@article{Benini:2018ywd,
    author = "Benini, Francesco and Milan, Elisa",
    title = "{Black Holes in 4D $\mathcal{N}$=4 Super-Yang-Mills Field Theory}",
    eprint = "1812.09613",
    archivePrefix = "arXiv",
    primaryClass = "hep-th",
    reportNumber = "SISSA 56/2018/FISI",
    doi = "10.1103/PhysRevX.10.021037",
    journal = "Phys. Rev. X",
    volume = "10",
    number = "2",
    pages = "021037",
    year = "2020"
}

@article{ArabiArdehali:2019orz,
    author = "Arabi Ardehali, Arash and Hong, Junho and Liu, James T.",
    title = "{Asymptotic growth of the 4d $ \mathcal{N} $ = 4 index and partially deconfined phases}",
    eprint = "1912.04169",
    archivePrefix = "arXiv",
    primaryClass = "hep-th",
    reportNumber = "LCTP 19-32",
    doi = "10.1007/JHEP07(2020)073",
    journal = "JHEP",
    number = "2020",
    volume = "07",
    pages = "073",
    year = "2020"
}

@article{Eren:2019ibl,
    author = "Eren, Ege and Gahramanov, Ilmar and Jafarzade, Shahriyar and Mogol, Gonenc",
    title = "{Gamma function solutions to the star-triangle equation}",
    eprint = "1912.12271",
    archivePrefix = "arXiv",
    primaryClass = "math-ph",
    doi = "10.1016/j.nuclphysb.2020.115283",
    journal = "Nucl. Phys. B",
    volume = "963",
    pages = "115283",
    year = "2021"
}

@article{Bozkurt:2020gyy,
    author = "Bozkurt, Deniz N. and Gahramanov, Ilmar and Mullahasanoglu, Mustafa",
    title = "{Lens partition function, pentagon identity, and star-triangle relation}",
    eprint = "2009.14198",
    archivePrefix = "arXiv",
    primaryClass = "hep-th",
    doi = "10.1103/PhysRevD.103.126013",
    journal = "Phys. Rev. D",
    volume = "103",
    number = "12",
    pages = "126013",
    year = "2021"
}

@article{Benini:2021ano,
    author = "Benini, Francesco and Rizi, Giovanni",
    title = "{Superconformal index of low-rank gauge theories via the Bethe Ansatz}",
    eprint = "2102.03638",
    archivePrefix = "arXiv",
    primaryClass = "hep-th",
    reportNumber = "SISSA 07/2021/FISI",
    doi = "10.1007/JHEP05(2021)061",
    journal = "JHEP",
    number = "2021",
    volume = "05",
    pages = "061",
    year = "2021"
}

@article{Catak:2021coz,
    author = "Catak, Erdal and Gahramanov, Ilmar and Mullahasanoglu, Mustafa",
    title = "{Hyperbolic and trigonometric hypergeometric solutions to the star-star equation}",
    eprint = "2107.06880",
    archivePrefix = "arXiv",
    primaryClass = "hep-th",
    doi = "10.1140/epjc/s10052-022-10661-x",
    journal = "Eur. Phys. J. C",
    volume = "82",
    number = "9",
    pages = "789",
    year = "2022"
}

@article{Gahramanov:2022qge,
    author = "Gahramanov, Ilmar",
    title = "{Integrability from supersymmetric duality: a short review}",
    eprint = "2201.00351",
    archivePrefix = "arXiv",
    primaryClass = "hep-th",
    doi = "10.1007/s13324-026-01224-4",
    journal = "Anal. Math. Phys.",
    volume = "16",
    number = "4",
    pages = "98",
    year = "2026"
}

@misc{Gahramanov:2023lwk,
    author = "Gahramanov, Ilmar",
    title = "{Comments on flavor symmetry breaking and three-dimensional superconformal index}",
    eprint = "2303.00482",
    archivePrefix = "arXiv",
    primaryClass = "hep-th",
    month = "3",
    year = "2023"
}

@article{Cabo-Bizet:2024kfe,
    author = "Cabo-Bizet, Alejandro and Li, Wei",
    title = "{Generalized Bethe expansions of superconformal indices}",
    eprint = "2411.12018",
    archivePrefix = "arXiv",
    primaryClass = "hep-th",
    doi = "10.1007/JHEP07(2025)206",
    journal = "JHEP",
    number = "2025",
    volume = "07",
    pages = "206",
    year = "2025"
}

@article{Mullahasanoglu:2024stv,
    author = "Mullahasanoglu, Mustafa and Yetkin, Ali Mert T. and Yumusak, Reyhan",
    title = "{Ordinary limits of the hyperbolic hypergeometric integral identities}",
    eprint = "2412.21108",
    archivePrefix = "arXiv",
    primaryClass = "hep-th",
    doi = "10.1088/1742-6596/3152/1/012030",
    journal = "J. Phys. Conf. Ser.",
    volume = "3152",
    number = "1",
    pages = "012030",
    year = "2025"
}

@article{Amariti:2025vjd,
    author = "Amariti, Antonio and Glorioso, Pietro",
    title = "{Exact results on the Bethe Ansatz evaluation of the SCI}",
    eprint = "2506.15296",
    archivePrefix = "arXiv",
    primaryClass = "hep-th",
    doi = "10.1016/j.nuclphysb.2025.117215",
    journal = "Nucl. Phys. B",
    volume = "1022",
    pages = "117215",
    year = "2026"
}

@misc{Bulbul:2025ryz,
    author = {B{\"u}lb{\"u}l, Ya{\u{g}}mur and Gahramanov, Ilmar and Yetkin, Ali Mert and Yumu{\c{s}}ak, Reyhan},
    title = "{Lens Hyperbolic Modular Double}",
    eprint = "2511.06400",
    archivePrefix = "arXiv",
    primaryClass = "hep-th",
    month = "11",
    year = "2025"
}

@article{vanLeuven:2025gwr,
    author = "van Leuven, Sam and Mathieson, Kayleigh and Roy, Pratik",
    title = "{Residue sums for superconformal indices}",
    eprint = "2511.10732",
    archivePrefix = "arXiv",
    primaryClass = "hep-th",
    doi = "10.1007/JHEP05(2026)204",
    journal = "JHEP",
    number = "2026",
    volume = "05",
    pages = "204",
    year = "2026"
}

@misc{Li:2026bch,
    author = "Li, Yutong and Pan, Yiwen",
    title = "{Lagrangian Schur index and Bethe ansatz type formula}",
    eprint = "2608.15878",
    archivePrefix = "arXiv",
    primaryClass = "hep-th",
    month = "8",
    year = "2026"
}

@misc{Fazzi:2026fao,
    author = "Fazzi, Marco and Krawczyk, Kuba",
    title = "{The $\mathcal{N}=4$ Bethe Ansatz beyond $\mathrm{SU}(N)$}",
    eprint = "2608.18209",
    archivePrefix = "arXiv",
    primaryClass = "hep-th",
    month = "8",
    year = "2026"
}

@misc{Eghrari:2026hhq,
    author = "Eghrari, Ali and Fazzi, Marco and Krawczyk, Kuba",
    title = "{A polynomial method for solving the Bethe Ansatz equations}",
    eprint = "2612.11902",
    archivePrefix = "arXiv",
    primaryClass = "hep-th",
    month = "12",
    year = "2026"
}

@misc{DeMarco:2026wud,
    author = "De Marco, Mario and Graffeo, Michele and Zanetti, Andrea",
    title = "{Integrable Systems, the Geometry of Bethe Equations, and the Superconformal Index}",
    eprint = "2612.14135",
    archivePrefix = "arXiv",
    primaryClass = "hep-th",
    month = "12",
    year = "2026"
}

@article{Romelsberger:2005eg,
    author = "Romelsberger, Christian",
    title = "{Counting chiral primaries in N = 1, d=4 superconformal field theories}",
    eprint = "hep-th/0510060",
    archivePrefix = "arXiv",
    doi = "10.1016/j.nuclphysb.2006.03.037",
    journal = "Nucl. Phys. B",
    volume = "747",
    pages = "329--353",
    year = "2006"
}

@article{Kinney:2005ej,
    author = "Kinney, Justin and Maldacena, Juan Martin and Minwalla, Shiraz and Raju, Suvrat",
    title = "{An Index for 4 dimensional super conformal theories}",
    eprint = "hep-th/0510251",
    archivePrefix = "arXiv",
    doi = "10.1007/s00220-007-0258-7",
    journal = "Commun. Math. Phys.",
    volume = "275",
    pages = "209--254",
    year = "2007"
}

@article{Seiberg:1994bz,
    author = "Seiberg, Nathan",
    title = "{Exact results on the space of vacua of four-dimensional SUSY gauge theories}",
    eprint = "hep-th/9402044",
    archivePrefix = "arXiv",
    reportNumber = "RU-94-18",
    doi = "10.1103/PhysRevD.49.6857",
    journal = "Phys. Rev. D",
    volume = "49",
    pages = "6857--6863",
    year = "1994"
}

@article{Seiberg:1994pq,
    author = "Seiberg, N.",
    title = "{Electric-magnetic duality in supersymmetric non-Abelian gauge theories}",
    eprint = "hep-th/9411149",
    archivePrefix = "arXiv",
    reportNumber = "RU-94-82, IASSNS-HEP-94-98",
    doi = "10.1016/0550-3213(94)00023-8",
    journal = "Nucl. Phys. B",
    volume = "435",
    pages = "129--146",
    year = "1995"
}

@article{Rains:2005lkc,
    author = "Rains, Eric M.",
    title = "{Transformations of elliptic hypergeometric integrals}",
    eprint = "math/0309252",
    archivePrefix = "arXiv",
    doi = "10.4007/annals.2010.171.169",
    journal = "Annals Math.",
    volume = "171",
    number = "1",
    pages = "169--243",
    year = "2010"
}

@article{Spiridonov:2001,
    author = "Spiridonov, Vyacheslav P.",
    title = "{On the elliptic beta function}",
    doi = "10.1070/RM2001v056n01ABEH000374",
    journal = "Russian Math. Surveys",
    volume = "56",
    pages = "185--186",
    year = "2001"
}

@article{Spiridonov:2008,
    author = "Spiridonov, Vyacheslav P.",
    title = "{Essays on the theory of elliptic hypergeometric functions}",
    eprint = "0805.3135",
    archivePrefix = "arXiv",
    primaryClass = "math.CA",
    doi = "10.1070/RM2008v063n03ABEH004533",
    journal = "Russian Math. Surveys",
    volume = "63",
    pages = "405--472",
    year = "2008"
}

@article{Adler:2002abs,
    author = "Adler, Vsevolod E. and Bobenko, Alexander I. and Suris, Yuri B.",
    title = "{Classification of integrable equations on quad-graphs. The consistency approach}",
    eprint = "nlin/0202024",
    archivePrefix = "arXiv",
    doi = "10.1007/s00220-002-0762-8",
    journal = "Commun. Math. Phys.",
    volume = "233",
    pages = "513--543",
    year = "2003"
}

@article{Adler:2004as,
    author = "Adler, Vsevolod E. and Suris, Yuri B.",
    title = "{$Q_4$: integrable master equation related to an elliptic curve}",
    eprint = "nlin/0309030",
    archivePrefix = "arXiv",
    doi = "10.1155/S107379280413273X",
    journal = "Int. Math. Res. Not.",
    volume = "2004",
    number = "47",
    pages = "2523--2553",
    year = "2004"
}

@article{Pasol:2017pob,
    author = "Pa{\c{s}}ol, Vicen{\c{t}}iu and Zudilin, Wadim",
    title = "{A study of elliptic gamma function and allies}",
    eprint = "1801.00210",
    archivePrefix = "arXiv",
    primaryClass = "math.NT",
    doi = "10.1007/s40687-018-0158-9",
    journal = "Res. Math. Sci.",
    volume = "5",
    number = "4",
    pages = "39",
    year = "2018"
}

@book{Bloch:2000,
    author = "Bloch, Spencer J.",
    title = "{Higher regulators, algebraic $K$-theory, and zeta functions of elliptic curves}",
    series = "CRM Monograph Series",
    volume = "11",
    publisher = "American Mathematical Society",
    address = "Providence",
    year = "2000"
}

@incollection{Zagier:2000,
    author = "Zagier, Don and Gangl, Herbert",
    title = "{Classical and elliptic polylogarithms and special values of $L$-series}",
    booktitle = "{The Arithmetic and Geometry of Algebraic Cycles}",
    series = "NATO Sci. Ser. C",
    volume = "548",
    publisher = "Kluwer",
    address = "Dordrecht",
    pages = "561",
    year = "2000"
}

@article{Zagier:1990,
    author = "Zagier, Don",
    title = "{The Bloch-Wigner-Ramakrishnan polylogarithm function}",
    journal = "Math. Ann.",
    volume = "286",
    pages = "613--624",
    year = "1990"
}

@article{Bazhanov:2016ajm,
    author = "Bazhanov, Vladimir V. and Kels, Andrew P. and Sergeev, Sergey M",
    title = "{Quasi-classical expansion of the star-triangle relation and integrable systems on quad-graphs}",
    eprint = "1602.07076",
    archivePrefix = "arXiv",
    primaryClass = "math-ph",
    doi = "10.1088/1751-8113/49/46/464001",
    journal = "J. Phys. A",
    volume = "49",
    number = "46",
    pages = "464001",
    year = "2016"
}

@article{Bobenko:2009,
    author = "Bobenko, Alexander I. and Suris, Yuri B.",
    title = "{On the Lagrangian structure of integrable quad-equations}",
    eprint = "0912.2464",
    archivePrefix = "arXiv",
    primaryClass = "nlin.SI",
    doi = "10.1007/s11005-010-0381-9",
    journal = "Lett. Math. Phys.",
    volume = "92",
    pages = "17--31",
    year = "2010"
}

@article{Spiridonov:2007cs,
    author = "Spiridonov, Vyacheslav P.",
    title = "{Elliptic hypergeometric functions and Calogero-Sutherland-type models}",
    doi = "10.1007/s11232-007-0020-5",
    journal = "Theor. Math. Phys.",
    volume = "150",
    pages = "266--277",
    year = "2007"
}

@article{Broedel:2019tlz,
    author = "Broedel, Johannes and Kaderli, Andr\'e",
    title = "{Functional relations for elliptic polylogarithms}",
    eprint = "1906.11857",
    archivePrefix = "arXiv",
    primaryClass = "hep-th",
    doi = "10.1088/1751-8121/ab81d7",
    journal = "J. Phys. A",
    volume = "53",
    number = "24",
    pages = "245201",
    year = "2020"
}

@article{Cabo-Bizet:2019eaf,
    author = "Cabo-Bizet, Alejandro and Murthy, Sameer",
    title = "{Supersymmetric phases of 4d $\mathcal{N}=4$ SYM at large $N$}",
    eprint = "1909.09597",
    archivePrefix = "arXiv",
    primaryClass = "hep-th",
    doi = "10.1007/JHEP09(2020)184",
    journal = "JHEP",
    number = "2020",
    volume = "09",
    pages = "184",
    year = "2020"
}

@article{GonzalezLezcano:2019nca,
    author = "Gonz{\'a}lez Lezcano, Alfredo and Pando Zayas, Leopoldo A.",
    title = "{Microstate counting via Bethe Ans{\"a}tze in the 4d $\mathcal N=1$ superconformal index}",
    eprint = "1907.12841", archivePrefix = "arXiv", primaryClass = "hep-th",
    journal = "JHEP",
    number = "2020", volume = "03", pages = "088", year = "2020"
}

@article{Lanir:2019abx,
    author = "Lanir, Assaf and Nedelin, Anton and Sela, Orr",
    title = "{Black hole entropy function for toric theories via Bethe Ansatz}",
    eprint = "1908.01737", archivePrefix = "arXiv", primaryClass = "hep-th",
    doi = "10.1007/JHEP04(2020)091",
    journal = "JHEP",
    number = "2020", volume = "04", pages = "091", year = "2020"
}

@article{GonzalezLezcano:2021bfz,
    author = "Gonz{\'a}lez Lezcano, Alfredo and Hong, Junho and Liu, James T. and Pando Zayas, Leopoldo A.",
    title = "{The Bethe-Ansatz approach to the $\mathcal N=4$ superconformal index at finite rank}",
    eprint = "2101.12233", archivePrefix = "arXiv", primaryClass = "hep-th",
    journal = "JHEP",
    number = "2021", volume = "06", pages = "126", year = "2021"
}

@article{Aharony:2021zkr,
    author = "Aharony, Ofer and Benini, Francesco and Mamroud, Ohad and Milan, Elisa",
    title = "{A gravity interpretation for the Bethe Ansatz expansion of the $\mathcal N=4$ SYM index}",
    eprint = "2104.13932", archivePrefix = "arXiv", primaryClass = "hep-th",
    journal = "Phys. Rev. D", volume = "104", pages = "086026", year = "2021"
}

@article{Aharony:2024ntg,
    author = "Aharony, Ofer and Mamroud, Ohad and Nowik, Shimon and Weissman, Meir",
    title = "{Bethe Ansatz for the superconformal index with unequal angular momenta}",
    eprint = "2402.03977", archivePrefix = "arXiv", primaryClass = "hep-th",
    journal = "Phys. Rev. D", volume = "109", pages = "085015", year = "2024"
}

@misc{Fazzi:2026bh,
    author = "Fazzi, Marco and Krawczyk, Kuba",
    title = "{Black Holes, the Bethe Ansatz, and Elliptic Calogero-Moser Systems}",
    eprint = "2608.19324", archivePrefix = "arXiv", primaryClass = "hep-th", year = "2026"
}

@misc{Amariti:2026new,
    author = "Amariti, Antonio and Glorioso, Pietro and Mascherpa, Chiara and Zanetti, Andrea",
    title = "{New Bethe vacua for $\mathcal N=2$ elliptic models}",
    eprint = "2609.20631", archivePrefix = "arXiv", primaryClass = "hep-th", year = "2026"
}

@article{Closset:2018ghr,
    author = "Closset, Cyril and Kim, Heeyeon and Willett, Brian",
    title = "{Seifert fibering operators in 3d $\mathcal N=2$ theories}",
    eprint = "1807.02328", archivePrefix = "arXiv", primaryClass = "hep-th",
    doi = "10.1007/JHEP11(2018)004",
    journal = "JHEP",
    number = "2018", volume = "11", pages = "004", year = "2018"
}

@article{Kels:2018qzx,
    author = "Kels, Andrew P.",
    title = "{Integrable quad equations derived from the quantum Yang-Baxter equation}",
    eprint = "1803.03219", archivePrefix = "arXiv", primaryClass = "math-ph",
    journal = "Lett. Math. Phys.", volume = "110", pages = "1477--1557", year = "2020"
}

@misc{Kels:2020zjn,
    author = "Kels, Andrew P.",
    title = "{Interaction-round-a-face and consistency-around-a-face-centered-cube}",
    eprint = "2003.08883", archivePrefix = "arXiv", primaryClass = "math-ph", year = "2020"
}

@article{Richardson:2025,
    author = "Richardson, Jacob J. and Vermeeren, Mats",
    title = "{Discrete Lagrangian multiforms for ABS equations I: quad equations}",
    eprint = "2501.13012", archivePrefix = "arXiv", primaryClass = "nlin.SI",
    doi = "10.3842/SIGMA.2025.058",
    journal = "SIGMA", volume = "21", pages = "058", year = "2025"
}

@article{Bobenko:2002quad,
    author = "Bobenko, Alexander I. and Suris, Yuri B.",
    title = "{Integrable systems on quad-graphs}",
    eprint = "nlin/0110004", archivePrefix = "arXiv",
    journal = "Int. Math. Res. Not.", volume = "2002", number = "11", pages = "573--611", year = "2002"
}

@article{Adler:1998,
    author = "Adler, Vsevolod E.",
    title = "{B{\"a}cklund transformation for the Krichever-Novikov equation}",
    eprint = "solv-int/9707015", archivePrefix = "arXiv",
    journal = "Int. Math. Res. Not.", volume = "1998", number = "1", pages = "1--4", year = "1998"
}

@article{Lobb:2009,
    author = "Lobb, Sarah and Nijhoff, Frank",
    title = "{Lagrangian multiforms and multidimensional consistency}",
    eprint = "0903.4086", archivePrefix = "arXiv", primaryClass = "nlin.SI",
    journal = "J. Phys. A", volume = "42", pages = "454013", year = "2009"
}

@misc{Yamazaki:2026,
    author = "Yamazaki, Masahito",
    title = "{Root-of-unity limit of the $A_{n-1}$ lens elliptic gamma function solution of the star-star relation}",
    eprint = "2610.41438", archivePrefix = "arXiv", primaryClass = "math-ph", year = "2026"
}

@misc{Cetin:2026,
    author = "{\c{C}}etin, {\c{S}}ahin and Gahramanov, Ilmar and Sa{\u{g}}lam, Do{\u{g}}a",
    title = "{An elliptic beta integral on $L(r,-1)\times S^1$ and its applications}",
    eprint = "2612.10671", archivePrefix = "arXiv", primaryClass = "hep-th", year = "2026"
}

@article{Benini:2020gjh,
    author = "Benini, Francesco and Colombo, Edoardo and Soltani, Saman and Zaffaroni, Alberto and Zhang, Ziruo",
    title = "{Superconformal indices at large $N$ and the entropy of AdS$_5$ $\times$ SE$_5$ black holes}",
    eprint = "2005.12308", archivePrefix = "arXiv", primaryClass = "hep-th",
    journal = "Class. Quant. Grav.", volume = "37", number = "21", pages = "215021", year = "2020"
}

@misc{Eghrari:2026bc,
    author = "Eghrari, Ali and Fazzi, Marco and Krawczyk, Kuba",
    title = "{Black hole entropy from the Bethe-Cardy map}",
    eprint = "2612.35637", archivePrefix = "arXiv", primaryClass = "hep-th", year = "2026"
}

@misc{Colombo:2026ts,
    author = "Colombo, Edoardo and Turetta, Enrico",
    title = "{Topological Solitons from the Superconformal Index}",
    eprint = "2612.21856", archivePrefix = "arXiv", primaryClass = "hep-th", year = "2026"
}

@misc{Peng:2026ads,
    author = "Peng, Cheng and Zhang, Xuao and Zhang, Ziruo",
    title = "{Mapping AdS$_4$ quantum gravity via the Bethe Ansatz formula}",
    eprint = "2610.27097", archivePrefix = "arXiv", primaryClass = "hep-th", year = "2026"
}

@misc{Faedo:2026abjm,
    author = "Faedo, Federico and Lee, Kimyeong and Nian, Jun and Segati, Alessia and Zheng, Wenni",
    title = "{Topologically twisted index for ABJM theory at finite $N$}",
    eprint = "2612.24878", archivePrefix = "arXiv", primaryClass = "hep-th", year = "2026"
}

@misc{Hosseini:2026cm,
    author = "Hosseini, Seyed Morteza",
    title = "{Constant Maps and Exponentially Small Sectors in ABJM Bethe Observables}",
    eprint = "2609.09273", archivePrefix = "arXiv", primaryClass = "hep-th", year = "2026"
}

@misc{Huang:2026sci,
    author = "Huang, Min-xin and Ren, Gao-fu and Wang, Xin",
    title = "{Superconformal Index Identities for Dual Gauge Theories}",
    eprint = "2611.34487", archivePrefix = "arXiv", primaryClass = "hep-th", year = "2026"
}

@misc{Dogan:2026hi,
    author = "Do{\u{g}}an, Melisa and Gahramanov, Ilmar",
    title = "{On Superconformal Index Degenerations and Half-Indices in S-Confining Gauge Theories}",
    eprint = "2611.09820", archivePrefix = "arXiv", primaryClass = "hep-th", year = "2026"
}

@misc{Kels:2026so,
    author = "Kels, Andrew P. and Yamazaki, Masahito",
    title = "{Elliptic hypergeometric sum/integrals for orthogonal groups and Seiberg duality on the lens space}",
    eprint = "2611.13803", archivePrefix = "arXiv", primaryClass = "math-ph", year = "2026"
}

@misc{Bolbachan:2019,
 author={Bolbachan, Vasily},
 title={On functional equations for the elliptic dilogarithm},
 eprint={1906.05068}, archivePrefix={arXiv}, primaryClass={math.NT}, year={2019}
}

@misc{Spiridonov:short,
  author={Spiridonov, V. P.},
  title={Short proofs of the elliptic beta integrals},
  eprint={math/0408369}, archivePrefix={arXiv}, year={2004}
}

@misc{Spiridonov:series,
  author={Spiridonov, Vyacheslav P.},
  title={Elliptic hypergeometric functions: integrals versus series},
  eprint={2412.12673}, archivePrefix={arXiv}, year={2024}
}

@incollection{Rosengren:2016lec,
  author={Rosengren, Hjalmar},
  title={Elliptic hypergeometric functions},
  booktitle={Lectures on Orthogonal Polynomials and Special Functions},
  publisher={Cambridge University Press}, year={2020}, pages={213--279},
  doi={10.1017/9781108908993.005},
  eprint={1608.06161}, archivePrefix={arXiv}, primaryClass={math.CA}
}

@incollection{Rosengren:2017rs,
  author={Rosengren, Hjalmar and Warnaar, S. Ole},
  title={Elliptic hypergeometric functions associated with root systems},
  booktitle={Encyclopedia of Special Functions: The Askey-Bateman Project, Vol. 2: Multivariable Special Functions},
  editor={Koornwinder, Tom H. and Stokman, Jasper V.},
  publisher={Cambridge University Press}, year={2020}, pages={159--186},
  doi={10.1017/9780511777165.007},
  eprint={1704.08406}, archivePrefix={arXiv}, primaryClass={math.CA}
}

@article{Mullahasanoglu:2025ont,
  author={Mullahasanoglu, Mustafa},
  title={From dual gauge theories to dual spin models},
  journal={Bulg. J. Phys.}, volume={52}, number={s1}, pages={114--119}, year={2025},
  doi={10.55318/bgjp.2025.52.s1.114},
  eprint={2510.26535}, archivePrefix={arXiv}, primaryClass={hep-th}
}

@book{Freitag:2009,
  author={Freitag, Eberhard and Busam, Rolf},
  title={Complex Analysis},
  edition={2nd}, series={Universitext},
  publisher={Springer}, address={Berlin, Heidelberg}, year={2009},
  doi={10.1007/978-3-540-93983-2}
}

@misc{Cheng:2026ebv,
  author={Cheng, Peng and Closset, Cyril and Izquierdo Garc{\'\i}a, Raquel and Keyes, Adam},
  title={Elliptic {Bethe} vacua and {S}-duality},
  year={2026},
  eprint={2612.48953}, archivePrefix={arXiv}, primaryClass={hep-th}
}

\end{document}